\documentclass[aps,pra,reprint,10pt,nofootinbib,nobibnotes,amsmath,amssymb,longbibliography]{revtex4-2}
\usepackage{graphicx,booktabs}
\usepackage{microtype}
\usepackage{xcolor}
\definecolor{linkblue}{RGB}{25,62,115}
\usepackage[colorlinks=true,allcolors=linkblue,bookmarksnumbered=true,pdfencoding=auto]{hyperref}
\hypersetup{pdftitle={Exact stabilizer lengths for addressable transversal phase gates},pdfauthor={Qiwei Zhang and Weijian Liu}}
\begin{document}
\title{Exact stabilizer lengths for addressable transversal phase gates}
\author{\href{https://orcid.org/0009-0007-0746-1941}{Qiwei Zhang}$^{1}$}
\author{\href{https://orcid.org/0009-0004-4771-2539}{Weijian Liu}$^{2,\dagger}$}
\affiliation{\mbox{$^{1}$University of Melbourne, Melbourne, VIC, Australia\quad $^{2}$Georgia Institute of Technology, Atlanta, GA, USA}\\
$^{\dagger}$Correspondence to \href{mailto:weijian.liu.dev@gmail.com}{Weijian Liu}.}
\begin{abstract}
A transversal $T$ gate on a whole block depends only on the logical Hamming weight modulo eight. Independent control of groups splits these eigenspaces. For $k$ logical qubits in $g$ independently addressable groups, the minimum binary stabilizer code length for single-qubit error detection is $3k+4g+4+3\epsilon$, where $\epsilon=1$ if any group has odd size and $\epsilon=0$ otherwise. We derive the lower bound from the joint logical spectrum, allowing arbitrary one-qubit gates and any fixed encoding. A separate overlap count proves that the $3k+8$ columns of Bravyi--Haah triorthogonal matrices are optimal for even $k$ at $Z$-distance at least two. Coherent storage of group weights gives general codes with $n\le k+2g+o(k)$ for $2\le d=o(k)$. At these lengths, if physical powers of $T$ implement the requests, every exact Clifford+$T$ encoder requires at least $3k/44-o(k)$ gates $T^{\pm1}$ per nonzero branch. For individual control, stabilizer codes need at least $7k+4$ physical qubits for protected error detection even with arbitrary gauge qubits. With unrestricted connectivity, our linear-distance codes have bounded-weight commuting checks and use at most $(3+\eta)k$ live qubits including recovery ancillas for fixed $\eta>0$ and large $k$. Below a constant circuit-level local stochastic noise threshold, the half diamond distance from the ideal channel after $m$ prescribed layers is at most $m e^{-\Omega(k)}$ with encoded input, one noisy recovery round per layer, and ideal final recovery.
\end{abstract}
\maketitle

\section{Introduction}\hypertarget{sec:I}{}

A transversal layer of one-qubit gates cannot spread a single-site error. Yet a code that admits a simultaneous rotation of all its logical qubits need not admit the same rotation on a chosen pair. For example, $T^{\otimes6}$ gives $|110000\rangle$ and $|000011\rangle$ the same phase $\mathrm i$. Applying $T$ to the first pair alone multiplies the first state by $\mathrm i$ and leaves the second unchanged. We ask for both operations on a single encoding in which no physical qubit can distinguish the two states on its own.

Restrictions on transversal gates usually concern universality~\cite{r1,r2}, geometry~\cite{r3,r4}, or the supports of logical operators~\cite{r5}. Addressability concerns the choice of logical targets within a block~\cite{r6,r7,r8}. A natural benchmark comes from magic-state distillation~\cite{r9,r10}. For even $k$, the Bravyi--Haah triorthogonal matrix uses $3k+8$ columns for a joint $T$ layer~\cite[Eqs. (24)--(25)]{r9}. At $Z$-distance two, the transversal Singleton bound requires at least $2k+2$ columns~\cite[Theorem 3.4]{r11}. The gap is linear even before we ask for a choice of targets.

\emph{How many physical qubits are needed to apply a transversal phase to any selection of prescribed groups of logical qubits?}

\par\smallskip\noindent \textbf{Model.} We fix one encoding and partition the $k$ inputs into $g$ nonempty groups. Each group can receive an independent power of $T=\operatorname{diag}(1,e^{\mathrm i\pi/4})$ in a single layer of one-qubit gates. We require exact logical action and detection of every single-qubit error.

\par\smallskip\noindent \textbf{Main result.} The minimum length of a binary stabilizer code in this model is
\begin{equation*}
\boxed{n_{\rm st}=3k+4g+4+3\epsilon,}
\tag{1.1}\label{eq:1.1}
\end{equation*}
where $\epsilon$ is one if any group has odd size and zero otherwise. Splitting an even group into two even groups costs four sites. Splitting it into two odd groups costs seven if all other groups are even. Subsequent odd groups share the same three extra sites (\hyperref[tabI]{Table~\ref*{tabI}}).

\begin{table}[t]
\caption{\label{tabI}Stabilizer lengths for six logical qubits with independently selectable groups. Detection minima are exact for $T$ and $P_4=\operatorname{diag}(1,e^{\mathrm i\pi/8})$. The last column gives lower bounds for correcting one error (\protect\hyperlink{thm:2.1}{Theorem~2.1}).}
\centering\small
\setlength{\tabcolsep}{7pt}
\renewcommand{\arraystretch}{1.12}
\begin{tabular}{@{}lccccc@{}}
\toprule
Group sizes & $g$ & $\epsilon$ & \shortstack{$T$\\$d\ge2$} & \shortstack{$P_4$\\$d\ge2$} & \shortstack{$T$\\$d\ge3$} \\
\midrule
$(6)$ & 1 & 0 & 26 & 58 & $\ge31$ \\
$(2,2,2)$ & 3 & 0 & 34 & 74 & $\ge40$ \\
$(1,2,3)$ & 3 & 1 & 37 & 81 & $\ge40$ \\
$(1,1,1,1,1,1)$ & 6 & 1 & 49 & 105 & $\ge52$ \\
\bottomrule
\end{tabular}
\end{table}

\subsection{What determines the length?}\hypertarget{sec:IA}{}

\begin{figure*}[t]
\centering
\includegraphics[width=\textwidth]{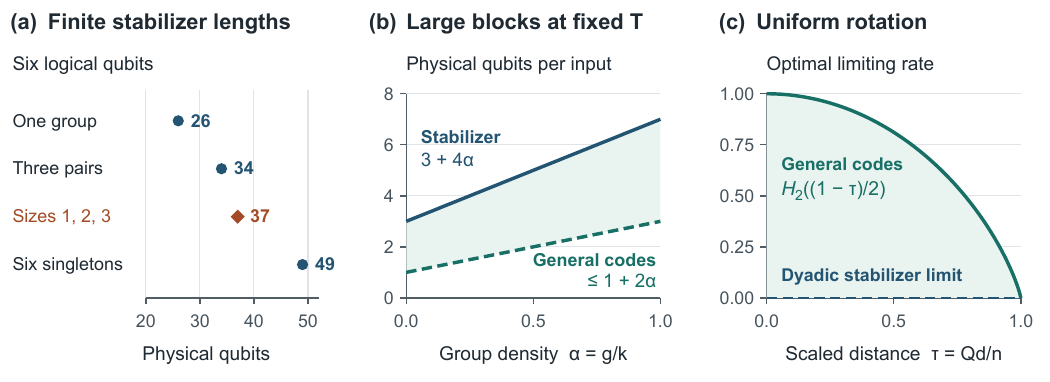}
\caption{\label{fig1}Choosing the targets of a transversal phase. (a) Exact stabilizer lengths for $T$ and single-qubit error detection. The two displayed partitions into three groups differ in length by three sites. (b) At $g/k\to\alpha$, the stabilizer minimum per input tends to $3+4\alpha$ (solid). The dashed line gives the achievable upper bound $1+2\alpha$ for general codes with $2\le d=o(k)$. The shaded gap bounds the saving from below. (c) For a uniform rotation with $Q\to\infty$, $Q=o(n)$ and $Qd/n\to\tau<1$, the optimal rate is $H_2((1-\tau)/2)$, where $H_2$ is binary entropy. Additional group requests with $g\log Q=o(n)$ preserve this rate. No positive rate is possible for $\tau\ge1$. The dashed line gives the stabilizer limit for dyadic orders.}
\end{figure*}

All requests depend on the group weights modulo eight. A joint pulse needs only their sum, whereas individual control distinguishes every logical string. \hyperref[fig1]{Figure~\ref*{fig1}} shows how this difference affects length and rate.

\begin{itemize}
\item \textbf{Exact length.} \hyperlink{thm:2.1}{Theorem~2.1} extends \eqref{eq:1.1} to every order $2^h$, $h\ge3$, and to matrices constrained only by binary overlaps and $d_Z\ge2$. For $T$, the minimum matrix widths for joint and individual control are $6\lceil k/2\rceil+8$ and $7k+7$ (\hyperlink{thm:2.2}{Corollary~2.2}).
\item \textbf{Shorter blocks.} Storing the weights in cyclic registers~\cite{r12} lets general codes correct one error on less than half the stabilizer detection minimum for every partition with $k\ge401$ (\hyperlink{thm:2.3}{Theorem~2.3}). For $T$, rate one is possible precisely when $g,d=o(k)$ (\hyperlink{thm:2.4}{Theorem~2.4}). For a uniform pulse of order $Q\to\infty$ with $Q=o(n)$, the limit of $Qd/n$ sets the optimal rate (\hyperlink{thm:4.1}{Theorem~4.1}).
\item \textbf{Recovery and encoding.} For individual $T$ gates, a code of linear distance uses at most $(3+\eta)k$ live qubits including recovery ancillas, for fixed $\eta>0$ and large $k$. With encoded input and ideal final recovery, the error after $m$ prescribed layers is at most $m e^{-\Omega(k)}$ in half diamond norm below a constant local stochastic noise threshold (\hyperlink{thm:2.5}{Theorem~2.5}). At $n\le k+2g+o(k)$, implementing the requests by $T$ powers forces a linear cost in $T^{\pm1}$ gates for exact Clifford+$T$ encoding (\hyperlink{thm:2.6}{Theorem~2.6}).
\end{itemize}

\subsection{Relation to earlier bounds}\hypertarget{sec:IB}{}

The 14-column lower bound for triorthogonality~\cite[Sec. 5]{r13} excludes a triorthogonal projection for ten-to-two distillation~\cite{r14}. Classifications cover a range of small lengths~\cite{r15,r16}. For general $k$, the bound $n\ge2k$~\cite[Lemma 7]{r15} and its Singleton refinement leave a gap that widens at higher phase orders. For $h$-fold overlaps at full logical rank and $d_Z=2$, the latter gives $n\ge(h-1)k+2$~\cite{r11}. The signed construction of Dastbasteh et al.~\cite[Theorem A.3]{r17} uses $(2^{h-1}-1)k+2^h$ sites for one even group. \hyperlink{thm:2.1}{Theorem~2.1} proves that this exponential dependence on $h$ persists even with freely chosen physical angles.

For six inputs the cyclic encoding of Wu, Lin, and Cheng~\cite[Lemma S4]{r12} gives individual control on 24 qubits (\hyperlink{sec:IVA}{Sec.~IV~A}), two fewer than the stabilizer minimum for a joint pulse. At growing distance, Wills~\cite[Theorem 2]{r18} achieves every fixed rate below $1/3$ for a uniform joint $T$ gate on stabilizer codes. Asymptotically good binary codes admit individual $T$ gates~\cite{r19} and finer phases~\cite{r20,r21}. Li et al.~\cite[Secs. 3.3.2 and 3.4]{r69} use three blocks to implement addressable logical CCZ gates on a designated set of triples, with the remaining logical qubits initialized to zero. Our model allows an arbitrary joint state of all $k$ inputs in one block and restricts each physical gate to a single qubit.

Meiburg's sparse construction~\cite[Theorem 5]{r21} has distance $\Omega(\sqrt n)$ and uses 28 qubits per eight-level register to support binary masks and a uniform joint layer. With site-dependent phase powers we can rotate the three binary digits directly and include recovery ancillas in the space comparison.

Register phases factor into one-qubit rotations, but cyclic shifts propagate carries. Could a different encoder avoid the non-Clifford cost of this arithmetic? Liu and Xu~\cite[Theorem 5]{r22} bound a stabilizer R\'{e}nyi entropy from above for codeword stabilized codes with diagonal transversal gates. We bound the stabilizer nullity~\cite{r23} of the encoder state from below by counting the logical bit flips accessible to physical Paulis.

\subsection{Proof strategy and organization}\hypertarget{sec:IC}{}

After specifying the gate and error models in \hyperlink{sec:II}{Sec.~II}, we derive the stabilizer minimum in \hyperlink{sec:III}{Sec.~III} by comparing the available phase orders with the multiplicities in the joint logical spectrum. Those multiplicities also determine how much information can be stored separately from the group weights, leading to the constructions and rate bounds in \hyperlink{sec:IV}{Sec.~IV}. We turn to noisy recovery and the cost of encoding in \hyperlink{sec:V}{Sec.~V} and to open problems in \hyperlink{sec:VI}{Sec.~VI}. Appendices~\hyperlink{app:A}{A}--\hyperlink{app:I}{I} give the proofs.

\section{Model and main results}\hypertarget{sec:II}{}

\subsection{One encoding for all requests}\hypertarget{sec:IIA}{}

A binary code is an isometry $V$ from $k\ge1$ logical qubits to $n$ physical qubits. It has distance at least $d$ if $V^\dagger A V$ is scalar for every operator $A$ supported on fewer than $d$ sites. It suffices to test Pauli operators. Thus $d\ge2$ permits detection of any one-qubit error, and $d\ge3$ permits its correction~\cite[Theorem 3.2]{r24}. For a stabilizer code~\cite{r25} the image of $V$ is the common fixed space of an abelian Pauli group of order $2^{n-k}$ excluding $-I$. We optimize over both this space and the isometry onto it. For a general code the image can be any subspace of dimension $2^k$.

Let $R=\mathbb Z/Q$ for an integer $Q\ge2$, $\omega=e^{2\pi\mathrm i/Q}$, and $U_Q=\operatorname{diag}(1,\omega)$. Partition the inputs into groups $\mathcal P=\{G_1,\ldots,G_g\}$ of sizes $s_i\ge1$. For a bit string $x$ let $|x|$ denote its Hamming weight and put $q_i(x)=\sum_{j\in G_i}x_j\bmod Q$. We say that $V$ admits \textbf{addressable transversal phases} on $\mathcal P$ if for each request $c\in R^g$ there are one-qubit unitaries $D_j(c)$ such that
\begin{equation*}
\left(\bigotimes_{j=1}^n D_j(c)\right)V|x\rangle
   =\omega^{c^\top q(x)}V|x\rangle\qquad\text{for all }x.
\tag{2.1a}\label{eq:2.1a}
\end{equation*}
The same $V$ serves every $c$. Implementing the $g$ unit vectors suffices, since products of the corresponding layers implement all requests. We call $q(x)$ the phase label of $x$. Its multiplicity is the dimension of the associated joint eigenspace. In the \textbf{phase-power} model $D_j(c)=U_Q^{a_j(c)}$ with $a_j(c)\in R$. A \textbf{uniform joint layer} additionally requires $D_j(\mathbf1_g)=U_Q$ at every site. Other requests can use different powers on different sites. Meiburg~\cite[Eqs. (1)--(2)]{r21} uses binary masks for these requests and allows a global phase.

For the dyadic gates $P_h=U_{2^h}$ we count the Pauli group as level one of the Clifford hierarchy~\cite{r26}, so $P_3=T$. With singleton groups, \eqref{eq:2.1a} at $Q=8$ is the fixed-encoding requirement of Ref.~\cite[Definition 1.1]{r19}. Write $n_{\rm st}(h,\mathcal P,d)$ for the minimum stabilizer length with arbitrary one-qubit factors and $n_{\rm gen}(h,\mathcal P,d)$ for the minimum general-code length with phase powers. This choice makes any saving valid under either common gate convention. We count temporary qubits separately in \hyperlink{sec:IIE}{Sec.~II~E}. In \hyperref[tabII]{Table~\ref*{tabII}} and below, we suppress $h$ for $T$ and use binary logarithms unless indicated otherwise.

\begin{table*}[t]
\caption{\label{tabII}Notation for the length comparisons and their proofs.}
\centering\small
\renewcommand{\arraystretch}{1.12}
\begin{tabular}{@{}lp{.84\textwidth}@{}}
\toprule
Symbol & Meaning \\
\midrule
$n,\ k,\ d$ & Physical qubits, logical qubits, and required distance \\
$Q,\ h,\ p,\ D$ & Phase order $Q$. For dyadic phases, $Q=2^h$, $h\ge3$, $p=Q/2$, and $D=p-1$ \\
$\mathcal P,\ G_i,\ s_i$ & Partition of the $k$ logical qubits into $g$ nonempty groups $G_i$ of sizes $s_i$ \\
$\epsilon,\ S$ & Indicator of at least one odd group and stabilizer detection minimum $S=D(k+\epsilon)+p(g+1)$ \\
$H,\ W,\ E$ & Binary space of occupied strings after translation, check shifts, and quotient $E=H/W$ \\
$*$ & Coordinatewise product of binary vectors, extended to spaces by taking spans \\
$n_{\rm st},\ n_{\rm gen},\ n_{\rm mat}$ & Minimum stabilizer length with arbitrary factors, general length with phase powers, and binary matrix width \\
$M,\ b,\ H_2$ & Row count in \eqref{eq:2.1b}, bits needed to index the largest class with a common phase label, and binary entropy \\
$r,\ n_{\rm peak}$ & Gauge qubits and peak number of live qubits during the noisy cycles in \hyperlink{sec:IIE}{Sec.~II~E} \\
$N_T,\ s_{\rm P},\ d_*$ & Count of $T^{\pm1}$ gates, rank of pointwise Pauli stabilizers and least odd integer at least $d$ in \hyperlink{thm:2.6}{Theorem~2.6} \\
\bottomrule
\end{tabular}
\end{table*}

\par\smallskip\noindent \textbf{Binary overlap conditions.} Let $u_1,\ldots,u_M$ be the rows of a binary matrix with $n$ columns. Designate $u_1,\ldots,u_k$ as logical rows. Let $H$ be the span of all rows and $W$ the span of the remaining $M-k$ rows. For each group require a binary mask $a_i\in\mathbb F_2^n$ such that
\begin{equation*}
a_i\cdot(u_{j_1}*\cdots*u_{j_h})
 =\mathbf1_{\{j_1=\cdots=j_h\in G_i\}}.
\tag{2.1b}\label{eq:2.1b}
\end{equation*}
Each index lies in $\{1,\ldots,M\}$ and indices may repeat. All operations in \eqref{eq:2.1b} are over $\mathbb F_2$. Repeating a logical row $h-1$ times and varying the last row shows that the designated rows are independent modulo $W$. The corresponding Calderbank--Shor--Steane (CSS) code~\cite{r27,r28} has $X$ checks from $W$ and $Z$ checks from $H^\perp$. Its $Z$-distance is
\[
d_Z=\min\{|u|:u\in W^\perp\setminus H^\perp\},
\]
where $|u|$ is Hamming weight. In fact $d_Z\le d_X=\min\{|u|:u\in H\setminus W\}$. For $u\in H\setminus W$ choose $j\in G_i$ whose logical coefficient in $u$ is one. By \eqref{eq:2.1b}, $a_i*u$ is orthogonal to $W$ and pairs to one with $u_j$, giving $d_Z\le|a_i*u|\le |u|$. Let $n_{\rm mat}(h,\mathcal P)$ be the minimum column count under \eqref{eq:2.1b} and $d_Z\ge2$.

\subsection{The exact stabilizer and matrix minima}\hypertarget{sec:IIB}{}

\par\addvspace{.7\baselineskip}\noindent\hypertarget{thm:2.1}{}\textbf{Theorem~2.1 (exact length).} Fix a partition $\mathcal P$ of $k$ inputs into $g$ groups and a phase order $Q=2^h$, $h\ge3$. Put $p=Q/2$, $D=p-1$, and $\epsilon=1$ if any group has odd size, with $\epsilon=0$ otherwise. For the stabilizer problem \eqref{eq:2.1a} with $d\ge2$ and the matrix problem \eqref{eq:2.1b} with $d_Z\ge2$, the minimum lengths are
\begin{equation*}
\boxed{\begin{aligned}
 n_{\rm st}(h,\mathcal P,2)&=n_{\rm mat}(h,\mathcal P)\\
 &=D(k+\epsilon)+p(g+1)\equiv S.
 \end{aligned}}
\tag{2.2a}\label{eq:2.2a}
\end{equation*}
The stabilizer lower bound holds for every encoding isometry onto a stabilizer space and for arbitrary one-qubit factors. A single CSS construction attains both minima using powers of $P_h$. For one group it uses the all-ones mask. Every minimizing stabilizer code has distance two, and every minimizing matrix has $d_Z=2$. Put $S_{+}=D(k+1)+p(g+1)$. Raising the required distance to $d\ge3$ in \eqref{eq:2.1a} for stabilizer codes or to $d_Z\ge3$ in \eqref{eq:2.1b} gives
\begin{equation*}
n\ge S_{+}+\lceil\log_2(S_{+}+1)\rceil-h.
\tag{2.2b}\label{eq:2.2b}
\end{equation*}

\hyperlink{sec:IIIA}{Section~III~A} gives the construction. Appendices~\hyperlink{app:D.4}{D.4} and \hyperlink{app:D.6}{D.6} give the two converses.

For one logical qubit, $S=2^{h+1}-2$ and \eqref{eq:2.2b} adds exactly one site. A shortened quantum Reed--Muller code attains $2^{h+1}-1$ with $P_h^\dagger$ on every site~\cite[Appendices A--B]{r29}. Thus the distance-three minimum obtained for physical phase powers~\cite{r30} holds for arbitrary one-qubit factors.

\par\addvspace{.7\baselineskip}\noindent\hypertarget{thm:2.2}{}\textbf{Corollary~2.2 (triorthogonal block length).} For a single binary matrix with $d_Z\ge2$, the minimum column counts for ordinary triorthogonality with $k$ odd-weight rows and addressable triorthogonality with $k$ logical rows are, respectively,
\[
\begin{aligned}
 n_{\rm tri}(k)&=6\lceil k/2\rceil+8,\\
 n_{\rm addr}(k)&=7k+7.
 \end{aligned}
\]

At $h=3$ with one group and $a_1=\mathbf1$, \eqref{eq:2.1b} says that the designated rows have odd weight, all others have even weight, and any two or three distinct rows have even overlap. These are the conditions of~\cite[Definition 1]{r9}. For $g=k$ we recover addressable $h$-orthogonality over the binary field~\cite[Eq. (81)]{r7}, including~\cite[Definition A.1]{r7} for $h=3$. The all-ones mask achieves the one-group minimum, so restricting to ordinary triorthogonality preserves it. Taking $g=k$ in \eqref{eq:2.2a} gives the second minimum.\nobreak\hfill$\square$

\subsection{Shorter blocks beyond stabilizer codes}\hypertarget{sec:IIC}{}

A general code can allocate one register per group to the phase and use the rest of the block for information within each eigenspace.

\par\addvspace{.7\baselineskip}\noindent\hypertarget{thm:2.3}{}\textbf{Theorem~2.3 (separation for every partition).} For $h\ge3$ and any partition $\mathcal P$, let $S$ be the stabilizer detection minimum in \eqref{eq:2.2a}. The following bounds hold for general binary codes using physical powers of $P_h$.

\par\smallskip\noindent \textbf{(i) Finite length.} For every $k\ge401$ there is a code with a uniform joint layer, $n<S/2$, and $d\ge\lceil k/200\rceil$. It corrects an arbitrary one-qubit error and has $d/n\ge1/(100Q)$.

\par\smallskip\noindent \textbf{(ii) Efficient recovery at fixed order.} Fix $h$ and $\eta>0$. For all sufficiently large $k$, every partition admits a uniform joint layer with
\[
n\le(1+\eta)[k+(h-1)g],\qquad d\ge\delta(h,\eta)n,
\]
for a constant $\delta(h,\eta)>0$. Construction, encoding, and ideal recovery take polynomial time in $k$.

\par\smallskip\noindent \textbf{(iii) Relative distance independent of the order.} For each $\eta>0$ there is a $\delta_\eta>0$ such that for all sufficiently large $k$, uniformly in $h$ and $\mathcal P$, a general code using phase powers achieves
\[
d\ge\delta_\eta n,\qquad
 n\le (3/7+\eta)S.
\]
Here the joint request may use site-dependent powers. For all sufficiently small fixed $\delta>0$ the minimum general-code length $L_\delta$ under $d\ge\max(2,\lceil\delta n\rceil)$ satisfies
\[
L_\delta=\Theta_\delta(k+hg),\qquad
 \frac S{L_\delta}=\Theta_\delta\!\left(\frac{2^h k}{k+hg}\right)
 \qquad(k\to\infty),
\]
both for arbitrary one-qubit factors and for powers of $P_h$ when site-dependent rotations are allowed.

\par\smallskip\noindent \textbf{(iv) Bounds for $T$.} At distance two, $n_{\rm st}(\mathcal P,2)-n_{\rm gen}(\mathcal P,2)\ge 2k$. For any prescribed $2\le d=o(k)$, uniformly over partitions,
\begin{equation*}
\begin{aligned}
 n_{\rm gen}(\mathcal P,d)&\le k+2g+O\big(d\log(2+k/d)\big),\\
 n_{\rm st}(\mathcal P,d)-n_{\rm gen}(\mathcal P,d)&\ge 2k+2g-o(k).
 \end{aligned}
\tag{2.3}\label{eq:2.3}
\end{equation*}
For individual control, distance two is possible on $11\lceil k/4\rceil+24$ sites. The asymptotic length bound in \eqref{eq:2.3} and this last construction both admit a uniform joint layer.

Appendices~\hyperlink{app:E.5}{E.5}, E.6, G.6, and E.3 prove parts (i)--(iv), respectively. For example, at $k=401$ and $Q=8$, part (i) gives $d\ge3$ on at most $573+2g$ sites, while $S/2=605+2g$. With individual control this gives at most 1375 qubits for correction versus 2814 for stabilizer detection.

For $g$ pairs, the comparison at growing $g$ is $4g+O(\log g)$ sites for correction by \eqref{eq:2.3} versus $10g+4$ for stabilizer detection.

\subsection{The rate-one criterion}\hypertarget{sec:IID}{}

\par\addvspace{.7\baselineskip}\noindent\hypertarget{thm:2.4}{}\textbf{Theorem~2.4 (rate one).} Let $k\to\infty$ with any sequence of partitions and prescribed distances $d\ge2$. General binary codes of distance at least $d$ can implement the grouped $T$ gates with $k/n\to1$ if and only if
\[
g=o(k)\quad\text{and}\quad d=o(k).
\]
Necessity allows arbitrary one-qubit factors. Sufficiency holds with phase powers and a uniform joint layer.

Set $c=1/(2\ln 2)$ and $C=6/\ln 2$. The redundancy satisfies
\begin{equation*}
\begin{aligned}
 n_{\rm gen}(\mathcal P,d)-k
 &\ge c\sum_{i=1}^g 2^{-s_i},\\
 n_{\rm gen}(\mathcal P,d)-k
 &\le C\sum_{i=1}^g\cos(\pi/8)^{s_i}\\
 &\quad +O\big(d\log(2+k/d)\big).
 \end{aligned}
\tag{2.4}\label{eq:2.4}
\end{equation*}
The converse follows from an entropy bound that also applies to arbitrary one-qubit factors. For a uniform input $X\in\{0,1\}^k$ set $t(X)=q(X)\bmod4$. Its components $J_i$ are independent and distributed as $\operatorname{Bin}(s_i,1/2)\bmod4$. With $H$ denoting Shannon entropy in bits, every implementation at distance at least two satisfies
\begin{equation*}
\begin{aligned}
 n-k&\ge g-\tfrac12 H(t(X))\\
 &=\sum_{i=1}^g\left(1-\tfrac12 H(J_i)\right).
 \end{aligned}
\tag{2.5}\label{eq:2.5}
\end{equation*}
Each singleton contributes $1/2$ and each pair contributes $1/4$.

For individual control, \eqref{eq:2.5} bounds the rate by $2/3$. The constructions in \hyperlink{thm:2.3}{Theorem~2.3}(iv) give rate $4/11$ for detection and rate $1/3$ for any $2\le d=o(k)$. The optimal asymptotic stabilizer rate for detection is $1/7$.

\par\smallskip\noindent \emph{Proof of the criterion.} Equation \eqref{eq:2.3} gives sufficiency. Conversely, projecting $d-1$ sites onto an outcome of positive probability leaves a scaled isometry by scalar compression, so $n-k\ge d-1$. Also, \eqref{eq:2.4} and convexity give $n-k\ge cg\,2^{-k/g}$. If $g\ge\alpha k$ along a subsequence for some $\alpha>0$, its redundancy is at least $c\alpha k\,2^{-1/\alpha}$. Thus rate one requires both $d=o(k)$ and $g=o(k)$. Appendices~\hyperlink{app:E.3}{E.3} and \hyperlink{app:E.4}{E.4} prove \eqref{eq:2.4} and \eqref{eq:2.5}.\nobreak\hfill$\square$

\subsection{Peak space with noisy recovery}\hypertarget{sec:IIE}{}

For individual control we now include the qubits used to perform recovery after each request.

Following operator quantum error correction~\cite{r31,r32}, let $V$ identify $k$ protected and $r$ gauge qubits with the entire space defined by the checks, where $r\ge0$ is arbitrary. Protected detection means $V^\dagger A V=I_{2^k}\otimes A_G$ for every one-site operator $A$. For $c\in R^k$ write $P(c)=\bigotimes_i P_h^{c_i}$. For each $c$ we require a product of one-qubit gates $U(c)$ satisfying
\begin{equation*}
U(c)V=V(P(c)\otimes B(c)),
\tag{2.6}\label{eq:2.6}
\end{equation*}
with gauge unitaries $B(c)$. In the stabilizer case the full image of $V$ must be a stabilizer space. Its tensor decomposition is arbitrary.

\par\addvspace{.7\baselineskip}\noindent\hypertarget{thm:2.5}{}\textbf{Theorem~2.5 (peak space for repeated gates).} Fix $h\ge3$. A binary stabilizer space satisfying \eqref{eq:2.6} and protected detection with arbitrary one-qubit factors and gauge actions requires
\[
n\ge (2^h-1)k+2^{h-1}.
\]
For each $\eta>0$ there are constants $\delta_*,\lambda,p_0>0$ and, for every sufficiently large $k$, a general code with transversal phase powers and a recovery circuit. For any prescribed sequence of $m$ requests under local stochastic noise (\hyperlink{app:H.5}{Appendix~H.5}) with $p_{\rm err}\le p_0$, they satisfy
\begin{equation*}
\begin{aligned}
 n&\le n_{\rm peak}\le (h+\eta)k,\qquad d\ge\delta_* n,\\
 \tfrac12\|\mathcal E_m-\mathcal U_m\|_\diamond
 &\le m\exp(-\lambda k).
 \end{aligned}
\tag{2.7}\label{eq:2.7}
\end{equation*}
The half diamond distance in \eqref{eq:2.7} compares the implemented channel $\mathcal E_m$ with the ideal channel $\mathcal U_m$ on both the protected and the gauge qubits, allowing inputs entangled with a reference. We assume ideal encoding at the start and ideal recovery and decoding at the end. Each request, including the memory step $c=0$, is followed by one noisy round of check measurements and correction. The peak $n_{\rm peak}$ counts all simultaneously live qubits, including recovery ancillas, from the encoded input through the last noisy correction.

Commuting projectors of bounded weight and participation define the full space of distance $d$. The gauge action applies $P_h^{2^j c_i}$ to a distinct qubit for each $i$ and $1\le j<h$ and fixes any remaining gauge qubits. In particular, the restriction $V(\,\cdot\,\otimes|0^r\rangle)$ satisfies \eqref{eq:2.1a}. Ideal encoding takes polynomial time.

With unrestricted connectivity, each cycle has constant depth and $O(k)$ quantum and classical locations, and recovery may use non-Clifford gates. For $N$ physical clocks, compiling a request in advance takes $O(kN)$ ring operations, while loading the resulting controls is part of the noisy cycle. The input-independent fault set $F$ satisfies $\Pr[A\subseteq F]\le p_{\rm err}^{|A|}$ for every set $A$ of circuit locations. The constants in the resource and error bounds may depend on $h$ and $\eta$.

\begin{figure*}[t]
\centering
\includegraphics[width=\textwidth]{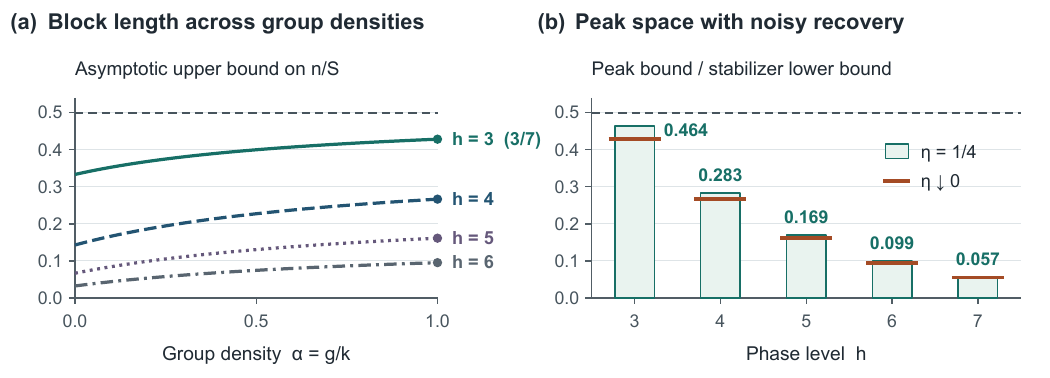}
\caption{\label{fig2}Block length and space for recovery. (a) The limiting upper bound \protect\eqref{eq:4.2} on $n/S$ as the slack in \protect\hyperlink{thm:2.3}{Theorem~2.3}(iii) decreases to zero, with group density $\alpha=g/k$. Here $S$ is the exact stabilizer minimum for detection without gauge qubits. Every fixed positive slack permits positive relative distance uniformly in $h$. The largest endpoint is $3/7$. (b) For individual control the bars show the asymptotic bound $(h+\eta)/(2^h-1)$ on peak space relative to the stabilizer lower bound with gauge qubits (\protect\hyperlink{thm:2.5}{Theorem~2.5}), at $\eta=1/4$. Horizontal ticks mark the limits as $\eta$ decreases to zero. The dashed lines mark one half.}
\end{figure*}

For $0<\eta<1/2$, $2(h+\eta)<2^h-1$, so the entire cycle fits in less than half the stabilizer detection bound (\hyperref[fig2]{Fig.~\ref*{fig2}}). For $T$ the lower bound is $7k+4$ with arbitrary gauge action. Without gauge qubits the exact minimum is $7k+7$.

\subsection{Exact encoding at short block lengths}\hypertarget{sec:IIF}{}

\hyperlink{thm:2.5}{Theorem~2.5} starts with encoded data. To quantify the cost of preparing them, we count each $T$ or $T^\dagger$ as one gate in an exact Clifford+$T$ circuit. Stabilizer ancillas, adaptive Pauli measurements, resets, and classical feedforward are allowed. A branch is nonzero if its completely positive map is nonzero. Write $N_T$ for its gate count in $T^{\pm1}$.

\par\addvspace{.7\baselineskip}\noindent\hypertarget{thm:2.6}{}\textbf{Theorem~2.6 (length and non-Clifford cost).} Let a binary subspace encoding $V$ of distance at least $d\ge2$ implement the $g$ groups by physical powers of $T$ as in \eqref{eq:2.1a} at $Q=8$, allowing a global phase for each request. Let $s_{\rm P}$ be the binary rank of the Pauli group fixing the code pointwise, $d_*$ the least odd integer at least $d$, and $\Pi=VV^\dagger$.

\par\smallskip\noindent \textbf{(i) Individual control.} For $g=k$, every nonzero branch of an exact encoder for $V$ satisfies
\begin{equation*}
\boxed{N_T\ge k+(n-k-s_{\rm P})-\frac{n}{c_d}},
 \quad c_d=3+\frac{3(d_*-2)}{4d_*-5}.
\tag{2.8}\label{eq:2.8}
\end{equation*}
The same bound holds on each nonzero accepting branch of a test whose accepted operation on all inputs is $\rho\mapsto\Pi\rho\Pi$.

\par\smallskip\noindent \textbf{(ii) Arbitrary partition.} For every $1\le g\le k$, every nonzero branch of an exact encoder for $V$ satisfies
\begin{equation*}
\boxed{N_T\ge\max\left\{\frac{3k-n}{4},\ g-\frac{n}{c_d}\right\}.}
\tag{2.9}\label{eq:2.9}
\end{equation*}
The first term uses only the joint $T$ request. The second follows by fixing all but one logical input per group to zero.

\par\smallskip\noindent \textbf{Encoding at the lengths in \eqref{eq:2.3}.} Inserting $n\le k+2g+o(k)$ into \eqref{eq:2.9} gives one bound that decreases with $g$ and another that increases. Weighting them by $2(c_d-2)/(3c_d-4)$ and $c_d/(3c_d-4)$ cancels the group count and gives
\begin{equation*}
N_T\ge\frac{c_d-3}{3c_d-4}\,k-o(k)
      \ge\frac{3k}{44}-o(k).
\tag{2.10}\label{eq:2.10}
\end{equation*}
The coefficient increases from $3/44$ at $d=2$ to $3/29$ as $d\to\infty$. For $g$ pairs at $n\le 2k+O(\log k)$, the joint gate alone gives $N_T\ge k/4-O(\log k)$, and for a rate-one family it gives $N_T\ge k/2-o(k)$. The construction for \eqref{eq:2.3} admits exact Clifford+$T$ encoding (\hyperlink{app:E.3}{Appendix~E.3}).

For individual control, $n-k-s_{\rm P}\ge0$ since the Pauli fixed space contains the code. At $n\le3k+O(\log k)$, \eqref{eq:2.8} gives $N_T\ge k/8-O(\log k)$ for detection and $N_T\ge k/6-O(\log k)$ for $d\ge4$. \hyperlink{sec:VD}{Section~V~D} treats two explicit encodings.

\section{The exact stabilizer length}\hypertarget{sec:III}{}

The construction explains why the parity correction in \eqref{eq:2.2a} is paid only once. Each group uses a block of $p$ qubits to record its parity and $D$ qubits for each input. A further $p$ qubits cancel the phase contributed by the checks. An odd group needs one more input fixed to zero, but its $D$ physical qubits can be shared by all odd groups. To prove optimality we have to recover this count without assuming that the logical basis follows the stabilizer generators.

\subsection{A shared block for phase cancellation}\hypertarget{sec:IIIA}{}

In the signed construction of Dastbasteh et al.~\cite[Theorem A.3 and Appendix A.1]{r17}, only one of two length-$p$ blocks depends on the logical parity. We keep a single copy of the other block and let each group choose the sign of its rotation there.

Use variables $y\in\mathbb F_2^{h-1}$ and $z\in\mathbb F_2$. For a bit $t$ define strings of lengths $p$ and $D$,
\[
L_y(t)=(t\oplus a\cdot y)_{a\in\mathbb F_2^{h-1}},
 \qquad
 S_y(t)=(t\oplus a\cdot y)_{a\ne0}.
\]
In this construction write $q_i(x)$ for the integer weight in group $i$ and $X_i=q_i(x)\bmod2$ for its parity. Concatenate the blocks in \hyperref[tabIII]{Table~\ref*{tabIII}} to form $Y(x,y,z)$.

\begin{table}[t]
\caption{\label{tabIII}Blocks of the minimizing CSS encoding. The same check variables $y,z$ serve every group.}
\centering\small
\renewcommand{\arraystretch}{1.12}
\begin{tabular}{@{}ll@{}}
\toprule
Multiplicity & Block \\
\midrule
Once for the whole code & $L_y(z)$ \\
Once if $\epsilon=1$ & $S_y(0)$ \\
Once per group $G_i$ & $L_y(z\oplus X_i)$ \\
Once per logical qubit $j$ & $S_y(x_j)$ \\
\bottomrule
\end{tabular}
\end{table}

Its length is $p+D\epsilon+pg+Dk$. Encode $|x\rangle$ as
\[
V|x\rangle=Q^{-1/2}\sum_{y,z}|Y(x,y,z)\rangle.
\]
The common long block determines $(y,z)$, after which the short blocks determine the input bits. Thus $Y$ is an injective binary linear map, and the superpositions are over cosets of $W=\{Y(0,y,z):y\in\mathbb F_2^{h-1},\,z\in\mathbb F_2\}$ in its image $H$. Every check column is nonzero, so $d_Z\ge2$. A word of $H\setminus W$ with $(y,z)\ne0$ has at least $p/2$ ones in the common block. With $(y,z)=0$ it has at least $D$ ones in a short block. Hence $d_X\ge2$. The XOR of matching bits in the common and group-$i$ long blocks is $X_i$. The corresponding two-site $Z$ product acts by $(-1)^{X_i}$, proving $d_Z=2$.

For $T$ and a single even group, ordering $a$ as $00,10,01,11$ and the rows as $x,y_1,y_2,z$ recovers the Bravyi--Haah matrix~\cite[Eqs. (24)--(25)]{r9}. Deleting one logical row gives the odd case. Both follow up to column order from Ref.~\cite[Table I, Cases 1 and 4]{r33} with $A=B=I_k$ and $c=\mathbf1_k$. Haah proved that odd powers of $T$ suffice for even $k$ without a Clifford correction~\cite[Lemma V.3 and Eqs. (VI.5)--(VI.6)]{r34}.

To address group $i$, put $K_i=2\lceil s_i/2\rceil$ and apply exponent $-1$ to its long block and its $s_i$ logical short blocks. For odd $s_i$, include the common short block with the same exponent. The common long block receives exponent $\eta_i=+1$ if $4\mid K_i$ and $-1$ otherwise. Denote the resulting vector of exponents, zero elsewhere, by $A_i$.

As in signed transversal constructions~\cite{r35}, cancellations depend on the signs of the physical rotations. For $y\ne0$, every long block has weight $p/2$ and $S_y(t)$ has weight $p/2-t$. The signed weight $A_i\cdot Y$ thus differs from $q_i(x)$ by $(\eta_i-1-K_i)p/2$, divisible by $Q=2p$. For $y=0$, the signs of multiples of $p$ are immaterial modulo $Q$, and
\[
A_i\cdot Y
 \equiv pz+p(z\oplus X_i)-(p-1)q_i(x)
 \equiv q_i(x)\pmod Q.
\]
This proves \eqref{eq:2.1a} term by term. For a general request use $\sum_i c_iA_i$ modulo $Q$. In particular the common short block carries the negative sum of the coefficients of the odd groups, independent of the requests on even groups.

For \eqref{eq:2.1b}, use the rows of the map $Y$ corresponding first to $x$, then to $(y,z)$, and take $a_i=A_i\bmod2$. Apply $h$ successive differences to the congruence $A_i\cdot Y\equiv q_i(x)\pmod Q$ along any list of unit directions in the variables, allowing repetitions. For a binary linear form $\ell$ lifted to integers, the difference $\Delta_v\ell(t)=\ell(t+v)-\ell(t)$ equals $\ell(v)(1-2\ell(t))$. Its $h$-fold difference at zero is therefore $(-2)^{h-1}$ times the product of its values on the directions. Dividing the congruence by $2^{h-1}$ leaves precisely \eqref{eq:2.1b} modulo two. For the single generator at $g=1$, every entry of $A_1$ is odd, so $a_1=\mathbf1$.\nobreak\hfill$\square$

\subsection{Phases available to a stabilizer code}\hypertarget{sec:IIIB}{}

A transversal implementation may use angles finer than $2\pi/Q$, and its axes may change with the request. The classification of transversal stabilizer gates~\cite{r36} and work on physical $T$ gates~\cite{r37} and diagonal channels~\cite{r38} suggest counting phases in a suitable basis. For grouped gates that basis must work for all $g$ generators at once.

After removing Bell factors, \hyperlink{thm:A.2}{Lemma~A.2} supplies a common local Clifford frame in which the representatives preserve or exchange the two basis states at each site, up to phases. Generator $i$ has logical trace $2^{k-s_i}(1+\omega)^{s_i}\ne0$. Expanding the code projector in stabilizers shows that some stabilizer has the same pattern of exchanges as the representative. Multiplying by it makes the representative diagonal without changing its action on the code.

In this basis the occupied binary strings form an affine space. Translate it to a linear space $H$, and let $W$ consist of the bit flips of stabilizers. Each coset of $W$ in $H$ supports one code line, so a diagonal product preserves the code precisely when its phase is constant on each coset. Sites with equal columns in a generator matrix of $H$ always carry equal bits. Adding their angles leaves $N\le n$ distinct nonzero columns, each of which has a nonzero check column in $W$ by detection.

Let $\mathcal D$ be the group of diagonal logical actions modulo global phases. Its cyclic factors have orders $2^{h_\ell}$. For each $s$, let $a_s$ count the factors of order at least $2^s$. A factor of order eight enters the first three counts, contributing $1+2+4$ sites. In the presence of an order-$Q$ request, the bound is
\begin{equation*}
N\ge \sum_{s=1}^{h}2^{s-1}a_s+p.
\tag{3.1}\label{eq:3.1}
\end{equation*}
The final $p$ sites come from the checks. For a joint $T$ gate, they account for four of the eight sites in the constant term of the Bravyi--Haah length.

To see where the powers of two enter, lift each binary string to an integer vector and form two lattices,
\[
\begin{aligned}
 \Gamma&=\operatorname{span}_{\mathbb Z}\{u:u\in H\},\\
 L&=\operatorname{span}_{\mathbb Z}\{(u\oplus w)-u:u\in H,\ w\in W\}.
 \end{aligned}
\]
Angles measured in turns preserve the code if they annihilate $L$ modulo one and act trivially if they annihilate $\Gamma$. Hence $\mathcal D$ is the character group of $\Gamma/L$~\cite{r39}. Each additional binary difference brings a factor of two, just as in \hyperlink{sec:IIIA}{Sec.~III~A}. \hyperlink{thm:B.1}{Theorem~B.1} tracks this divisibility through the quotient to count the columns required by each cyclic order. \hyperlink{thm:C.1}{Theorem~C.1} uses the nonzero check columns to bound the remaining contribution to \eqref{eq:3.1}.

\subsection{Phases required by the logical gates}\hypertarget{sec:IIIC}{}

We now count how many phases the code must supply. An arbitrary encoding can mix logical eigenvectors within degenerate eigenspaces, but it preserves their multiplicities. Raise each group generator to the power $2^{h-2}$ and normalize its phase on the zero coset to one. For coefficients $c_i$ modulo four, the normalized trace of the resulting product agrees up to a fourth root of unity with
\begin{equation*}
\prod_i\left(\frac{1+\mathrm i^{c_i}}2\right)^{s_i}.
\tag{3.2}\label{eq:3.2}
\end{equation*}
When all $c_i$ are odd, the magnitude $2^{-k/2}$ records the number of logical qubits. Setting any one $c_i$ to two makes the trace vanish. These independent ways of forcing a zero record the number of groups.

Paulis in the stabilizer centralizer translate the cosets of $W$. The fourth-root phases in \eqref{eq:3.2} and their normalized translates therefore belong to the subgroup of $2^{h-2}\mathcal D$ killed by four. The subgroup has order $2^{a_{h-1}+a_h}$. \hyperlink{thm:D.2}{Lemma~D.2} bounds this order from below using the valuation of the normalized trace at $1+\mathrm i$ and its zeros under changes of the coefficients. Combining the trace estimate with the $g$ independent logical parities, \hyperlink{thm:D.1}{Theorem~D.1} gives
\[
a_h\ge g,\qquad a_{h-1}+a_h\ge k+g.
\]
Pure $Z$ operators supply $a_1\ge k$. Since $a_s$ decreases weakly with $s$, the cost before the last $p$ sites in \eqref{eq:3.1} is at least
\[
\begin{aligned}
 k+(p-2)a_{h-1}+p a_h
 &\ge k+(p-2)(k+g)+2g\\
 &=Dk+pg.
 \end{aligned}
\]
Restoring the last $p$ sites gives \eqref{eq:2.2a} when every group is even.

For an odd group, complementation supplies the missing information. Let $F_i$ be the row of physical angles after merging, in units of $1/Q$ turn. If $F_i\mathbf1\notin2\mathbb Z$ for some $i$, \hyperlink{thm:C.1}{Theorem~C.1} gives at least $2p$ sites in place of the final $p$ in \eqref{eq:3.1}. Otherwise, if $\mathbf1\in H$, complementation would leave each fourth-root trace equal to its conjugate up to sign. An odd group has a trace with both real and imaginary parts nonzero. Hence adjoining $\mathbf1$ enlarges $H$ by one dimension, with the same check space and the same number of physical columns. \hyperlink{thm:D.1}{Theorem~D.1} then gives the count above with $k+1$ in place of $k$.

Keeping the check dimension in the count gives $N\ge S+m-h$, where $m=\dim W$. \hyperlink{app:D.4}{Appendix~D.4} shows what happens when a stabilizer code with individual control ($g=k$) attains the detection minimum $n=S$. In a common local Clifford frame, each nonzero check label occurs exactly $k+1$ times and powers of $P_h$ implement all requests.

For $d\ge3$ two distinct retained columns cannot have the same check label, since their $Z$ product would act as a nonconstant logical sign. In this case the check contribution gives $S_{+}+m-h\le N\le2^m-1$, which explains the logarithmic correction in \eqref{eq:2.2b}.

\subsection{A direct bound from overlap parities}\hypertarget{sec:IIID}{}

A distillation block can allow a subsequent Clifford correction~\cite[Lemma 2]{r9}. Its overlap constraints \eqref{eq:2.1b} retain only the highest binary differences of the phase equations, whereas the lattice count uses lower differences as well. We can recover the same minimum directly from the overlaps.

Let $A$ be the span of the masks. The pairings $\beta_a(u,v)=a\cdot(u*v)$ have common radical $W$ in $H$, since pairing with a logical row under its own mask reads out the corresponding coefficient. Every masked product of at most $h$ rows including a check has even weight. With $B$ diagonal and its entries given by a generic linear combination of check rows, form $V_i=H+BH+\cdots+B^iH$. Orthogonality to masked products forces these spaces to grow. If the common radical has codimension $r$, \hyperlink{thm:D.3}{Lemma~D.3} gives $n\ge Dr+pg+p+m-h$. If a mask has odd weight on a set of identical check columns, \hyperlink{thm:D.4}{Lemma~D.4} raises this bound by $p-1$. Otherwise an odd group permits the same enlargement to $r=k+1$ as above. This proves the matrix minimum without choosing physical angles.

\section{Coherent storage of group weights}\hypertarget{sec:IV}{}

\subsection{Phase labels and the information left to encode}\hypertarget{sec:IVA}{}

A general code can store the phase label and the information within its eigenspace separately. He et al.~\cite[Theorems III.2 and III.4]{r70} describe the phase sectors of a diagonal transversal gate on a general code. Assign distinct indices $j(x)$ to inputs with the same phase label $q(x)$ and reuse the indices across labels. This freedom to choose the code space also occurs in nonadditive and codeword stabilized constructions~\cite{r40,r41}. The number of index bits is
\[
b=\left\lceil\log\max_t|q^{-1}(t)|\right\rceil.
\]
Once all but one bit in each group are known, the group's residue determines the missing bit. Thus $b\le k-g$. A singleton supplies exactly one bit through its residue. Before rounding, the saving per large group approaches $\log Q$ bits at fixed $Q$.

For six singletons, $b=0$. The construction of Wu, Lin, and Cheng~\cite[Lemma S4]{r12} illustrates how to read the six labels without revealing any of them at a single site. Set $Q=8$ and $\sigma_i=1$ for $i\le3$ and $\sigma_i=-1$ otherwise. Encode $|x\rangle$ by the equal superposition over $v\in\mathbb Z/8$ of the binary digits of
\[
(x_1+v,\ldots,x_6+v,v,v-\textstyle\sum_i\sigma_i x_i).
\]
Every register has a uniform marginal. Since $\sum_i\sigma_i=0$, the last register is a linear combination of the other seven with unit coefficients. Any seven registers determine $x$ and $v$, so a one-site flip has zero matrix elements within the code. Together these facts give single-qubit error detection. Applying $T,T^2,T^4$ to the three digits of a register implements the phase of its value modulo eight. Subtracting the phase of register seven from that of register $i$ reads $x_i$, giving individual control on 24 qubits.

For an arbitrary partition we protect the $g$ residues in $g+O(d\log(2+g/d))$ cyclic registers and store the index in a quantum memory (Appendices~\hyperlink{app:E.1}{E.1}--\hyperlink{app:E.3}{E.3}). For $T$, the leading cost is $b+3g\le k+2g$. At distance two, four input bits can share a shift, and the four carries have even parity, so they fit into three bits. The resulting module uses eleven sites for four inputs, plus a fixed overhead shared by all modules.

\subsection{Restoring a uniform joint pulse}\hypertarget{sec:IVB}{}

In the 24-qubit example, a register receives three different rotations. A uniform joint pulse imposes an additional constraint. Every occupied physical string must have weight $|x|$ modulo $Q$. Storing the discrepancy in a single register could reveal logical information to a local error. We split it into $d$ cyclic summands, encoding each $a$ as a unary string of weight $a$ on $Q-1$ sites. For a data term $|y\rangle$ we append
\[
Q^{-(d-1)/2}
 \sum_{a_1+\cdots+a_d=|x|-|y|\bmod Q}
 |a_1,\ldots,a_d\rangle.
\]
Every term now has the required total weight modulo $Q$. In the Fourier basis each summand of the auxiliary state carries the same Fourier label in $d$ registers. An error of weight below $d$ misses at least one register, eliminating cross terms between distinct labels. The surviving terms compress to scalars on the original memory (\hyperlink{thm:E.1}{Lemma~E.1}). The $(Q-1)d$ additional sites therefore restore uniformity while preserving distance and all independent diagonal readouts.

For a single group, this gives a uniform $T$ gate at rate tending to one even as the distance grows sublinearly. The stabilizer supremum is $1/3$ by \hyperlink{thm:2.1}{Theorem~2.1} and Ref.~\cite{r18}. For arbitrary partitions, we can also pack the weights and $k-g$ remaining bits into $g+\lceil(k-g)/h\rceil$ logical registers. Protecting these registers with the sparse checks of \hyperlink{sec:V}{Sec.~V} before compensation gives efficient ideal recovery (\hyperlink{app:E.6}{Appendix~E.6}).

\subsection{The entropy lost to independent control}\hypertarget{sec:IVC}{}

Why must the number of groups be sublinear to approach rate one? Squaring the monomial representatives of \hyperlink{thm:A.3}{Lemma~A.3} implements the logical $S=T^2$ gates in a common diagonal basis. Each measurement outcome in that basis obeys $g$ linear phase equations. Projecting the coefficients onto their finite $2$-primary component and reducing modulo four yields $g$ pivot sites. Their outcomes satisfy $Y_P=\widetilde t+Z\bmod4$, where $\widetilde t=\psi(t(X)/4)$ is a homomorphic image of the logical residues. The shift $Z$ is determined by the other $n-g$ outcomes and a balancing bit.

To balance the outcomes, toss a fair coin $C$. On heads, complement the input before encoding and every outcome after measurement. Detection makes the original one-site marginals independent of the input. Each resulting bit is therefore fair conditional on $X$. For either value of $C$, the state averaged over the uniform input is the normalized code projector, so $H(Y\mid C)\ge k$.

Write $\widetilde t_i=2a+b'$ in binary. The parity of $Z_i$ is fair conditional on the entire vector $\widetilde t$. The high bit of $Z_i$ reveals $a$ for even parity and $a\oplus b'$ for odd parity. Together those two quantities determine $\widetilde t_i$. The chain rule gives $H(\widetilde t\mid Z)\le H(\widetilde t)/2\le H(t(X))/2$. Adding the $n-g$ nonpivot bits proves \eqref{eq:2.5} (\hyperlink{app:E.4}{Appendix~E.4}).

\subsection{A rate law for a uniform rotation}\hypertarget{sec:IVD}{}

The $(Q-1)d$ sites used for compensation suggest a constraint that holds for any uniform joint layer. If all $Q$ logical eigenvalues occur, the occupied physical weights must span an interval of width at least $(Q-1)d$. The dimension available near the ends of that interval limits the rate.

\par\addvspace{.7\baselineskip}\noindent\hypertarget{thm:4.1}{}\textbf{Theorem~4.1 (optimal rate with growing phase order).} Let $Q=Q(n)\to\infty$, $Q=o(n)$ and $2\le d=d(n)\le n$. Suppose $Qd/n\to\tau\in[0,1)$. The optimal asymptotic rate of general binary codes for a uniform joint layer is
\begin{equation*}
\mathcal R(\tau)=H_2\!\left(\frac{1-\tau}{2}\right).
\tag{4.1}\label{eq:4.1}
\end{equation*}
More precisely, the limsup of $k/n$ is at most $\mathcal R(\tau)$. For any $0<R_*<\mathcal R(\tau)$, take $k=\lfloor R_*n\rfloor$ and any sequence of partitions of these $k$ inputs with $g\log Q=o(n)$. For all sufficiently large $n$ a single isometry of distance at least $d$ implements the uniform joint request and every group request by physical powers of $U_Q$. If $Qd/n$ instead tends to a limit at least one, no positive rate is possible even for the uniform joint request alone.

The positive rate in \eqref{eq:4.1} relies on the freedom to choose a general code. For dyadic orders the stabilizer rate vanishes in this limit by \hyperlink{thm:2.1}{Theorem~2.1}.

Along any subsequence of positive limiting rate, $k\ge Q-1$ eventually because $Q=o(n)$. Choose a unit code vector from each of the $Q$ eigenspaces of the joint gate. In the vector of eigenvalue $\omega^t$ let $p_{t,w}$ be the probability of physical weight $w$. Uniformity restricts $w$ to one residue class modulo $Q$. All these vectors have identical moments of the weight through degree $d-1$, since each such moment is the expectation of a sum of operators supported on fewer than $d$ sites. Consequently
\[
(1+z+\cdots+z^{Q-1})^d
 \quad\text{divides}\quad \sum_{t,w}p_{t,w}z^w.
\]
Every nontrivial $Q$th root is a zero of multiplicity at least $d$. This use of weight polynomials is related to permutation-invariant constructions~\cite{r42,r43}.

Each logical eigenspace has dimension at least $2^{k-Q+1}$. If the two tails outside $[a,n-a]$ together contain fewer basis states than this, all $Q$ vectors can be chosen to avoid both tails. Their weights must still span at least $(Q-1)d$, so $a\le[n-(Q-1)d]/2$. The exponential growth rate of the binomial tail at this boundary gives the entropy in \hyperref[fig1]{Fig.~\ref*{fig1}}(c). Conversely, center the coefficients of $(1+z+\cdots+z^{Q-1})^d$ in the weight interval and normalize them to mass one in each residue class. They give exactly the required common moments (\hyperlink{app:F}{Appendix~F}). \hyperlink{app:G}{Appendix~G} distributes each coefficient over separated strings of the corresponding weight.

\subsection{Site-dependent rotations}\hypertarget{sec:IVE}{}

The span constraint comes from measuring just one observable, the total physical weight. With site-dependent powers we can use several linear functions of the same string. For dyadic orders, the number of bits needed to label an input is at most
\[
b+hg\le k+(h-1)g.
\]
\hyperlink{app:G}{Appendix~G} assigns these labels to strings with matching moments. A random affine map works for most labels. A superposition of auxiliary strings shifts each requested label into the usable set. Matching low-order moments on both blocks prevents local measurements from revealing the input. For example, a label length of at most $0.66n$ permits $d=\lceil n/100\rceil$ at sufficiently large $n$ (\hyperlink{thm:G.2}{Theorem~G.2}).

For the converse, \hyperlink{thm:A.3}{Lemma~A.3} gives representatives of the squared requests in a common diagonal basis. These implement $2^{(h-1)g}$ distinct logical actions. For any two of them the sum of the local angular distances, measured in turns, is at least $\lfloor d/2\rfloor$. A smaller separation would force two distinct logical eigenstates to have identical low moments on too few spectral points, contradicting interpolation~\cite{r39}. At fixed positive relative distance, a grid of sufficiently fine constant mesh separates all the requests. Counting grid cells in \hyperlink{thm:G.1}{Lemma~G.1} gives $n=\Omega_\delta(hg)$, which together with $n\ge k$ proves the converse order in \hyperlink{thm:2.3}{Theorem~2.3}(iii).

For fixed $h$ and $g/k\to\alpha$, the upper bound on $n/S$ from this construction tends, as the relative distance decreases to zero, to
\begin{equation*}
\frac{1+(h-1)\alpha}{2^{h-1}-1+2^{h-1}\alpha}.
\tag{4.2}\label{eq:4.2}
\end{equation*}
The ratio in \eqref{eq:4.2} increases with $\alpha$ and reaches $h/(2^h-1)$ at individual control. The largest such endpoint is $3/7$ at $h=3$. The choice of slack and distance in \hyperlink{app:G.6}{Appendix~G.6} works for every $h$ and every partition. For fixed $h$, \hyperlink{sec:V}{Sec.~V} attains the same limiting upper bound at individual control with recovery ancillas included.

\section{Space during recovery and the cost of encoding}\hypertarget{sec:V}{}

A cyclic register of order $2^h$ holds $h$ binary digits. The construction in \hyperlink{sec:IVB}{Sec.~IV~B} packs data into the available digits. For individual control, one protected bit per register suffices. Leaving the higher digits free lets a single set of sparse checks protect the entire register during repeated requests. Fixing them to zero selects a subspace on which we can bound the cost of initialization.

\subsection{The stabilizer bound with a gauge subsystem}\hypertarget{sec:VA}{}

A gauge rotation can make the trace argument of \hyperlink{sec:III}{Sec.~III} inconclusive. For example, the eight-level clock phase $Z_8=T\otimes T^2\otimes Z$ (low digit first) has trace zero although its action on the low digit has nonzero trace. In the common Pauli frame of \hyperlink{thm:A.2}{Lemma~A.2} the monomial representatives translate $E=H/W$. Let $R_0$ be the protected requests realized by representatives fixing every coset line. Squaring cancels each translation, so $2R^k\subseteq R_0$. Write $\ell=\log_2|R^k/R_0|$ for the number of independent binary choices left in the quotient.

To bound $\ell$, restrict to the subgroup fixing each coset line. Its characters fall into classes labeled by the parity of the protected input relative to a gauge character. Conjugation preserves these classes. As the input runs over all binary strings, each gauge eigenvector contributes once to every parity class. A class therefore contains $2^r$ coset lines on which the translation group acts freely, giving $\ell\le r$.

Now cancel the flips of a representative of each coset of $R_0$ with a Pauli in the centralizer. \hyperlink{app:H.1}{Appendix~H.1} shows that the resulting diagonal parts still distinguish the cosets after taking the $Q/4$ power and factoring out certain gauge phases and signs. A collision would give a protected request with an odd entry but order at most $Q/2$. The check contribution and the equality case of this count give $n\ge(Q-1)k+p$.

\subsection{Sparse checks on cyclic registers}\hypertarget{sec:VB}{}

\begin{figure*}[t]
\centering
\includegraphics[width=\textwidth]{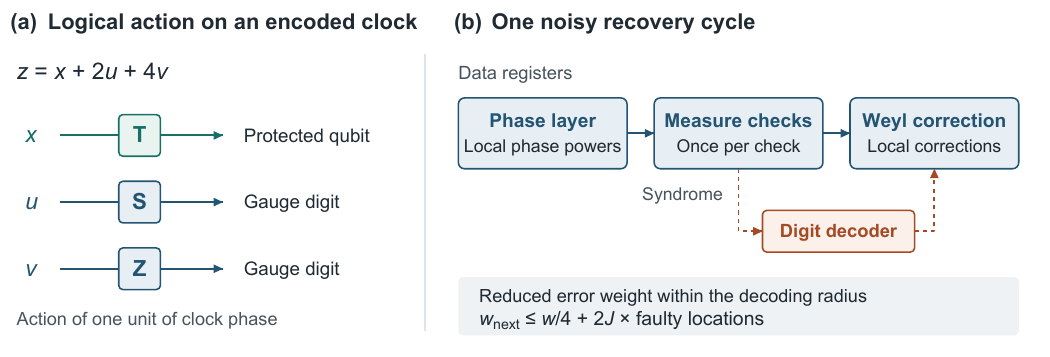}
\caption{\label{fig3}Individual $T$ gates on encoded clocks. (a) The low digit $x$ is protected. The gauge digits $u,v$ undergo $S=T^2$ and $Z$, respectively, and may start in any state. (b) Each phase layer is followed by one measurement of each check. The decoder uses this syndrome to select a Weyl correction. Solid arrows follow the data, and dashed arrows carry classical information. Within the decoding radius the ideal cycle reduces the error weight to at most one quarter of its incoming value. A fault can reach at most $J$ data registers, each contributing at most two units of weight.}
\end{figure*}

Call a register with basis $|z\rangle$, $z\in\mathbb Z/Q$, a clock~\cite{r44}. Its phase operator $Z_Q$ multiplies $|z\rangle$ by $\omega^z$, while its shift $X_Q$ adds one modulo $Q$. The shift generates binary carries, whereas the phase factors into one-qubit rotations. For example, at $Q=8$ write $z=x+2u+4v$. Then
\[
\omega^{x+2u+4v}=\omega^x\,\mathrm i^u(-1)^v.
\]
One unit of logical clock phase applies $T$ to the protected digit and known $T^2$ and $Z$ rotations to the gauge digits (\hyperref[fig3]{Fig.~\ref*{fig3}}), even when the latter are entangled with the protected input or a reference.

Quantum low-density parity-check codes achieve positive rate with distance of order $\sqrt n$~\cite{r45} or linear distance~\cite{r46,r47}. To protect the clocks, we start from the four-partite quantum Tanner construction~\cite{r47,r48} and lift the local binary generators and their duals to $[I\ P]$ and $[-P^\top\ I]$ over $\mathbb Z/2^h$. With this sign the two matrices remain orthogonal over the ring, so the shift and phase projectors commute on the entire binary block.

On $N$ clocks, two Smith reductions identify at least $(1-2\rho)^2N$ free logical clocks without changing the measured checks. Here $\rho$ and $1-\rho$ are the constituent rates. If $\Lambda$ reads out $k$ of these logical coordinates, then the physical exponents $\Lambda^\top c$ implement request $c$. As $\rho$ decreases, $N/k$ can be made arbitrarily close to one, at $h$ qubits per physical clock.

To transfer the distance bound through the carries, take a short shift error with zero syndrome. Its reduction modulo two is a short binary cycle. By the local expansion estimate of \hyperlink{thm:H.1}{Lemma~H.1}, we can write the cycle as a sum of checks with a number of terms proportional to its weight. Subtracting their lifts and dividing the even remainder by two enlarges the support by at most a constant factor. For fixed $h$, a sufficiently small initial relative weight therefore allows all $h$ steps. The dual argument handles phase errors. Expanding qubit errors in clock Weyl operators gives linear distance on the full checked space.

\subsection{One noisy round per request}\hypertarget{sec:VC}{}

Single-shot recovery uses one noisy syndrome to control the residual data error~\cite{r49,r50}. Bharti et al.~\cite[Theorem 4.1]{r71} analyze recovery between prescribed Clifford layers assuming reliable classical processing. Zhang and Liu~\cite[Appendix B.3]{r72} use partial parallel decoding in a binary quantum memory.

We first analyze decoding with a noisy syndrome, then allow faults throughout the circuit, including the classical controller. On binary Tanner codes, a fixed number of iterations of the parallel decoder of Gu et al.~\cite[Theorem 4.20]{r48} suffices to make the coefficient of the incoming error arbitrarily small. Carries couple successive digits of a clock, so we decode the least significant digit first. We subtract the syndrome of the lifted correction and divide each resulting residue by two, rounding down, before decoding the next digit.

Write $y=He+D_{\rm syn}$ over $R$, with $H$ the relevant check matrix, $e$ the incoming error, and $D_{\rm syn}$ the measurement error. Let $\mathcal S$ be the row module of the opposite check matrix and $|e|_{\mathcal S}=\min_{s\in\mathcal S}|e+s|$. A residual low bit can affect only neighboring checks at the next digit. Bounded participation and the short-cycle estimate thus control the syndrome change at each division. For fixed $h$, choosing a sufficiently strong binary contraction yields the correction $\widehat f$ of \hyperlink{thm:H.2}{Lemma~H.2}, with
\[
|e-\widehat f|_{\mathcal S}\le |e|_{\mathcal S}/4+B|D_{\rm syn}|,
\]
for $|e|_{\mathcal S}+|D_{\rm syn}|\le cN$, with constants $B,c>0$. All passes reuse the same measurement record.

The circuit must acquire the syndrome and act on it within the same space budget~\cite{r51,r52,r53}. We color intersecting checks differently, split each color into batches, and reset the ancillas between batches. For any fixed $\xi>0$, a budget of $\xi N$ ancillas suffices at large $N$. The number of batches depends on $\xi$ and the local codes but is independent of $N$, giving a constant-depth cycle. At $h=3$, each active check needs three control qubits and one clean work qubit.

For circuit noise we first apply this contraction to the ideal cycle with $D_{\rm syn}=0$. Let $w$ be the sum of the reduced shift and phase weights. Conjugating a Weyl error by a request changes only its phase. A fault anywhere in the cycle, including measurement or classical processing, reaches at most $J$ data registers through the remaining ideal operations. Expanding on those registers in the Weyl basis gives, term by term for $u$ faults,
\[
w_{\rm next}\le w/4+2Ju.
\]
Conditional on the input-independent fault set, the faulty operations may couple coherently through a common environment. Keeping the discarded measurement records in a dilation makes the expansion coefficients independent of the logical input (\hyperlink{app:H.5}{Appendix~H.5}).

Choose $\theta>0$ so that at most $\theta N$ faults per cycle keep every term within the decoding radius. If there are at most $L_*N$ locations per cycle, local stochastic noise bounds the probability of exceeding this budget by
\[
\left(\frac{\mathrm e L_*p_{\rm err}}{\theta}\right)^{\lfloor\theta N\rfloor+1}.
\]
Below a constant threshold, this probability is exponentially small. Ideal final recovery corrects every pattern within budget. A union bound over $m$ cycles gives \eqref{eq:2.7}.

\subsection{What the shorter block costs to prepare}\hypertarget{sec:VD}{}

The proof returns to the translations of \hyperlink{sec:III}{Sec.~III}. Let $t$ count independent shifts $V|x\rangle\mapsto V|x\oplus u\rangle$ that physical Paulis realize up to an $x$-dependent phase. Apply the encoder or the code projector to half of a maximally entangled state. Its stabilizer nullity~\cite{r23} counts the independent Pauli stabilizers lost in preparing the resulting state. Each $T^{\pm1}$ can remove at most one. Counting those that survive gives $N_T\ge n-s_{\rm P}-t$ for an encoder and, under individual control, for an accepted projection (\hyperlink{app:I.1}{Appendix~I.1}).

Flipping a bit with exponent $a_j$ adds $a_j$ to the phase exponent if the bit was zero and subtracts $a_j$ if it was one. For a fixed translation, the sum must equal the logical phase change on every string supporting a given input. For the joint $T$ gate, comparing a zero input with a single excitation forces the flips on odd-exponent sites to distinguish all $t$ translation directions. Comparing strings for the same input gives the overlap constraints of \hyperlink{app:I.4}{Appendix~I.4}, which imply $n\ge4t-k$. The encoder must supply at least $k-t$ non-Clifford gates, giving the first term in \eqref{eq:2.9}.

Individual requests impose an equation for each input bit. As in \hyperlink{sec:IIID}{Sec.~III~D}, products of flip patterns then obey orthogonality relations that force at least $3t$ sites. Near this length many sites respond to only one translation coordinate. Distance and the phase equations modulo eight increase the lower bound to $c_dt$ (Appendices~\hyperlink{app:I.2}{I.2} and \hyperlink{app:I.3}{I.3}). Restricting to one input per group gives the second term in \eqref{eq:2.9}.

\par\smallskip\noindent \textbf{Application to the online code.} In the construction of \hyperlink{thm:2.5}{Theorem~2.5} at $h=3$, put $V_{\rm fix}|x\rangle=V(|x\rangle\otimes|0^r\rangle)$. Every $B(c)$ fixes $|0^r\rangle$, and scalar compression on the full checked space passes to this subspace. Thus $V_{\rm fix}$ satisfies \eqref{eq:2.1a} and has distance $\Omega(k)$. Using $1/c_d=4/15+O(1/k)$ and $n\le(3+\eta)k$ in \eqref{eq:2.8} gives
\begin{equation*}
N_T\ge \frac{3-4\eta}{15}\,k-O(1)
 \qquad(0<\eta<3/4).
\tag{5.1}\label{eq:5.1}
\end{equation*}
Equation \eqref{eq:5.1} applies to each nonzero branch of the encoder for $V_{\rm fix}$ and each nonzero accepting branch of its projection test. It also applies to the encoder for $V$, since supplying $|0^r\rangle$ preserves every nonzero branch (\hyperlink{app:I.4}{Appendix~I.4}). The online circuit measures checks of the larger space.

\par\smallskip\noindent \textbf{An example attaining linear cost.} The distance-two code of \hyperlink{thm:2.3}{Theorem~2.3}(iv) uses $11\lceil k/4\rceil+24$ sites. In the readout \eqref{eq:E.7}, $P^{-1}(V_1-V_0)=\operatorname{diag}(-1,-1,1,1)$, so only the selected bit of $u$ and the shared seed bit $a$ carry odd exponents. A single logical $T$ thus needs at most two $T^{\pm1}$ gates. In the same module, every physical Pauli that acts as a logical translation has zero shift. \hyperlink{app:I.5}{Appendix~I.5} shows that encoding and the accepted projection each require at least $k$ such gates and gives circuits of cost $O(k)$ for both tasks.

\section{Discussion}\hypertarget{sec:VI}{}

The cost of splitting a group of $T$ targets is fixed by the new group count and a single parity bit. The same formula determines the optimal width of one triorthogonal matrix. A full distillation protocol also pays for postselection and for combining blocks~\cite{r54}. At distance three, distinct physical columns require distinct check labels. Can a stabilizer family attain $S+O(\log k)$ at fixed phase order and distance three for every partition?

A general code can devote most of the block to information within degenerate eigenspaces when $g=o(k)$. For individual control every logical string has its own phase label. Here the optimal detection rate lies between $4/11$ and $2/3$, while our construction at growing distance reaches $1/3$. Can sharing carries as in the eleven-site module improve the rate at growing distance?

Reusing ancillas preserves the leading space advantage through noisy recovery. The time between layers depends on how many checks can be measured at once and how quickly the controller returns their outcomes. Initialization poses a different problem. For a few large groups the joint pulse gives the stronger encoding bound in \eqref{eq:2.9}. For many small groups the individual requests dominate. Equation \eqref{eq:2.10} gives a common lower bound across this crossover. For $g/k\to\alpha$, what is the minimum asymptotic $T$ count per input for exact encoding at distance two and length $n\le k+2g+o(k)$?

\section*{Data availability}

The constructions and proofs are given in the text and appendices. The verification programs in Ref.~\cite{r55} reproduce finite examples of the stabilizer blocks, cyclic encodings, and recovery operations. \hyperlink{app:I.5}{Appendix~I.5} describes a direct finite check of the compensated eleven-site module.

\section*{Author Contributions and AI Use Disclosure}

Qiwei Zhang and Weijian Liu contributed jointly to this work. The authors directed the use of OpenAI GPT-6.3 Astra for research assistance, manuscript and figure preparation, and code review. Checks included comparisons with the cited literature and exact enumeration of finite examples. The authors take full responsibility for the analysis, results, references, code, and final manuscript.

\appendix
\renewcommand{\thesubsection}{\thesection.\arabic{subsection}}
\section*{Guide to the appendices}

Appendices~\hyperlink{app:A}{A}--\hyperlink{app:D}{D} prove \hyperlink{thm:2.1}{Theorem~2.1} and \hyperlink{thm:2.2}{Corollary~2.2}. \hyperlink{app:A}{Appendix~A} gives common local bases, B and C count physical columns, and D derives the spectral and overlap bounds. \hyperlink{app:E}{Appendix~E} proves \hyperlink{thm:2.3}{Theorem~2.3}(i), (ii), and (iv) and \hyperlink{thm:2.4}{Theorem~2.4}. Appendices~\hyperlink{app:F}{F} and \hyperlink{app:G}{G} prove \hyperlink{thm:4.1}{Theorem~4.1}, and G also proves \hyperlink{thm:2.3}{Theorem~2.3}(iii). \hyperlink{app:H}{Appendix~H} gives the gauge bound and noisy recovery circuit of \hyperlink{thm:2.5}{Theorem~2.5}. \hyperlink{app:I}{Appendix~I} proves the encoding and projection bounds of \hyperlink{thm:2.6}{Theorem~2.6} and analyzes the eleven-site modules of \hyperlink{app:E.3}{Appendix~E.3}.

\section{Common local bases}\hypertarget{app:A}{}

The diagonal phase count in Appendices~\hyperlink{app:B}{B} and \hyperlink{app:H.1}{H.1} requires a common local Clifford frame, so that Pauli checks remain Pauli checks. For the entropy and precision bounds in Appendices~\hyperlink{app:E.4}{E.4} and \hyperlink{app:G.1}{G.1} any common product basis suffices.

We use the part of Wirthm\"{u}ller's local classification~\cite[Theorem 3]{r56} needed here. Kuehnke and Eisert~\cite[Corollary 10]{r57} obtain representatives diagonal up to Paulis for indecomposable stabilizer codes of distance at least two with a physically non-Clifford transversal gate. Their result~\cite[Theorem 22]{r57} gives a CSS reduction under a full logical action condition. We allow decomposable codes and seek representatives for a prescribed logical $2$-group, possibly acting on a protected subsystem.

A product unitary is \textbf{monomial} in a product basis if each one-qubit factor is diagonal or antidiagonal. Equivalently, each factor preserves the corresponding unsigned Bloch axis. Write $\mathcal S$ for the signed Pauli stabilizer and $\Pi=|\mathcal S|^{-1}\sum_{s\in\mathcal S}s$ for the code projector.

\par\addvspace{.7\baselineskip}\noindent\hypertarget{thm:A.1}{}\textbf{Lemma~A.1.} Remove the Bell state factors of a binary stabilizer code. At each remaining site covered by a stabilizer support, either all code-preserving product unitaries act locally by Cliffords or they all preserve a common unsigned Pauli axis. If the code detects single-site errors, every remaining site is covered.

\par\smallskip\noindent \emph{Proof.} A site outside all stabilizer supports carries an unconstrained qubit, which precludes single-site detection on the full code space. If two stabilizers supported on a pair anticommute locally at both sites, they fix a Bell state up to local Cliffords. Their Pauli centralizer on that pair consists of their products up to phase. Multiplying the other generators by these stabilizers therefore clears the pair and exhibits the Bell state as a tensor factor.

Every code-preserving product must preserve the Bell line. We can delete the pair and absorb its scalar into a remaining factor since $k\ge1$. Conversely, a product on the reduced code extends by identity. This reduction preserves distance and protected detection. Compressing an error against the Bell state gives an operator on the remaining sites of its support, and every error on those sites extends by identity. Repeat until no Bell pair remains.

Fix a covered site $j$ and a minimal stabilizer support $\Omega$ among those containing $j$, ordered by inclusion. The part of $\Pi$ supported exactly on $\Omega$ is invariant under every code-preserving product, since local conjugation preserves the identity and traceless subspaces separately. If all terms in this part have the same unsigned Pauli factor at $j$, the sum is a nonzero simple tensor across the cut at $j$. Invariance forces the local factor to preserve that axis. This includes sites fixed in a one-qubit state.

Otherwise choose two terms with distinct axes at $j$. Their axes differ everywhere on $\Omega$, since cancellation at another site in their product would give a smaller support containing $j$. The product supplies a third term. Any further term would differ everywhere from the two whose axes at $j$ differ from its own. It must therefore coincide with the remaining term, including its sign since $-I\notin\mathcal S$. Commutation makes $|\Omega|$ even, and Bell removal gives $|\Omega|\ge4$.

Pick $j'\in\Omega\setminus\{j\}$. Contract the invariant sum against arbitrary tensors on $\Omega\setminus\{j,j'\}$. The resulting span consists of the three paired Pauli tensors on $j,j'$, since the complementary tensors are mutually orthogonal. In the corresponding local bases this span is the space of diagonal $3\times3$ matrices. Its only rank-one lines are the three coordinate lines. Local conjugations at $j,j'$ preserve both the span and rank, hence permute these lines. The action at $j$ permutes the three Pauli axes and is Clifford.\nobreak\hfill$\square$

\par\smallskip\noindent \textbf{Choosing axes for finite local images.} Suppose a group $G$ of projective products surjects onto a finite $2$-group $A$. At a site with finite local image, restrict $G$ to the preimage of a Sylow $2$-subgroup of that image. This subgroup has odd index in $G$. The index of its image in $A$ divides that odd integer and is a power of two, so the map remains surjective.

A $2$-group of Cliffords permutes the three unsigned Pauli axes and must fix one. More generally, a nontrivial finite $2$-subgroup of $\mathrm{SO}(3)$ contains a central involution. Its one-dimensional $+1$ eigenspace is an invariant axis for the whole subgroup. For the trivial group any axis works. Further restrictions at other sites preserve all axes chosen so far.

\par\addvspace{.7\baselineskip}\noindent\hypertarget{thm:A.2}{}\textbf{Lemma~A.2 (stabilizer representatives).} Suppose a finite projective logical $2$-group $A$ acts transversally on a binary stabilizer code of distance at least two. In a common local Clifford frame, every element of $A$ with nonzero logical trace admits a diagonal product representative.

Under protected detection and \eqref{eq:2.6}, remove Bell factors and allow arbitrary gauge dynamics. In a common local Clifford frame a group of monomial products surjects onto the protected requests and acts trivially at sites outside all stabilizer supports.

\par\smallskip\noindent \emph{Proof.} Remove Bell factors as in \hyperlink{thm:A.1}{Lemma~A.1}. At each uncovered site, every one-qubit unitary preserves the space. Protected detection implies that its action on the space is $I_{2^k}\otimes B$ for a gauge unitary $B$. We can therefore cancel the factors on all uncovered sites without changing the protected request. Ordinary detection excludes such sites.

Take $G$ to consist of projective code-preserving products with identity factors at uncovered sites and logical action in $A$ in the ordinary case, or of the form $P(c)\otimes B$ in the protected case. Reading the logical action or protected request gives a surjection onto $A$ or $R^k$, respectively. Comparing the gauge operators on weight-one and zero inputs recovers the scalars $\omega^{c_i}$ independently of $B$ and any global phase.

At covered sites use the common Pauli axes of \hyperlink{thm:A.1}{Lemma~A.1} wherever available. Apply the finite-image argument to the remaining Clifford sites and rotate all chosen axes to $Z$ by local Cliffords, transforming the encoding as well. The resulting subgroup is monomial and still realizes every request. This proves the protected assertion.

In the ordinary case a monomial representative $U$ with nonzero logical trace satisfies $\operatorname{Tr}(\Pi U)\ne0$. Thus $\operatorname{Tr}(sU)\ne0$ for some $s\in\mathcal S$. Since $sU$ is monomial, any antidiagonal factor would give zero trace. Hence $sU$ is diagonal with the same logical action. Restore any required scalar on one site and extend by identities on removed Bell factors.\nobreak\hfill$\square$

\par\addvspace{.7\baselineskip}\noindent\hypertarget{thm:A.3}{}\textbf{Lemma~A.3 (simultaneous choice of representatives).} Let a finite projective logical $2$-group $A$ act transversally on a binary code. There is a common choice of local bases in which each element of $A$ has a product representative whose factors are diagonal or antidiagonal.

\par\smallskip\noindent \emph{Proof.} Identify projective one-qubit gates with rotations. The projective products preserving the code with logical action in $A$ form a closed subgroup $G\le\mathrm{SO}(3)^n$. Restriction gives a continuous surjection $\pi:G\to A$. Choose axes one site at a time, passing to closed subgroups still mapping onto $A$. The local image $K$ is compact. If it is finite, use the finite-image argument above.

An infinite $K$ contains a circle of rotations. Compactness gives a sequence of nonidentity elements tending to the identity. Along a subsequence their axes converge, and integer powers approximate every rotation about the limiting axis. If $K$ preserves this unsigned axis, keep it. Otherwise conjugation gives a second circle about a nonparallel axis. Rotating the second axis by a quarter turn about the first gives a third axis independent of the first two. The map multiplying rotations about the three axes has invertible differential at zero. Thus $K$ contains a neighborhood of the identity and equals the connected group $\mathrm{SO}(3)$.

When $K=\mathrm{SO}(3)$, the projection of $\ker\pi$ onto this site is closed and has finite index in $K$, hence is all of $K$. Each lift can therefore be multiplied by an element of $\ker\pi$ to make its factor at this site the identity. Restrict $G$ to the subgroup with this factor trivial, retaining surjectivity.

After treating all sites, rotate the selected axes to $Z$ and transform the encoding accordingly. Each local factor now preserves the two eigenlines as an unordered pair.\nobreak\hfill$\square$

\par\smallskip\noindent \textbf{Application to \eqref{eq:2.1a}.} Comparing the zero and weight-one inputs identifies the projective request group with $(\mathbb Z/Q)^g$. For $Q=2^h$ with $h\ge3$, generator $i$ has trace $2^{k-s_i}(1+\omega)^{s_i}\ne0$. Thus \hyperlink{thm:A.2}{Lemma~A.2} gives diagonal representatives of all generators for stabilizer codes of distance at least two. For general codes, squaring the generator representatives from \hyperlink{thm:A.3}{Lemma~A.3} makes them diagonal in the same product basis. The resulting logical rotations have order $Q/2$ on each group and generate a projective group of size $(Q/2)^g$.

\section{The physical cost of diagonal logical phases}\hypertarget{app:B}{}

Conjugating one diagonal representative by Paulis in the stabilizer centralizer can produce many logical phases. We count the whole group of such phases, allowing arbitrary physical angles. \hyperlink{thm:B.1}{Theorem~B.1} relates its cyclic orders to the number of distinct physical columns. Appendices~\hyperlink{app:C}{C} and \hyperlink{app:D}{D} bound the remainder in this identity and count the required cyclic factors.

\subsection{From the stabilizer to two binary spaces}\hypertarget{app:B.1}{}

Consider \eqref{eq:2.1a} on a stabilizer code with $Q=2^h$ and $d\ge2$. Remove Bell factors as in \hyperlink{thm:A.1}{Lemma~A.1}, leaving $n_0\le n$ sites. The projective request group is $(\mathbb Z/Q)^g$, and each generator has nonzero trace (\hyperlink{app:A}{Appendix~A}). \hyperlink{thm:A.2}{Lemma~A.2} gives diagonal representatives of all generators in one local Clifford frame. Their products realize all requests.

For a Pauli $P$, let $X(P)$ record its bit flips, with ones at its $X$ and $Y$ factors. Denote the signed stabilizer by $\mathcal S$ and its Pauli centralizer by $\mathcal N$. Ignoring scalar phases when taking dimensions, set
\[
W=X(\mathcal S),\; H=X(\mathcal N),\; m=\dim W,\; E=H/W.
\]
The pure $Z$ part of $\mathcal N$ has support space $W^\perp$, giving $\dim H=(n_0+k)-(n_0-m)=k+m$. By commutation and dimension, the pure $Z$ stabilizers have support space $H^\perp$. Only they contribute to the diagonal of the code projector, which is $1/|W|$ on the affine solution set of their sign equations and zero elsewhere. A physical Pauli translation puts this support at $H$, changing only signs of local angles and an overall phase.

Every stabilizer shifts strings by a word of $W$, so the projector splits into blocks on the cosets of $W$ in $H$. Each block has trace one and hence rank one. Its positive diagonal gives one code line supported on the entire coset. This description also holds for \eqref{eq:2.6} with $k+r$ in place of $k$.

A diagonal product preserves the code precisely when its phase is constant on each coset. For counting, delete zero columns of a generator matrix of $H$ and merge equal columns by summing their angles. This preserves $H,W,E$ up to isomorphism and all available diagonal phases, since a merged angle can be assigned to one copy. Write $N\le n$ for the remaining length. Every remaining column of $W$ is nonzero. Otherwise a single-site $Z$ would be constant on each coset but nonconstant on $H$, violating detection. \hyperlink{app:H.1}{Appendix~H.1} treats zero columns separately under protected detection.

Let $F_i$ be the merged row of physical angles of generator $i$ in units of $1/Q$ turn. Normalize the phase on the zero coset to one. The coset lines and encoded input basis are simultaneous eigenbases. Their joint spectra therefore agree with multiplicities. Before normalization the eigenvalues of each generator are $Q$th roots of unity and include both $1$ and $\omega$. Normalization shifts their exponents by a common integer, so $F_i u$ is integral on $H$ and takes both parities. In real and integer expressions we lift binary words coordinatewise to zeros and ones.

Let $\mathcal D$ be the projective logical group of all code-preserving products diagonal in this frame. For each $a\in E$, some Pauli in $\mathcal N$ translates the coset lines by $a$. The phases accompanying this translation cancel in conjugation. Hence if $f$ is a phase exponent in $\mathcal D$ normalized by $f(0)=0$, so is
\[
(\tau_a f)(x)=f(x+a)-f(a).
\]
Equivalently, negate the angles on the support of any lift of $a$ to $H$. This defines the same translation action for any binary pair $W\subseteq H$ by considering products whose phases are constant on the cosets. The exponent $f$ can be nonlinear.

\subsection{An exact count}\hypertarget{app:B.2}{}

\par\addvspace{.7\baselineskip}\noindent\hypertarget{thm:B.1}{}\textbf{Theorem~B.1 (diagonal phase group).} Let $W\subseteq H\subseteq\mathbb F_2^N$, with distinct columns in a generator matrix of $H$ and full support for $W$. Put $m=\dim W$ and $E=H/W$. Then $\mathcal D$ is a finite abelian $2$-group. Write
\[
\mathcal D\cong\bigoplus_{\ell}\mathbb Z/2^{h_\ell},\qquad
 a_s=\#\{\ell:h_\ell\ge s\}.
\]
Then $a_1\ge\dim E$. For $h\ge3$, $p=2^{h-1}$ and $(x)_+=\max\{x,0\}$,
\begin{equation*}
\begin{aligned}
 N&=\sum_{s=1}^h2^{s-1}a_s+p\sum_\ell(h_\ell-h)_+
       +\sum_{j=0}^{p-1}\rho_j,\\
 &\hspace{1em}\rho_0\ge m,\qquad \rho_j\ge0.
 \end{aligned}
\tag{B.1}\label{eq:B.1}
\end{equation*}
The remainders are the lengths defined in \eqref{eq:B.5}. Taking $h$ at least as large as every $h_\ell$ gives $N\ge m+\sum_\ell(2^{h_\ell}-1)$. In particular, a cyclic factor of order eight contributes seven columns to this bound.

We will also use the monotonicity of these counts under subquotients. For a finite abelian $2$-group $A$, $a_s(A)$ is both the binary dimension of the subgroup of $2^{s-1}A$ killed by two and the dimension of $2^{s-1}A/2^s A$. The first description gives monotonicity under subgroups, the second under quotients.

\par\smallskip\noindent \emph{Proof.} \textbf{The lattice of phase constraints.} For $N=0$ all groups are trivial. For $N>0$ consider the integer lattices
\[
\Gamma=\operatorname{span}_{\mathbb Z}H,\;
 L=\operatorname{span}_{\mathbb Z}\{(u\oplus w)-u:u\in H,\ w\in W\}.
\]
An angle vector in turns preserves the coset lines precisely when it annihilates $L$ modulo one. It acts as a scalar precisely when it annihilates $\Gamma$. This is the coset form of the lattice description in~\cite[Theorem 1]{r39}.

By the mixed difference formula of \hyperlink{sec:IIIA}{Sec.~III~A}, $(-2)^{r-1}u_1\cdots u_r\in\Gamma$ for $r\ge1$ words of $H$, with coordinatewise products. If a direction belongs to $W$, taking that difference first puts the result in $L$. In particular, for $w_i\in W$,
\begin{equation*}
2^{r-1}w_1\cdots w_r\in L,\qquad
 2^r\operatorname{diag}(w_1\cdots w_r)\Gamma\subseteq L.
\tag{B.2}\label{eq:B.2}
\end{equation*}
Each column indicator is a product of basis words of $H$ and their complements with zero constant term, since the columns are distinct and nonzero. Expansion gives $2^{\dim H-1}\mathbb Z^N\subseteq\Gamma$. For a basis $w_1,\ldots,w_m$ of $W$, full support gives $\prod_i(\mathbf1-w_i)=0$. Expanding this product and applying \eqref{eq:B.2} to all nonconstant terms gives $2^m\Gamma\subseteq L$. Thus both lattices have full rank and $\Gamma/L$ is a finite $2$-group.

Every character of $\Gamma/L$ comes from an angle vector by lifting its values on a basis of $\Gamma$ to real turns and solving for a linear functional. Hence $\mathcal D$ has the cyclic factors of $\Gamma/L$. Extending linear forms to the ambient space shows that pure $Z$ phases realize all binary linear characters of $E$, proving $a_1\ge\dim E$.

\par\smallskip\noindent \textbf{Powers of a diagonal matrix.} Combine the checks with indeterminate coefficients, setting $B=\operatorname{diag}(\sum_i z_i w_i)$. Work over
\[
{\mathcal O}=\mathbb Z[z_1,\ldots,z_m]_{(2)},\qquad K=\mathbb F_2(z_1,\ldots,z_m).
\]
This localization inverts every polynomial with an odd coefficient. It is a discrete valuation ring with uniformizer two and residue field $K$. Each diagonal entry of $B$ is a unit since $W$ has full support. Write $G,D_L$ for the ${\mathcal O}$-spans of $\Gamma,L$. A Smith basis for the integer lattices gives the same exponents $h_\ell$ for $G/D_L$.

Write $\sigma(s)$ for the binary digit sum of $s$ and $\nu_2$ for the $2$-adic valuation. The key inclusion is
\begin{equation*}
2^{\sigma(s)} B^sG\subseteq D_L\qquad(s\ge1).
\tag{B.3}\label{eq:B.3}
\end{equation*}
A term of the multinomial expansion with exponents $\alpha_i$ summing to $s$ uses $r$ distinct checks if $r$ exponents are positive. Its coefficient has valuation $\sum_i\sigma(\alpha_i)-\sigma(s)\ge r-\sigma(s)$ by $\nu_2(t!)=t-\sigma(t)$. The check entries are idempotent, so multiplication by $2^{\sigma(s)}$ supplies the factor $2^r$ in \eqref{eq:B.2}.

\par\smallskip\noindent \textbf{A periodic sequence of lattices.} We rescale the powers of $B$ so that the determinant valuations over one period count each column once. Set $a=h-1$. For $j\ge0$ define
\[
T_j=\lfloor j/p\rfloor+\sigma(j\bmod p),\qquad
 i_j=\begin{cases}
 0 & p\mid j,\\
 a-\nu_2(j)&p\nmid j.
 \end{cases}.
\]
The shifts $T_{j+p}=T_j+1$ give the required period. To control the rescaled powers, we use the carry bound
\begin{equation*}
\sigma(s)+T_j-T_{j+s}\le i_j \qquad(s\ge1).
\tag{B.4}\label{eq:B.4}
\end{equation*}
Writing $j=up+b$ and $s=vp+c$ with $0\le b,c<p$, the left side is at most $\sigma(b)+\sigma(c)-\sigma(b+c)$ since $\sigma(v)\le v$. This counts the carries in adding $b$ and $c$, including the carry out of the highest position. For $b\ne0$ they can occur only at positions $\nu_2(b),\ldots,a-1$, and for $b=0$ there are none.

Define lattices in the fraction field by
\[
E_j=\sum_{s\ge1}2^{T_{j+s}-T_j}B^sG,\qquad
 V_j=G+E_j.
\]
These sums of submodules are finitely generated since they lie in $2^{-T_j}{\mathcal O}^N$ and ${\mathcal O}$ is Noetherian. Both have full rank. By \eqref{eq:B.3}--\eqref{eq:B.4},
\[
V_{j+p}=V_j,\qquad
 E_j=2^{T_{j+1}-T_j}B V_{j+1}\subseteq 2^{-i_j}D_L.
\]
For nested full-rank lattices $A'\subseteq A$, the quotient length $\ell_{\mathcal O}(A/A')$ equals $v(A')-v(A)$, where $v$ is the determinant valuation of a basis matrix. In Smith coordinates for $D_L\subseteq G$, replacing $D_L$ by $G\cap 2^{-i_j}D_L$ changes each exponent $h_\ell$ to $(h_\ell-i_j)_+$. Hence
\begin{equation*}
\begin{aligned}
 \ell_{\mathcal O}(V_j/E_j)
 &=\ell_{\mathcal O}\big(G/(G\cap E_j)\big)
 =\sum_\ell(h_\ell-i_j)_++\rho_j,\\
 \rho_j&=\ell_{\mathcal O}\big((G\cap2^{-i_j}D_L)/(G\cap E_j)\big).
 \end{aligned}
\tag{B.5}\label{eq:B.5}
\end{equation*}
Since $\det B$ is a unit, the same length equals $N(T_{j+1}-T_j)+v(V_{j+1})-v(V_j)$. Summing over one period telescopes to $N$, even when individual shifts are negative. The index $i_j$ takes the value zero once and each value $i=1,\ldots,a$ exactly $2^{i-1}$ times. An exponent $b$ therefore contributes
\[
b+\sum_{i=1}^a 2^{i-1}(b-i)_+
 =\sum_{s=1}^{\min(b,h)}2^{s-1}+p(b-h)_+.
\]
Finally $T_s\ge1$ for $s\ge1$ gives $E_0\subseteq 2{\mathcal O}^N$. The numerator in \eqref{eq:B.5} at $j=0$ is $D_L$, which contains the basis checks. Their reductions are independent over $K$, giving $\rho_0\ge m$ and proving \eqref{eq:B.1}.\nobreak\hfill$\square$

\section{The constant term from the check columns}\hypertarget{app:C}{}

Even one logical phase of order $Q$ forces a contribution of at least $p=Q/2$ to the remainder of \eqref{eq:B.1}. We retain its dependence on the dimension $m$ of the check space, since increasing the distance also increases the number of distinct check columns required.

\par\addvspace{.7\baselineskip}\noindent\hypertarget{thm:C.1}{}\textbf{Theorem~C.1 (remainder for an order-$Q$ phase).} Under the hypotheses of \hyperlink{thm:B.1}{Theorem~B.1}, let $Q=2^h$ with $h\ge3$ and suppose a row $F$ in units of $1/Q$ turn satisfies
\[
F\Gamma\subseteq\mathbb Z,\qquad FL\subseteq Q\mathbb Z,\qquad
 Fu\ \text{odd for some }u\in H.
\]
Then $m\ge h$ and the remainders in \eqref{eq:B.1} satisfy
\begin{equation*}
\begin{aligned}
 \sum_{j=0}^{p-1}\rho_j &\ge p+m-h,\\
 \sum_{j=0}^{p-1}\rho_j &\ge 2p+\max\{0,m-h-1\}\quad\text{if }F\mathbf1\notin2\mathbb Z.
 \end{aligned}
\tag{C.1}\label{eq:C.1}
\end{equation*}
The second bound also holds whenever the columns of a generator matrix of $W$ are pairwise distinct.

\par\smallskip\noindent \emph{Proof.} These conditions give projective order $Q$ on the cosets, so $2^m\Gamma\subseteq L$ implies $m\ge h$. The entries of $F$ are dyadic rationals since $L$ contains a power of two times $\mathbb Z^N$. To bound the lengths in \eqref{eq:B.5}, we distinguish integral and fractional sums over sites sharing a check column.

\subsection{Testing the quotients}\hypertarget{app:C.1}{}

For $v\in\mathbb F_2^m\setminus\{0\}$ let $I_v$ be the set of sites whose column in the chosen basis of $W$ equals $v$. Call this set the fiber of $v$ and let $e_v$ denote its indicator, allowing empty fibers. Write
\[
b_v=z\cdot v,\; x_v=Fe_v,\;
 y_v(u)=F\operatorname{diag}(u)e_v\;(u\in H).
\]
The diagonal entry $b_v$ of $B$ on $I_v$ is a unit of $\mathcal O$. We use the same notation for its reduction to $K$. The $\mathcal O$-span $\Lambda$ of the lifted basis checks lies in $D_L$, hence in every numerator defining $\rho_j$ in \eqref{eq:B.5}.

Linear functionals integral on $\Lambda$ and mapping $E_j$ into $2\mathcal O$ have rank at most $\rho_j$ on the basis checks modulo two. Their reduced map factors through $\Lambda/(\Lambda\cap E_j)$, a submodule of the quotient defining $\rho_j$, and its image has length equal to its dimension over $K$. We may thus evaluate the reduced rows on $K$-linear combinations of the checks.

Two estimates control these tests. First, for $r\ge1$ and $u_1,\ldots,u_r\in H$ put
\[
P=2^{r-1}F\operatorname{diag}(u_1\cdots u_r).
\]
Then
\begin{equation*}
\begin{aligned}
 P B^qG &\subseteq 2^{h-1-\sigma(q)}\mathcal O,\\
 F B^qG &\subseteq 2^{h-\sigma(q)}\mathcal O
 \end{aligned}
 \qquad(q\ge1).
\tag{C.2}\label{eq:C.2}
\end{equation*}
A multinomial term with $l$ distinct checks has coefficient valuation at least $l-\sigma(q)$. A mixed difference along the $r$ words, those $l$ checks and a word of $H$ gives a product of $F$-weight in $2^{h-r-l}\mathbb Z$. Including $2^{r-1}$ proves the first bound. The same argument at $q=0$ gives $PG\subseteq2^{h-1}\mathcal O$ if one $u_i$ is a check. The second bound follows from \eqref{eq:B.3}.

Second, fix $1\le j<p$, write $\nu=\nu_2(j)$, and consider the powers $t=2^l$ for $0\le l<\nu$. Then
\begin{equation*}
\begin{aligned}
 T_{j+s}-T_j &\ge 1 &&(1\le s\le t),\\
 T_{j+s}-T_j-\sigma(s-t)&\ge 1-a &&(s\ge t).
 \end{aligned}
\tag{C.3}\label{eq:C.3}
\end{equation*}
For $1\le s\le t$, adding $s$ to $j$ produces no carry because $j$ ends in $\nu$ binary zeros. For $s>t$, apply \eqref{eq:B.4} starting at $j+t$, with $T_{j+t}-T_j=1$ and $i_{j+t}\le a$. For $t=1$ the second inequality holds for every $j$, since $T_{j+1}-T_j-i_{j+1}=1-a$ even at the end of a period, and \eqref{eq:B.4} at $j+1$ bounds the remaining shift for $s>1$.

If one direction defining $P$ is a check, $PB^{-1}$ maps every $E_j$ into $2\mathcal O$ by the second inequality in \eqref{eq:C.3} with $t=1$ and by \eqref{eq:C.2}, including its $q=0$ extension. For arbitrary $P$ as above, or $P=F$, suppose that
\begin{equation*}
P\operatorname{diag}(e_v)G\subseteq {\mathcal O}\qquad\text{for all }v.
\tag{C.4}\label{eq:C.4}
\end{equation*}
Then $PB^{-t}$ maps $E_j$ into $2\mathcal O$ for $t=2^l$ and $0\le l<\nu$. For $s\le t$, \eqref{eq:C.4} makes $PB^{s-t}$ integral on $G$ because each $b_v$ is a unit. The first bound in \eqref{eq:C.3} supplies a factor of two. For $s>t$, \eqref{eq:C.2} and the second bound in \eqref{eq:C.3} give valuation at least $h-1+1-a=1$.

\subsection{Integral sums on each fiber}\hypertarget{app:C.2}{}

Suppose that every $y_v(u)$ is integral. We prove $\rho_j\ge\nu_2(j)$ for $1\le j<p$. Express the binary functions $u\mapsto y_v(u)\bmod2$ as multilinear polynomials in the coordinates of a basis of $H$, and let $r$ be their maximum degree. Since all vanish at zero and some $Fu=\sum_v y_v(u)$ is odd, $r\ge1$.

Choose the directions $u_1,\ldots,u_r$ of a degree-$r$ monomial with nonzero coefficient in one of the functions. Form $P$ as in \eqref{eq:C.2}. The $r$-fold difference of $y_v$ at zero equals $(-1)^{r-1}Pe_v$. Thus $Pe_v$ is integral for every $v$ and odd somewhere. Every $(r+1)$-fold difference is zero modulo two, so $2P\operatorname{diag}(e_v)u$ is even for all $u\in H$. This proves \eqref{eq:C.4}.

Put $f(v)=Pe_v\bmod2$. For each nonconstant squarefree monomial of degree $l\le h-1$ in the check coordinates, the mixed difference along the $r$ chosen directions and the $l$ checks gives divisibility of the corresponding $P$-weight by $2^{h-l}$. Hence $f$ is orthogonal to every such monomial.

It follows that the support of $f$ spans at least $h$ binary dimensions. Otherwise, in coordinates on that span, one could isolate any support point by a product of at most $h-1$ coordinates and their complements. The coordinates extend linearly to the full label space, and the product has zero constant term since the point is nonzero. Its pairing with $f$ is one, contradicting orthogonality.

For $1\le j<p$, put $\nu=\nu_2(j)$. The functionals $PB^{-2^l}$ of \hyperlink{app:C.1}{Appendix~C.1} are integral on $\Lambda$ since each $Pe_v$ is integral. For $0\le l<\nu$ their reduced rows are
\[
(q_i^{\,2^l})_{i=1}^m,\qquad
 q_i=\sum_{v\ne0}\frac{f(v)v_i}{b_v}.
\]
A binary combination $\sum_i c_iq_i$ vanishes precisely when $c$ annihilates the support of $f$. If $f(v)c\cdot v\ne0$ at some label, the combination has a pole on $b_v=0$. Multiplying by $b_v$ and restricting to that hyperplane isolates the nonzero numerator, since the other denominators are nonproportional linear forms. Thus the $q_i$ span at least $h$ binary dimensions in $K$.

For $\nu>0$ a dependence among the rows over $K$ would give a nonzero polynomial $\sum_{l<\nu}c_l X^{2^l}$ vanishing on the entire binary span of the $q_i$. It would have at least $2^\nu$ roots in degree at most $2^{\nu-1}$. This proves $\rho_j\ge\nu$ for all $1\le j<p$.

Adding $\rho_0\ge m$ and using $\sum_{j=1}^{p-1}\nu_2(j)=\nu_2((p-1)!)=p-h$ gives the first bound in \eqref{eq:C.1}.

\par\smallskip\noindent \textbf{An odd fiber sum.} When all $y_v(u)$ are integral, so is each $x_v$, by taking $u$ to be a check active on $I_v$ when the fiber is nonempty. If $F\mathbf1$ is odd, some $x_v$ is odd. The same holds when the check columns are distinct, since then each nonempty fiber is a singleton and some $Fu$ is odd.

Put $f(v)=x_v\bmod2$. By \eqref{eq:B.2}, $f$ annihilates every nonconstant squarefree monomial of degree at most $h$, so its support spans at least $h+1$ dimensions. Define $q$ as above with this $f$ and write $q^{[t]}=(q_i^t)_i$. For $\nu=\nu_2(j)\le h-2$, the tests $FB^{-2^l}$ with $0\le l<\nu$ and $F\operatorname{diag}(w_i)B^{-1}$ for all basis checks give the rows of
\[
 R_\nu=(q_i^{2^l})_{l<\nu,\,i\le m},\qquad
 A=\sum_{v\ne0}\frac{f(v)vv^\top}{b_v}.
\]
The first tests use \eqref{eq:C.4}. The pole and polynomial arguments above give independence of the rows of $R_\nu$ together with $q^{[2^\nu]}$.

The diagonal of $A$ is $q$, so $A\ne0$. For $\nu>0$, if every row of $A$ lay in the row space of $R_\nu$, a right inverse $U$ of $R_\nu$ would give $AUR_\nu=A$. By symmetry,
\[
 A=R_\nu^\top(U^\top A U)R_\nu.
\]
On taking the diagonal, the cross terms cancel in characteristic two. This puts $q$ in the span of $q^{[2]},\ldots,q^{[2^\nu]}$, a contradiction. Thus $\rho_j\ge\nu+1$ also for $\nu=0$. Summing gives $\sum_j\rho_j\ge m+(p-h)+(p-1)=2p+m-h-1\ge2p$.

\subsection{Fractional sums on fibers}\hypertarget{app:C.3}{}

Suppose some $y_v(u)$ is nonintegral. Fix such a word $u$ and choose $L_0\ge1$ so that all $2^{L_0}y_v(u)$ are integral and at least one is odd. Put $g(v)=2^{L_0}y_v(u)\bmod2$. For each basis check $w$ use
\[
2^{L_0}F\operatorname{diag}(u w)B^{-1}.
\]
These functionals send every $E_j$ into $2{\mathcal O}$ by \eqref{eq:C.2}--\eqref{eq:C.3} with two directions. Their values on $\Lambda$ are integral. The reduced matrix is
\[
A(g)=\sum_{v\ne0}\frac{g(v)vv^\top}{b_v}.
\]
A diagonal entry has a pole at $b_v=0$ for any $v$ with $g(v)=1$ by choosing a coordinate where $v$ is one. Thus $\rho_j\ge1$ for every $j$. Using $\rho_0\ge m$ gives $\sum_j\rho_j\ge m+p-1$, proving the first bound.

If all $x_v$ are integral and their sum is odd, include the tests $F\operatorname{diag}(w)B^{-1}$, giving $A(f)$ with $f(v)=x_v\bmod2$. The two matrices together have rank at least two. Otherwise the nonzero symmetric matrices would share a one-dimensional row space and would be proportional. Proportionality is impossible since
\[
\sum_i z_i A(f)_{ii}=\sum_v f(v)=1,\;
 \sum_i z_i A(g)_{ii}=\sum_v g(v)=0,
\]
where the second equality uses that $2^{L_0}Fu$ is even. Thus $\rho_j\ge2$ for $1\le j<p$. With $\rho_0\ge m$ this gives $\sum_j\rho_j\ge 2p+m-2$, which implies \eqref{eq:C.1} because $m\ge h\ge3$.

Finally suppose some $x_v$ is nonintegral, with no condition on $y_v(u)$. Choose $L_0\ge1$ so that $f(v)=2^{L_0}x_v\bmod2$ is defined everywhere and nonzero somewhere. We have $\sum_v f(v)v=0$ by $FL\subseteq Q\mathbb Z$. Choose two distinct labels in its support and binary checks $w_1,w_2$ restricting to the two unit vectors on these labels. Put $z'_i=w_i(\mathbf1-w_{3-i})$ using integer products. The tests
\[
2^{L_0}F\operatorname{diag}(z'_i)B^{-1},\qquad i=1,2,
\]
map every $E_j$ into $2\mathcal O$ by expansion in products of one and two checks, using $L_0\ge1$. They are integral on $\Lambda$. To evaluate their reductions at $w_1,w_2$, lift the binary basis coefficients of these checks to $\mathcal O$. The resulting lifts in $\Lambda$ differ from the binary words by even vectors constant on each fiber, which give zero after reduction because $2^{L_0}x_v$ is integral. The resulting matrix is diagonal, and both diagonal entries are nonzero by their respective poles. Thus $\rho_j\ge2$ for $1\le j<p$, and again $\sum_j\rho_j\ge m+2(p-1)$. With distinct check columns, a nonintegral $y_v(u)$ necessarily comes from a nonintegral $x_v$, so this also covers that case.\nobreak\hfill$\square$

\section{Counting phases from the joint spectrum}\hypertarget{app:D}{}

The $g$ independent generators of order $2^h$ already force $a_h\ge g$. The dependence on $k$ enters through eigenvalue multiplicities, which we examine after raising each generator to the power $2^{h-2}$. Consider the subgroup
\[
\mathcal F=(2^{h-2}\mathcal D)[4]
\]
of elements in $2^{h-2}\mathcal D$ killed by four. Each cyclic factor of $\mathcal D$ of order $2^{h-1}$ contributes two elements and each larger factor contributes four. Thus $|\mathcal F|=2^{a_{h-1}+a_h}$. Identify the phases $\mathrm i^{v(x)}$ with exponents $v:E\to\mathbb Z/4$ normalized by $v(0)=0$. By \hyperlink{app:B.1}{Appendix~B.1}, $\mathcal F$ is closed under $\tau_a v(x)=v(x+a)-v(a)$.

\par\addvspace{.7\baselineskip}\noindent\hypertarget{thm:D.1}{}\textbf{Theorem~D.1 (joint spectrum).} For the spaces $W\subseteq H$ and merged exponent rows $F_i$ of \hyperlink{app:B.1}{Appendix~B.1}, the $g$ generators of the request group force
\[
a_h\ge g,\qquad a_{h-1}+a_h\ge k+g.
\]
Suppose some group is odd and each row satisfies $F_i\mathbf1\in2\mathbb Z$. Then $\mathbf1\notin H$. For $H'=H+\langle\mathbf1\rangle$ and the same $W$, the corresponding counts satisfy
\[
a'_h\ge g,\qquad a'_{h-1}+a'_h\ge k+1+g.
\]

The second inequality in each case follows from a trace and its zeros, independently of how the input eigenvalues are assigned to coset lines.

\subsection{A trace estimate with vanishing perturbations}\hypertarget{app:D.1}{}

For a function $f:E\to\mathbb Z/4$ on a finite binary vector space with $f(0)=0$, define the normalized trace and the group generated by its changes under translation,
\[
\begin{gathered}
 M_f=|E|^{-1}\sum_{x\in E}\mathrm i^{f(x)},\\
 B_f=\langle \tau_a f-f:a\in E\rangle,\qquad b=\log_2|B_f|.
 \end{gathered}
\]
Reduce the functions in $B_f$ modulo two and take their images modulo the binary linear forms on $E$. Write the dimension of this quotient image as $d_{\rm nl}$. We use the valuation $\nu_\pi$ at $\pi=1+\mathrm i$ on the Gaussian rationals, with $\nu_\pi(0)=+\infty$. Thus $\nu_\pi(z)=\nu_2(z\bar z)$ for $z\ne0$ and $\nu_\pi(2)=2$.

\par\addvspace{.7\baselineskip}\noindent\hypertarget{thm:D.2}{}\textbf{Lemma~D.2.} Suppose $M_f\ne0$. Let $v_1,\ldots,v_l\in B_f$ have linear reductions modulo two. Suppose
\[
M_{f+\sum_{j\in J}v_j}=0
 \qquad(\varnothing\ne J\subseteq\{1,\ldots,l\}).
\]
Then
\[
b\ge-\nu_\pi(M_f)+d_{\rm nl}+l.
\]
If one $v_j$ is itself additive as a function into $\mathbb Z/4$, the right side increases by one.

The $l=0$ case bounds $|B_f|$ from one trace. The perturbations let us exploit additional zeros of related traces. We first apply the lemma, then prove it in \hyperlink{app:D.3}{Appendix~D.3}.

\subsection{Proof of Theorem D.1}\hypertarget{app:D.2}{}

\par\smallskip\noindent \textbf{Traces on the cosets.} Set $f_i(x)=F_i u\bmod4$ for $u$ representing $x\in E$. These are the normalized exponents in $\mathcal F$ obtained by raising the generators to the power $2^{h-2}$. Let $\mathrm i^{r_i}$ be the respective eigenvalues on the zero coset before normalization. Comparing simultaneous eigenbases gives
\begin{equation*}
M_{\sum_i c_i f_i}=\mathrm i^{-\sum_i c_i r_i}
 \prod_i\left(\frac{1+\mathrm i^{c_i}}{2}\right)^{s_i}.
\tag{D.1}\label{eq:D.1}
\end{equation*}
The trace vanishes if any $c_i=2\bmod4$. For all $c_i\in\{1,-1\}$ its valuation is $-k$. The parities $f_i\bmod2$ realize every binary pattern, since one can independently change one input bit in each group. They therefore give $g$ independent signs in $(2^{h-1}\mathcal D)[2]$, proving $a_h\ge g$.

\par\smallskip\noindent \textbf{Complementation for odd groups.} Suppose some group is odd and all $F_i\mathbf1$ are even integers. Set $c_i^*=F_i\mathbf1\bmod4$. Complementing a physical string changes its exponent $f_i(x)$ to $c_i^*-f_i(x)$. If $\mathbf1\in H$, this operation would permute the cosets, giving $M_{f_i}=\mathrm i^{c_i^*}\overline{M_{f_i}}$. The trace would be real or purely imaginary, contradicting \eqref{eq:D.1} for odd $s_i$.

Thus $E'=H'/W$ has one extra binary variable. The new cosets are complements of the old ones. Each row $F_i$ is integral on their words and constant modulo $Q$ on each such coset, so it still defines a phase of order $Q$. The corresponding functions $f_i'$ on $E'$ retain independent parities on restriction to $E$, proving $a'_h\ge g$. Their traces are
\begin{equation*}
M_{\sum_i c_i f_i'}=
 \tfrac12\left(M_{\sum_i c_i f_i}
 +\mathrm i^{\sum_i c_i c_i^*}\overline{M_{\sum_i c_i f_i}}\right).
\tag{D.2}\label{eq:D.2}
\end{equation*}

\par\smallskip\noindent \textbf{Choice of a nonzero trace.} On either space let $\varphi_i$ denote $f_i$ or $f_i'$ with a sign chosen independently for each $i$, and put $f=\sum_i\varphi_i$. A coefficient of two on any $\varphi_i$ forces the trace to vanish by \eqref{eq:D.1}--\eqref{eq:D.2}. On the original space take all signs positive. On the enlarged space the parity of $k$ determines the choice.

\begin{itemize}
\item For odd $k$, take all signs positive. The two terms in parentheses in \eqref{eq:D.2} differ by a factor $\pm\mathrm i$, so averaging changes the valuation by $1-2=-1$. Thus $\nu_\pi(M_f)=-k-1$.
\item For even $k$, fix an odd group $i_0$. The two terms in parentheses in \eqref{eq:D.2} are equal or opposite. Reversing the sign at $i_0$ interchanges these possibilities because the original trace changes by a factor $\pm\mathrm i$ in \eqref{eq:D.1} while the prefactor of its conjugate stays fixed. Choose the sign giving $M_f\ne0$. Then $\nu_\pi(M_f)=-k$ and the opposite choice gives $M_{f+2\varphi_{i_0}}=0$.
\end{itemize}

\par\smallskip\noindent \textbf{Counting the generated subgroup.} Set $B=B_f$ and $A=B+\langle\varphi_i:1\le i\le g\rangle$, a subgroup of $\mathcal F$ or its enlarged counterpart by translation invariance. Let $K$ be the kernel of the coefficient map $(\mathbb Z/4)^g\to A/B$ and $C$ its reduction modulo two. Let $C_0\subseteq C$ consist of the $c$ for which $\sum_i c_i\varphi_i\bmod2$ is linear. Put $t=\dim C$ and $t_0=\dim C_0$.

The image of $C$ modulo linear forms lies in the corresponding image of $B$, so $d_{\rm nl}\ge t-t_0$. Since $|K|\le2^{g+t}$ and $|A/B|=4^g/|K|$,
\begin{equation*}
\log_2|A|\ge b+g-t.
\tag{D.3}\label{eq:D.3}
\end{equation*}

To compensate for the term $-t$ in \eqref{eq:D.3}, lift a basis of $C_0$ to rows of $K$. These rows have a minor of odd determinant. Multiplying by its inverse modulo four gives a pivot column for each row, with entry one in that row and zero in all others. The functions $v_j=\sum_i c_{ji}\varphi_i$ corresponding to the resulting rows lie in $B$ and have linear reductions. In $f+\sum_{j\in J}v_j$, every selected row raises its pivot coefficient from one to two. Hence the trace vanishes for every nonempty $J$, and \hyperlink{thm:D.2}{Lemma~D.2} gives
\[
b\ge-\nu_\pi(M_f)+d_{\rm nl}+t_0\ge-\nu_\pi(M_f)+t.
\]
Together with \eqref{eq:D.3}, this yields $\log_2|A|\ge-\nu_\pi(M_f)+g$, as required except on the enlarged space for even $k$.

\par\smallskip\noindent \textbf{The remaining bit for even $k$.} Here $M_{f+2\varphi_{i_0}}=0$. If $2\varphi_{i_0}\notin B$, the even part of $K$ has at most $2^{g-1}$ elements, improving \eqref{eq:D.3} by one. Otherwise project $C_0$ away from coordinate $i_0$. Lift a basis of its image first to $C_0$, then to $K$, and choose pivots outside $i_0$. Append $2\varphi_{i_0}$ to the resulting perturbations. Every selection containing a pivot row still forces a coefficient of two at its pivot, while the appended perturbation alone gives trace zero by the sign choice.

If projection preserves dimension, this gives $t_0+1$ perturbations. If the dimension drops by one, the unit vector at $i_0$ lies in $C_0$. Then $\varphi_{i_0}\bmod2$ is linear and $2\varphi_{i_0}$ is additive. The last clause of \hyperlink{thm:D.2}{Lemma~D.2} gives the same gain with $t_0$ perturbations. In either projection case $b\ge k+t+1$, which completes the proof by \eqref{eq:D.3}.\nobreak\hfill$\square$

\subsection{Proof of Lemma D.2}\hypertarget{app:D.3}{}

We expand $M_f$ in normalized character sums of valuation $-b$. Grouping terms produces quadratic sums in $d_{\rm nl}+l$ binary variables whose divisibility gives the bound.

\par\smallskip\noindent \textbf{Character expansion.} In the group ring $\mathcal R=(\mathbb Z/4)[E]$ write $e_x=[x]-1$ and let $I$ be the augmentation ideal, spanned by the $e_x$. Define
\[
\begin{gathered}
 \lambda\Big(\sum_x n_x[x]\Big)=\sum_x n_x f(x),\\
 T(u)(x)=\lambda(ue_x),\qquad J=\{u\in I:\lambda(uI)=0\}.
 \end{gathered}
\]
Then $T(1)=f$, $T(e_a)=\tau_a f-f$ and $M=I/J$ is additively isomorphic to $B_f$. Both $\ker T=\{u\in\mathcal R:\lambda(uI)=0\}$ and $J=I\cap\ker T$ are ideals since $I$ is one. Expansion using $e_x^2=-2e_x$ gives $u^2\in2I$ for every $u\in I$, hence $(1+u)^4=1$. Write $\mathcal U=1+I$ and $U=\mathcal U/(1+J)=1+M$ for the resulting abelian groups of units.

For a character $\chi$ of $\mathcal U$ put
\[
G_\chi=\sum_{u\in I}\mathrm i^{\lambda(u)}\chi(1+u).
\]
In the squared modulus write the two group elements as $(1+w)(1+v)$ and $1+v$. The phase difference has exponent $\lambda(w)+\lambda(wv)$. Summing over $v$ gives zero unless $w\in J$, so
\[
|G_\chi|^2=|I|\sum_{w\in J}\mathrm i^{\lambda(w)}\chi(1+w).
\]
The summand is a character on $1+J$ since $\lambda(J^2)=0$. Thus $G_\chi\ne0$ exactly when $\chi(1+w)=\mathrm i^{-\lambda(w)}$ for all $w\in J$. In this case $\nu_\pi(G_\chi/|I|)=\nu_2(|J|/|I|)=-b$.

Let $[E]=\{[x]:x\in E\}\subseteq\mathcal U$, let $S$ be its image in $U$, and write $X=\widehat{U/S}$. We view characters of quotient groups as characters of $\mathcal U$ by pullback. For any $u\in I$, character orthogonality selects the coset $(1+u)[E]$ and gives
\[
\mathrm i^{\lambda(u)}M_{T(1+u)}=
 \sum_{\chi:\chi|_{[E]}=1} (G_\chi/|I|)\chi(1+u)^{-1}.
\]
Here $(1+u)[x]-1=u+(1+u)e_x$. At $u=0$ the left side is nonzero. By the norm calculation the contributing characters form a nonempty coset $\chi_0 X$, since their ratios are trivial on both $[E]$ and $1+J$.

Choose $u_j\in I$ with $T(u_j)=v_j$ and put $u(x)=\sum_j x_j u_j$ for $x\in\{0,1\}^l$. Multiply the identity at $u(x)$ by $\chi_0(1+u(x))$ and sum over $x$. The hypothesis of \hyperlink{thm:D.2}{Lemma~D.2} leaves only $x=0$ on the left, giving
\begin{equation*}
M_f=\sum_{\chi\in\chi_0 X}\frac{G_\chi}{|I|}
 \sum_{x\in\{0,1\}^l}(\chi_0/\chi)(1+u(x)).
\tag{D.4}\label{eq:D.4}
\end{equation*}

\par\smallskip\noindent \textbf{The square map.} The pairing
\[
\beta(u,v)=\lambda(\widetilde u\widetilde v)\pmod4,\qquad u,v\in M
\]
is well defined for arbitrary lifts to $I$. It is symmetric and satisfies $\beta(uv,w)=\beta(u,vw)$. The definition of $J$ gives zero radical, so finite abelian duality makes the pairing perfect. Put $L=M[2]$. Then $L^\perp=2M$ by inclusion and cardinality. In the rest of the proof elements of $I$ may also denote their images in $M$.

Since $e_{a+c}-e_a-e_c=e_ae_c$, linearity of $T(u)\bmod2$ is equivalent to $\beta(u,2M^2)=0$, where $M^2$ is the additive span of products. By associativity and perfection this is equivalent to $2uM=0$. The kernel of the reduction modulo linear forms thus has index $|2M^2|$ in $M$, giving $d_{\rm nl}=\dim_{\mathbb F_2}2M^2$. We claim that
\[
U^2=1+2M^2.
\]
For $u=\sum_x n_xe_x$, the diagonal terms $2(n_x-n_x^2)e_x$ in $2u+u^2$ vanish, leaving only terms in $2M^2$. Conversely $(1+e_a+e_c)^2=1+2e_ae_c$, and multiplication on $1+2M$ adds the increments. Since $S$ has exponent at most two, the group
\[
Z=\{g\mapsto\theta(g^2)\mid\theta\in\widehat{U^2}\}\subseteq X
\]
has binary dimension $d_{\rm nl}$. For $t\in L$, $\zeta(1+t)=\theta(1+t^2)$ is additive in $t$ since $2L=0$. It is trivial for $t\in2M$ and for $t\in L^2$, since $(rs)^2=r^2s^2=0$ for $r,s\in L$.

\par\smallskip\noindent \textbf{Variation within a coset of $Z$.} Fix $\chi\in\chi_0 X$. The function
\[
P(1+u)=\mathrm i^{\lambda(\widetilde u)}\chi(1+\widetilde u)
\]
descends to $U$. Multiplication of a lift by $1+w$ with $w\in J$ changes the exponent by $\lambda(w)$ since $\lambda(\widetilde u w)=0$, and the character contributes the inverse phase. Thus
\[
P(gh)=P(g)P(h)\mathrm i^{\beta(g-1,h-1)},\qquad
 G_\chi=|J|\sum_{g\in U}P(g).
\]
The restriction of $P$ to $1+2M$ is a character since $\beta(2M,2M)=0$. In the sum over $U$, the coset $g(1+2M)$ contributes zero unless
\[
P(1+s)\mathrm i^{\beta(g-1,s)}=1 \quad(s\in2M).
\]
The solutions form a single coset $g_0(1+L)$. The pairing between $M/L$ and $2M$ fixes $g-1$ modulo $L$, and multiplication by any unit maps $L$ onto itself. For $\chi\zeta$ the same coset survives, since every $\zeta\in Z$ is trivial on $1+2M$.

The units act on $M$ by multiplication, so $(1+u)t=t+ut$. For $t,s\in L$ put $P_0(t)=P(g_0(1+t))/P(g_0)$ and $\beta_0(t,s)=\beta(g_0t,s)$. Expansion gives
\[
P_0(t+s+ts)=P_0(t)P_0(s)\mathrm i^{\beta_0(t,s)}.
\]
The symmetric associative pairing $\beta_0$ takes even values on $L$ and has radical $2M$ there, since $g_0$ preserves $L$ and $2M$. The condition on $g_0$ gives $P_0=1$ on $2M$, so $P_0$ is constant on cosets of $1+2M$, equivalently on additive cosets of $2M$. By perfection on the quotient, there is a unique class $w_\zeta\in L/2M$ satisfying
\[
\zeta(1+t)=\mathrm i^{\beta_0(w_\zeta,t)}\qquad(t\in L).
\]
This class depends linearly on $\zeta$. Since $\zeta$ is trivial on $1+L^2$, associativity gives $\beta_0(w_\zeta t,s)=0$ for all $s,t\in L$, hence $w_\zeta L\subseteq2M$. The identity for $P_0$ now gives
\[
P_0(w_\zeta+t)=P_0(w_\zeta)P_0(t)\zeta(1+t).
\]
In particular, $\zeta\mapsto P_0(w_\zeta)$ is a fourth-root quadratic phase, meaning that its multiplicative polarization is a bilinear sign. Translating the sum over $t\in L$ by a lift of $w_\zeta$ gives
\[
G_{\chi\zeta}=G_\chi\,\zeta(g_0)P_0(w_\zeta)^{-1}.
\]

\par\smallskip\noindent \textbf{Valuation of the quadratic sum.} For any character $\psi$ of $U$, the function $x\mapsto\psi(1+u(x))$ is also a fourth-root quadratic phase. To see this, recall that $2u_jM=0$ because $v_j\bmod2$ is linear. For inputs $a,b$ from two different coordinates and $c$ the sum of any other selected inputs, the multiplicative second difference is $\psi$ evaluated at
\[
\begin{aligned}
 \frac{(1+c+a+b)(1+c)}{(1+c+a)(1+c+b)}
 &=1-\frac{ab}{(1+c+a)(1+c+b)}\\
 &=1-ab.
\end{aligned}
\]
Here $ab\in L$ and $a^2b=ab^2=0$ since $a^2,b^2\in2M$ and $2aM=2bM=0$. Also $abc^2=0$ since $c^2\in2M$. Thus $ab$ annihilates every nonconstant term in the expanded denominator. The unit $1-ab$ has order at most two. The second differences are therefore signs independent of $c$. By induction on the number of selected coordinates, the phase is a product of fourth roots raised to individual bits and signs raised to pairwise products. For $\psi=\zeta\in Z$ all second differences are one, since $\zeta$ factors through squaring. Thus $\zeta(1+u(x))$ is a bilinear sign in $(\zeta,x)$.

Group \eqref{eq:D.4} by cosets $\chi Z$. After extracting $G_\chi/|I|$, each coset contributes the sum over $(\zeta,x)$ of
\[
\zeta(g_0)P_0(w_\zeta)^{-1}
 (\chi_0/\chi)(1+u(x))\,\zeta(1+u(x))^{-1},
\]
a fourth-root quadratic phase on $d_{\rm nl}+l$ binary variables. The unnormalized sum of such a phase on $m$ bits has valuation at least $m$. In the squared modulus, summing over one argument at fixed difference gives zero unless the difference belongs to the radical of the polarization. What remains is $2^m$ times the sum of the phase on the radical, where it is a character. Hence the squared modulus is zero or $2^m$ times the radical size. This gives $\nu_\pi(M_f)\ge -b+d_{\rm nl}+l$ by \eqref{eq:D.4}.

Finally, if $v_j$ is additive then $\beta(u_j,M^2)=0$, so $u_jM=0$. Also $2u_j=0$ since $T$ identifies $M$ with $B_f$ and $2v_j=0$. The factor $1+u_j$ therefore separates multiplicatively when $x_j=1$, and every $\zeta\in Z$ is trivial on it. Summation over $x_j$ contributes zero or two, with valuation at least two in place of one. This proves the stronger bound.\nobreak\hfill$\square$

\subsection{The stabilizer minimum}\hypertarget{app:D.4}{}

Let $r$ denote the dimension of the coset space in use, either $k$ for the original pair or $k+1$ for the enlarged pair in \hyperlink{thm:D.1}{Theorem~D.1}. With $a_s$ denoting the corresponding cyclic counts, \hyperlink{thm:B.1}{Theorem~B.1} gives $a_1\ge r$, and \hyperlink{thm:D.1}{Theorem~D.1} gives $a_h\ge g$ and $a_{h-1}+a_h\ge r+g$. Since the $a_s$ are nonincreasing,
\begin{equation*}
\begin{aligned}
 \sum_{s=1}^h2^{s-1}a_s
 &\ge r+(p-2)a_{h-1}+p a_h\\
 &=r+(p-2)(a_{h-1}+a_h)+2a_h\\
 &\ge Dr+pg.
 \end{aligned}
\tag{D.5}\label{eq:D.5}
\end{equation*}

Each merged row $F_i$ is integral on $H$, constant modulo $Q$ on each $W$-coset, and odd on at least one word. \hyperlink{thm:C.1}{Theorem~C.1} therefore gives $m=\dim W\ge h$ and adds at least $p+m-h$ to \eqref{eq:D.5}. For the original pair this gives $N\ge Dk+p(g+1)+m-h$, as required if every group is even.

If some group is odd and $F_i\mathbf1\notin2\mathbb Z$ for at least one $i$, the second bound in \eqref{eq:C.1} gives
\[
N\ge Dk+pg+2p+m-h-1=S+m-h.
\]
In the remaining odd case, take $H'=H+\langle\mathbf1\rangle$ from \hyperlink{thm:D.1}{Theorem~D.1}. The columns remain distinct and $W$ still has full support. Since $F_i(\mathbf1-u)=F_i\mathbf1-F_i u$, complementation preserves integrality and coset constancy modulo $Q$. The odd values on $H$ persist. Applying \eqref{eq:D.5} with $r=k+1$ and the first bound in \eqref{eq:C.1} again gives $N\ge S+m-h$. In all cases $n\ge N\ge S$, and \hyperlink{sec:IIIA}{Sec.~III~A} attains $S$.

\par\smallskip\noindent \textbf{Distance at least three.} The $N$ distinct columns of the original $H$ have nonzero check labels. If two labels coincide, the product of $Z$ operators on one physical site from each of the corresponding columns is constant on each $W$-coset and nonconstant on $H$. It is a nonscalar logical operator of weight two in the local Clifford frame. Thus for $d\ge3$ the merged pair has distinct check columns. Applying the second bound in \eqref{eq:C.1} and \eqref{eq:D.5} with $r=k$ gives
\[
S_{+}+m-h\le N\le\min\{n,2^m-1\}.
\]
Eliminating $m$ proves \eqref{eq:2.2b}. Since $k+\epsilon\ge2$ and $g\ge1$, we have $S\ge4p-2>2^h-1$, so the added term is positive. Every minimizer therefore has distance two.\nobreak\hfill$\square$

\par\smallskip\noindent \textbf{Remark (individual control at $n=S$).} Suppose $g=k$ and $n=S=(Q-1)(k+1)$. Index the groups so that $G_i=\{i\}$. Then $m=h$ and $N=n$. In the frame of \hyperlink{app:B.1}{Appendix~B.1} each nonzero check label occurs exactly $k+1$ times, and the input labels of the coset lines are affine in $H/W$.

To see this, let $F$ give the relative angles of any code-preserving diagonal product in this frame, in units of $1/Q$ turn. Write $w(a)$ for the check with coefficients $a\in\mathbb F_2^h$. For $u\in H$, coset constancy gives
\[
 t_a=\frac{Fw(a)+Fu-F(u\oplus w(a))}{Q}\in\mathbb Z.
\]
On $I_v$ the check bit is $(1-(-1)^{a\cdot v})/2$. Since $2^h=Q$, character orthogonality gives, for $v\ne0$,
\[
 \sum_{j\in I_v}F_j u_j=-\sum_a(-1)^{a\cdot v}t_a.
\]
These sums are integral and have the same parity for every $v\ne0$, hence the parity of $Fu$ since $Q-1$ is odd.

The joint spectrum is simple. Let $x(e)$ label the input on the line of $e=u+W$. For the generators the parities $(F_i u\bmod2)_i$ equal $x(e)\oplus x(0)$. Thus each fiber is nonempty and the restriction of $u$ to it determines $e$. Complementing this restriction leaves $e$ unchanged since a check complements the fiber. This injects $H/W$ into $\mathbb F_2^{I_v}/\langle\mathbf1\rangle$, giving $|I_v|\ge k+1$. Summing forces equality for every $v\ne0$.

Each restriction is therefore onto modulo constants, and the check supplies both representatives. Testing the unit vectors on the fiber gives $F_j\in\mathbb Z$ at every site. The generator parities are now linear on $H/W$, proving the affine labeling. Choosing the origin in the support of the encoded zero makes all generator phases one there, so products of powers of $P_h$ implement the requests exactly in this frame.

\subsection{Minimum length from overlap parities alone}\hypertarget{app:D.5}{}

We now prove the matrix lower bound directly from \eqref{eq:2.1b}. Delete columns that vanish on $H$. Every surviving column of $W$ is nonzero by $d_Z\ge2$. Set $A=\langle a_1,\ldots,a_g\rangle$, where the $a_i$ now denote the binary masks, and define $\beta_a(u,v)=a\cdot(u*v)$. Repeating one row in \eqref{eq:2.1b} shows that the masks restrict to independent linear forms on $H$. Taking one check row gives
\begin{equation*}
A*W\perp H^{*(h-1)},
\tag{D.6}\label{eq:D.6}
\end{equation*}
where $H^{*t}$ is the span of products of $t$ words of $H$. By taking one row once and another $h-1$ times, we see that $\beta_{a_i}$ descends to the dot product on coordinates in $G_i$ on $H/W$. Thus the common radical, the set of $u\in H$ with $\beta_a(u,H)=0$ for every $a\in A$, is exactly $W$.

As in \hyperlink{app:B}{Appendix~B}, powers of a diagonal matrix let us count the logical and check contributions together. Here the count uses dimensions over a field. Write $m=\dim W$ and $I_v$ for the fiber of sites with column $v$ in a basis of $W$. The second bound below exploits a mask that already has odd weight on a fiber.

\par\addvspace{.7\baselineskip}\noindent\hypertarget{thm:D.3}{}\textbf{Lemma~D.3.} Suppose $W\subseteq H\subseteq\mathbb F_2^n$, $W$ has full support, and a $g$-dimensional mask space $A$ satisfies \eqref{eq:D.6}, with $g\ge1$. Assume the restriction map $a\mapsto (u\mapsto a\cdot u)$ from $A$ to the dual of $H$ is injective. If the common radical of the $\beta_a$ on $H$ has codimension $r$, then $m\ge h$ and
\[
n\ge Dr+pg+m+p-h\ge Dr+pg+p.
\]

\par\addvspace{.7\baselineskip}\noindent\hypertarget{thm:D.4}{}\textbf{Lemma~D.4.} In \hyperlink{thm:D.3}{Lemma~D.3}, if a mask $a\in A$ meets some $I_v$ in odd weight, then $m\ge h+1$ and
\[
n\ge Dr+pg+m+2p-h-1\ge Dr+pg+2p.
\]

\par\smallskip\noindent \emph{Proof of both lemmas.} For a basis $w_1,\ldots,w_m$ of $W$ put
\[
K=\mathbb F_2(\alpha_1,\ldots,\alpha_m),\;
 b=\sum_j\alpha_j w_j,\; B=\operatorname{diag}(b).
\]
Extend the spaces to $K$, preserving dimensions and ranks. Full support makes each entry $\alpha\cdot v$ of $b$ nonzero. Since $b^{2^j}=\sum_l\alpha_l^{2^j} w_l$, the vector $b^t$ is a product of $\sigma(t)$ checks over $K$. In \eqref{eq:D.6} a product can have fewer than $h$ factors besides the mask, provided one is a check. To see this, expand over the binary basis and repeat a check factor in each term. Thus
\begin{equation*}
\begin{aligned}
 A*H&\perp B^t H &&(1\le t<D),\\
 A*H&\perp b^t   &&(1\le t\le2D).
 \end{aligned}
\tag{D.7}\label{eq:D.7}
\end{equation*}
The respective upper bounds on $\sigma(t)$ are $h-2$ and $h-1$.

\par\smallskip\noindent \textbf{Dimension increments.} Put $V_i=\sum_{s=0}^iB^sH$. Since $V_i=H+BV_{i-1}$ and $B$ is invertible,
\[
\dim V_i-\dim V_{i-1}=\operatorname{codim}_H(H\cap BV_{i-1}).
\]
For $1\le i<D$, \eqref{eq:D.7} puts the intersection in the common radical. For $D\le i\le2D$, its second line puts the intersection in $H\cap A^\perp$. Denote the respective containing space by $Y_i$. Its codimension in $H$ is $r$ in the first range and $g$ in the second. Both contain $W$, so each increment gains at least $\operatorname{codim}_W(W\cap BV_{i-1})$ beyond this codimension. In fact, $W/(W\cap BV_{i-1})$ embeds in $Y_i/(H\cap BV_{i-1})$.

\par\smallskip\noindent \textbf{The extra dimensions from the checks.} For \hyperlink{thm:D.3}{Lemma~D.3} choose binary $a\in A,u\in H$ with $a\cdot u=1$, and set $c=a*u$, $\delta=1$. For \hyperlink{thm:D.4}{Lemma~D.4} take $c=a$ as in its hypothesis and $\delta=0$. In either case $f(v)=\sum_{\ell\in I_v}c_\ell$ modulo two is nonzero somewhere. By \eqref{eq:D.6} it annihilates the nonconstant squarefree monomials of degree at most $h-\delta$ in the label coordinates. As in \hyperlink{app:C.2}{Appendix~C.2}, its support spans at least $h+1-\delta$ dimensions. Otherwise the indicator of a support point on this span would extend to a polynomial of degree at most $h-\delta$ with zero constant term, contradicting orthogonality.

For $1\le t\le h-1$ the pairing
\[
W\times W^{*t}\longrightarrow K,\qquad
 (w,z)\longmapsto (B^{-1}w)\cdot(c*z)
\]
has rank at least $t$. Choose independent support labels $v_1,\ldots,v_t$, complete to a binary basis and write $x_i$ for the dual coordinates. Evaluate
\[
z_j=x_j\prod_{\substack{1\le l\le t\\l\ne j}}(1+x_l)
\]
on all labels to obtain words of $W^{*t}$ by expansion and repetition. Since $x_i z_j=\delta_{ij}z_j$ on every binary label for $1\le i,j\le t$, pairing the $x_i$ with the $z_j$ gives a diagonal matrix. Its $j$th diagonal entry $\sum_{v\ne0} f(v)z_j(v)/(\alpha\cdot v)$ has a pole at $\alpha\cdot v_j=0$. The term for $v_j$ has numerator one and all other linear denominators are nonproportional to $\alpha\cdot v_j$.

Put $q=h-1-\delta$ and $t_i=\max\{0,q-\lfloor\log_2 i\rfloor\}$ for $1\le i\le2D$. Since $2^{\sigma(s)}-1\le s$, for $0\le s<i$ we have $\sigma(s)\le\lfloor\log_2 i\rfloor$. When $t_i>0$ this gives $1+\sigma(s)+\delta+t_i\le h$, so \eqref{eq:D.6} implies $V_{i-1}\perp c*W^{*t_i}$. Thus $W\cap BV_{i-1}$ lies in the left kernel of the pairing, contributing at least $t_i$ extra dimensions. Starting from $\dim H\ge r+m$ we have $D-1$ increments of at least $r+t_i$ and $D+1=p$ of at least $g+t_i$. Summing gives
\[
\begin{gathered}
 n\ge\dim V_{2D}\ge Dr+pg+m+\sum_{i=1}^{2D}t_i,\\
 \sum_{i=1}^{2D}t_i=\sum_{j=1}^{q}(2^j-1)=2^{q+1}-2-q.
 \end{gathered}
\]
Substituting $\delta=1,0$ proves the two bounds.\nobreak\hfill$\square$

\subsection{The parity correction and distance}\hypertarget{app:D.6}{}

When every group is even, \hyperlink{thm:D.3}{Lemma~D.3} with $r=k$ gives the required lower bound for \eqref{eq:2.1b}. Now fix an odd group $G_i$. If a mask has odd weight on some fiber, \hyperlink{thm:D.4}{Lemma~D.4} gives $n\ge S+m-h$ with $m\ge h+1$. Otherwise every mask has even total weight. Adjoin $\mathbf1$ to $H$. Equation \eqref{eq:D.6} persists, since factors equal to one can be omitted and a check factor repeated. The restriction of $A$ remains injective and $W$ is still in the common radical.

If $\mathbf1+u$ with $u\in H$ were in the new common radical, pairing against each logical row $u_j$ for $j\in G_i$ using $\beta_{a_i}$ would force the corresponding logical coefficient of $u$ to be one. Hence $a_i\cdot u=s_i\bmod2=1$. Pairing $\mathbf1+u$ with $\mathbf1$ instead gives $a_i\cdot u=0$ since $|a_i|$ is even. This contradiction also excludes $\mathbf1\in H$ by taking $u=\mathbf1$. The common radical therefore remains $W$ and has codimension $k+1$.

Thus both applications of \hyperlink{thm:D.3}{Lemma~D.3} and the case covered by \hyperlink{thm:D.4}{Lemma~D.4} give $n\ge S+m-h$ with $m\ge h$. The construction in \hyperlink{sec:IIIA}{Sec.~III~A} attains $S$. Equality requires $m=h$, in particular $m=3$ for $T$.

\par\smallskip\noindent \textbf{Cost of increasing $d_Z$.} Suppose $d_Z\ge3$. Two sites with the same check label agree on every word of $H$, since the corresponding weight-two vector belongs to $W^\perp$ and hence to $H^\perp$ by distance. Retain one site per nonempty fiber and replace each mask on that fiber by its sum modulo two. The row dimensions and \eqref{eq:2.1b} persist, since the product in \eqref{eq:2.1b} is constant on each fiber. Errors on retained sites extend by zero with unchanged pairings. Some retained mask entry must be one. Each nonempty fiber now consists of a single site. Applying \hyperlink{thm:D.4}{Lemma~D.4} with $r=k$ to the compressed matrix, which has at most $\min\{n,2^m-1\}$ columns, gives
\[
\min\{n,2^m-1\}\ge Dk+pg+m+2p-h-1.
\]
The right-hand side is $S_{+}+m-h$. Hence $2^m-1\ge S_{+}$ and $n\ge S_{+}+m-h$, proving \eqref{eq:2.2b} for matrices. As in \hyperlink{app:D.4}{Appendix~D.4} this excludes $d_Z\ge3$ at equality, so every minimizing matrix has $d_Z=2$.\nobreak\hfill$\square$

For $T$ the right side is $3k+4g+m+4$. For ordinary triorthogonality we obtain a bound from the unmerged matrix after deleting zero columns. Some fiber has odd size since each logical row has odd weight and is constant on each fiber. The first two dimension increments with $\delta=0$ are therefore at least $k+2$ and $k+1$. The all-ones mask gives $W\perp V_2$ by \eqref{eq:D.6}, since $b$ and $b^2$ are check words. Hence $n\ge\dim V_2+m\ge3k+2m+3$ when $d_Z\ge3$.

\section{General codes for independent choices and a uniform layer}\hypertarget{app:E}{}

The construction uses two registers, one for the group weights and one for the multiplicity within their joint eigenspace. Within each fiber of $q$, assign distinct binary indices $j(x)$ of length
\[
b=\left\lceil\log\max_t |q^{-1}(t)|\right\rceil\le k-g.
\]
Indeed, the residues determine one omitted bit per group once the other bits are known. To obtain a uniform joint layer we compensate the difference between logical and physical weight separately in each term of the superposition.

\subsection{A memory with one uniform phase}\hypertarget{app:E.1}{}

Write $n_0(b,d)$ for the minimum length of a binary quantum memory for $b$ qubits at distance at least $d$. A sufficient condition for $n_0(b,d)\le N$, with $N\ge b$, is
\begin{equation*}
2^{b-N}\sum_{j=1}^{d-1}3^j\binom Nj<1.
\tag{E.1}\label{eq:E.1}
\end{equation*}
A uniformly sampled isotropic space of dimension $N-b$ in the binary symplectic representation of the Paulis has each nonzero vector in its symplectic orthogonal with probability $(2^{N+b}-1)/(2^{2N}-1)\le2^{b-N}$ by transitivity. Under \eqref{eq:E.1}, a union bound gives a positive probability that the stabilizer centralizer contains no nonidentity Pauli of weight below $d$. We will use
\[
\sum_{0\le j\le t}\lambda^j\binom mj\le(\mathrm e\lambda m/t)^t
 \qquad (\lambda\ge1,\quad 0<t\le m),
\]
by evaluating $(1+\lambda z)^m$ at $z=t/(\lambda m)$. Thus $n_0(b,d)\le b+8dL$ for $L=\lceil\log(2+b/d)\rceil$. For $b\ge1$ take $N=b+8dL$, so $L\ge2$, $N/d\le9\cdot2^L$ and the sum in \eqref{eq:E.1} is at most $(3\mathrm e N/d)^d<2^{d(7+L)}$. For $b=0$ the empty register suffices.

At distance two we also use a \textbf{two-check memory}. Take $N=b+2+(b\bmod2)$ and encode into the common $+1$ eigenspace of $X^{\otimes N}, Z^{\otimes N}$. The checks commute, leave dimension $2^{N-2}$ and detect every nonidentity one-qubit Pauli.

\par\addvspace{.7\baselineskip}\noindent\hypertarget{thm:E.1}{}\textbf{Lemma~E.1 (weight compensation).} Let $f:\{0,1\}^b\to R=\mathbb Z/Q$ be arbitrary. From a memory of distance at least $d$ on $N$ sites one can construct an encoding of distance at least $d$ on $N+(Q-1)d$ sites for which applying $U_Q$ to every site acts by $\omega^{f(x)}$ on input $x$. The construction preserves all diagonal phase readouts on the original sites.

\par\smallskip\noindent \emph{Proof.} We adapt the reference-frame construction in~\cite[Case 2]{r58} and extend the three-register phase-flip state of~\cite[Eq. (60b)]{r59} to $d$ cyclic registers. Encode $a\in R$ by $|a\rangle=|1^a0^{Q-1-a}\rangle$ for $0\le a<Q$, so a uniform layer contributes $\omega^a$. Write $|\nu_F\rangle=Q^{-1/2}\sum_a\omega^{\nu a}|a\rangle$. Fourier inversion gives
\begin{equation*}
\begin{aligned}
 |\chi_t\rangle&=Q^{-(d-1)/2}
 \sum_{a_1+\cdots+a_d=t}|a_1,\ldots,a_d\rangle\\
 &=Q^{-1/2}\sum_{\nu\in R}\omega^{-\nu t}|\nu_F\rangle^{\otimes d}.
 \end{aligned}
\tag{E.2}\label{eq:E.2}
\end{equation*}
An operator $B$ touching $s<d$ registers leaves at least one intact, so only equal Fourier indices contribute in \eqref{eq:E.2}. Write $B_\nu$ for its expectation on $|\nu_F\rangle^{\otimes s}$. Then
\begin{equation*}
\langle\chi_t|B|\chi_{t'}\rangle
 =Q^{-1}\sum_\nu\omega^{\nu(t-t')}B_\nu.
\tag{E.3}\label{eq:E.3}
\end{equation*}
Equation \eqref{eq:E.3} includes errors on part of a register and the case $s=0$.

Let $V|x\rangle=\sum_y v_{yx}|y\rangle$ be the memory, $D_0=U_Q^{\otimes N}$ and $U_f|x\rangle=\omega^{f(x)}|x\rangle$. Define
\begin{equation*}
\begin{aligned}
 \widetilde V|x\rangle
 &=\sum_y v_{yx}|y\rangle|\chi_{f(x)-|y|}\rangle\\
 &=Q^{-1/2}\sum_{\nu\in R}D_0^\nu V U_f^{-\nu}|x\rangle\otimes|\nu_F\rangle^{\otimes d}.
 \end{aligned}
\tag{E.4}\label{eq:E.4}
\end{equation*}
In the first line every occupied string has total weight $f(x)$ modulo $Q$. Any diagonal product implementing a logical phase on the original memory acts by the same phase on every term for this $x$, so extending it by identities preserves the readout. For an error $A\otimes B$ of weight below $d$, conjugation by $D_0^\nu$ preserves the support of $A$, giving $V^\dagger D_0^{-\nu} A D_0^\nu V=\alpha_\nu I$. Using \eqref{eq:E.3} in \eqref{eq:E.4} then gives
\[
\widetilde V^\dagger(A\otimes B)\widetilde V
 =Q^{-1}\sum_\nu B_\nu\,\alpha_\nu I.
\]
For the identity this equals $I$. Linearity proves the distance claim.\nobreak\hfill$\square$

\par\smallskip\noindent \textbf{Rates for a joint $T$ gate.} For $g=1$ and distance tending to infinity, the supremum of achievable $\liminf k/n$ is $1/3$ for stabilizer codes and one for general codes, for either a uniform joint layer or arbitrary local factors. \hyperlink{thm:2.1}{Theorem~2.1} gives the stabilizer ceiling. Wills~\cite[Theorem 2 and Remark 1.2]{r18} gives uniform CSS families at every fixed rate strictly between zero and $1/3$ with distance tending to infinity. Complementing the logical input exchanges $T$ and its inverse up to a scalar, and any residual eighth root can be canceled by at most seven fixed sites in $|1\rangle$. For general codes take $f(x)=|x|\bmod8$ in \hyperlink{thm:E.1}{Lemma~E.1}. The length $n_0(k,d)+7d$ is $k+o(k)$ for any $d=o(k)$.

For later use, $\sum_{j\le tN}\binom Nj\le2^{NH_2(t)}$ for $0\le t\le1/2$, where $H_2(t)=-t\log t-(1-t)\log(1-t)$ with continuous endpoint values. For $0<t\le1/2$ this follows by bounding each factor $t^j(1-t)^{N-j}$ in the partial binomial sum from below by $2^{-NH_2(t)}$.

\subsection{Protecting the group weights}\hypertarget{app:E.2}{}

The following label encoding works for every $Q$, including composite orders. Use the cyclic registers of~\cite[Sec. 3.6]{r21}, the lifted bases of~\cite[Lemma S2]{r12} and the digit readout of~\cite[Eqs. (2)--(3)]{r12}. Write $\operatorname{dig}(y)$ for the concatenation of $h_Q=\lceil\log Q\rceil$ binary digits per entry of $y\in R^{N_{\rm c}}$, using representatives $0,\ldots,Q-1$. Applying exponent $2^\ell c_j$ to digit $\ell$ of register $j$ (starting at zero) implements $\omega^{\sum_j c_j y_j}$.

For $t\in R^g$ we use strings
\begin{equation*}
y=v^\top A+t^\top L,\qquad v\in R^s,\qquad N_{\rm c}=g+2s,
\tag{E.5}\label{eq:E.5}
\end{equation*}
where the $s$ rows of $A$ and $g$ rows of $L$ extend to a basis of $R^{N_{\rm c}}$. Thus $t$ and $v$ can be read linearly from $y$. We require distinct strings to differ in at least $d$ registers, and the projection of $y$ on any fewer than $d$ registers to be uniform for fixed $t$ and uniform $v$.

Put $L_1=\lceil\log(2+g/d)\rceil$, $s=8dL_1$ and $N_{\rm c}=g+2s$. We use the Chinese remainder decomposition for composite-order registers as in~\cite[Sec. 3.6]{r21}. For each prime $\ell$ dividing $Q$, choose a basis of $\mathbb F_\ell^{N_{\rm c}}$, with both the span of the first $s+g$ rows and the orthogonal complement of the first $s$ rows of distance at least $d$. For a uniformly sampled basis, each space is marginally uniform of codimension $s$, so a given nonzero word lies in it with probability $(\ell^{N_{\rm c}-s}-1)/(\ell^{N_{\rm c}}-1)\le\ell^{-s}$. The failure probability is at most
\[
2\ell^{-s}\sum_{j=1}^{d-1}(\ell-1)^j\binom{N_{\rm c}}j
 \le 2\ell^{d-1-s}(\mathrm e N_{\rm c}/d)^d <1.
\]
The last inequality follows from $N_{\rm c}/d\le17\cdot2^{L_1}$ and $L_1\ge2$. For each prime, lift a good basis to the corresponding prime power in $Q$ and combine the basis matrices entrywise by the Chinese remainder theorem. The combined basis matrix is invertible over $R$. For any nonzero coefficient difference in the first $s+g$ rows, take a prime power component on which it is nonzero and factor out the largest common power of that prime. The remaining combination modulo the prime has weight at least $d$. Its nonzero coordinates remain nonzero when the factor is restored. Also, on any set of fewer than $d$ columns the first $s$ rows project surjectively in each prime power component since dependence modulo the prime would violate the dual distance and a nonsingular minor lifts to a unit. The projections are therefore surjective over $R$. Take $A,L$ from the first $s$ and next $g$ rows of the combined basis. This gives both properties, with $s=O(d\log(2+g/d))$.

\par\smallskip\noindent \textbf{Distance two and the 24-site example.} For every $Q=2^h$ set $m=2\lceil g/2\rceil$ and pad $t$ with a zero if needed. Thus \eqref{eq:E.5} uses $m$ labels, $s=1$ and $N_{\rm c}=m+2$. Use $J_m$ of~\cite[Lemma S4, Eqs. (S11)--(S12)]{r12} with $\epsilon_i=1$ for $i\le m/2$ and $-1$ otherwise,
\[
y=(t_1+v,\ldots,t_m+v,v,v-\textstyle\sum_i\epsilon_i t_i),\qquad v\in R.
\]
Each register is uniform for uniform $v$. Since $\sum_i\epsilon_i=0$, the last symbol equals $y_{m+1}-\sum_i\epsilon_i y_i$. All coefficients are units, so deleting any symbol still allows recovery of $v,t$. Thus distinct strings differ in at least two registers. Subtracting register $m+1$ reads each label.

For individual control the length is $h(2\lceil k/2\rceil+2)$. At $h=3$ and $k=6$ this is the 24-site code of \hyperlink{sec:IVA}{Sec.~IV~A}. Applying $Z$ to the low bits of registers $i$ and $m+1$ implements logical $Z_i$, proving distance two.

\subsection{Combining the two blocks}\hypertarget{app:E.3}{}

Take $t=q(x)$ in \eqref{eq:E.5} and let $\mathcal V$ be a memory of distance at least $d$ for the $b$-bit index $j(x)$. Define
\begin{equation*}
V_*|x\rangle=Q^{-s/2}\sum_{v\in R^s}
 |\operatorname{dig}(v^\top A+q(x)^\top L)\rangle
 \otimes\mathcal V|j(x)\rangle.
\tag{E.6}\label{eq:E.6}
\end{equation*}
The cyclic registers give all group readouts. For an error $B\otimes C$ of weight below $d$, with $B$ on the registers, scalar compression $\mathcal V^\dagger C\mathcal V=\alpha_C I$ forces equal indices in any nonzero contribution. We therefore need separation by at least $d$ registers only between distinct strings at fixed $j$. Since $B$ touches fewer than $d$ registers, only equal strings $y$ contribute. They determine $v$ and $q(x)$, which together with $j$ fix $x$. The diagonal entry
\[
\alpha_C\,\mathbb E_v\langle\operatorname{dig}(y)|B|\operatorname{dig}(y)\rangle
\]
is independent of $x$ by uniform projection on the registers meeting $B$. This includes normalization. For a uniform layer apply \hyperlink{thm:E.1}{Lemma~E.1} with $f(x)=|x|\bmod Q$. To make the sum of the readout vectors uniform, keep the readout vectors $u_i$ for $i<g$ and take $\mathbf1-\sum_{i<g}u_i$ for the last group.

\par\smallskip\noindent \textbf{Finite saving for $T$.} At $d=2$ take the full index $j(x)=x$ in the two-check memory of \hyperlink{app:E.1}{Appendix~E.1}. A single uniform shift $v\in\mathbb Z/8$ now suffices with
\[
y=(v,v+q_1(x),\ldots,v+q_g(x)).
\]
At fixed $x$ changing $v$ changes all $g+1$ registers, and each is uniform. Subtracting the first register's phase reads each group. The length without compensation is $k+3g+5+(k\bmod2)$. Subtracting this length from \eqref{eq:2.2a} gives $2k+g-1+3\epsilon-(k\bmod2)\ge2k$, since odd $k$ forces $\epsilon=1$. For the remaining bounds we return to the $b$-bit fiber index and the separated strings of \hyperlink{app:E.2}{Appendix~E.2}.

\par\smallskip\noindent \textbf{Counting sites.} With a shortest index memory, the length of \eqref{eq:E.6} after compensation is
\[
h_Q N_{\rm c}+n_0(b,d)+(Q-1)d.
\]
For $T$ this is at most $b+3g+O(d\log(2+k/d))$. Using $b\le k-g$ and subtracting from \eqref{eq:2.2a} proves \eqref{eq:2.3} by monotonicity in the distance.

At fixed $h$ the same leading length also follows from the random construction of Wu, Lin, and Cheng~\cite{r12}. Use $K=g+\lceil b/h\rceil$ logical clocks for the residues and the index. In their Eq.~(S3) allow all labels in $R^K$. Invertibility of their matrix $B$ still gives disjoint cosets and the readout in Eq.~(S4). For a Weyl error $(a,z)$ the character sum in Eq.~(S7) vanishes unless $G(z-aA)^\top=0$. With $M=K+r$ physical clocks, their Lemma~S7 and a union bound over nonzero pairs on fewer than $d$ clocks give a failure probability of at most
\[
 2^{-r}\sum_{j=1}^{d-1}\binom Mj(Q^2-1)^j.
\]
For $d=o(k)$, the volume estimate in \hyperlink{app:E.1}{Appendix~E.1} makes this less than one for a suitable $r=O_h(d\log(2+k/d))$. A qubit error of weight below $d$ meets fewer than $d$ clocks. With \hyperlink{thm:E.1}{Lemma~E.1} the length is $hM+(Q-1)d$.

\par\smallskip\noindent \textbf{Exact encoding for \eqref{eq:2.3}.} The memory guaranteed by \eqref{eq:E.1} is a stabilizer code, so we can choose a Clifford encoder for it. The injective map $x\mapsto(q(x),j(x))$ can be evaluated reversibly, with the original input cleared using its inverse on the image. For $Q=8$, Hadamards prepare the uniform $v$ in \eqref{eq:E.6}. The basis extension in \eqref{eq:E.5} makes the map from $(v,q(x))$ to the register string reversible over $\mathbb Z/8$. Binary reversible computations use $X$, CNOT, and Toffoli gates. Finally, the Fourier transforms and controlled phases for \eqref{eq:E.4} in \hyperlink{app:E.6}{Appendix~E.6} use only Hadamards, reversible arithmetic, and phase powers of order dividing eight (\hyperlink{app:H.5}{Appendix~H.5}). Thus an exact Clifford+$T$ encoder exists at the stated lengths.

The exact choice of $b$ gives a smaller overhead for large groups. Write $\mu_\ell$ for the largest probability of a residue modulo eight under $\operatorname{Bin}(\ell,1/2)$. Independence of the groups under a uniform input gives $\max_t|q^{-1}(t)|=2^k\prod_i\mu_{s_i}$. Thus $b+3g=k+\lceil\sum_i\log(8\mu_{s_i})\rceil$. For $\ell\ge1$, fixing the first $\ell-1$ bits leaves two equiprobable residues, so $\mu_\ell\le1/2$. Fourier inversion on $\mathbb Z/8$ gives
\[
8\mu_\ell\le1+\sum_{j=1}^7|\cos(\pi j/8)|^\ell\le 1+6\cos(\pi/8)^\ell.
\]
Hence $\log(8\mu_\ell)\le\min\{2,6\cos(\pi/8)^\ell/\ln 2\}$, giving the upper bound in \eqref{eq:2.4} with $C=6/\ln2$ after absorbing the rounding into the distance term.\nobreak\hfill$\square$

\par\smallskip\noindent \textbf{Individual control at distance two.} Pad the input with zeros to a multiple of four. Each four-bit block uses eleven physical sites, and all blocks share an eight-bit seed.

Let $P$ be the $4\times4$ matrix with zero diagonal and ones elsewhere. Its determinant is $-3$. Let $V_0$ retain just the first two columns of $P$, setting the others to zero, and put $V_1=P-V_0$. Let the three columns of $G$ be a binary basis for the even-weight subspace of $\mathbb F_2^4$.

Choose a fair bit $a$, a vector $\beta$ uniform on $(\operatorname{im}V_a)^\perp$ over $\mathbb F_2$ conditional on $a$, and an independent uniform $\lambda\in\mathbb F_2^3$. Since $V_a$ has rank two, the eight-bit seed $z=(a,\beta,\lambda)$ takes $2\cdot4\cdot8=64$ equiprobable values. For a four-bit input $x'$ put
\[
\begin{gathered}
 u=x'\oplus a\mathbf1,\quad v=(\beta+V_a x')\bmod2,\\
 r=\frac{\beta+V_a x'-v}{2}\bmod2,
 \end{gathered}
\]
using integer lifts in the numerator. Each retained column has weight three, the two columns overlap in two positions, and both meet $\beta$ evenly. Thus $|v|\equiv|\beta|+3|x'_{I_a}|\pmod4$, where $I_a$ is the retained pair. The entries of the numerator sum to a multiple of four, so $r$ has even weight.

Write $r=Gc$ over $\mathbb F_2$ and put $w=\lambda\oplus c$. For each fixed $x'$, every bit of $u$ and $w$ is fair by the choices of $a$ and $\lambda$. The span of the retained columns contains no unit vector, so each bit of $\beta$ and hence of $v$ is fair even conditional on $a$. Over $\mathbb Z/8$ we have
\begin{equation*}
(V_1-V_0)(u-a\mathbf1)+2(v-\beta)+4G(w-\lambda)=P x'.
\tag{E.7}\label{eq:E.7}
\end{equation*}
To verify \eqref{eq:E.7}, use $u-a\mathbf1=(-1)^a x'$ and $G(w-\lambda)\equiv r\pmod2$. The last two terms on the left then sum to $2V_a x'$ modulo eight. Since $\det P=-3$ is a unit modulo eight, multiplying by $P^{-1}$ expresses each input bit as a linear function of the block and seed bits. Powers of $T$ therefore implement every request, with contributions on shared seed bits added modulo eight.

Let $W=W(x,z)$ concatenate the blocks $(u,v,w)$ followed by a single copy of $z$. Encode by
\[
|x\rangle\longmapsto \frac1{\sqrt{128}}\sum_z\sum_{e=0}^1
 |W,e,e\oplus(|W|\bmod2)\rangle,
\]
where the sum runs over all 64 seeds and both values of $e$. Each string determines $z,e$ and recovers $x$ from the $u$ bits. All strings have even weight, so one-site flips have zero compression. Each bit, including every seed bit, is fair for fixed $x$, giving scalar compression for diagonal errors.

Apply \hyperlink{thm:E.1}{Lemma~E.1} with $f(x)=|x|\bmod8$ for the uniform layer. For any unpadded input bit $x'_i$, applying $Z$ to $u_i$ and $a$ still implements logical $Z_i$, so the distance is exactly two. Counting the seed, parity protection and compensation gives $11\lceil k/4\rceil+8+2+14=11\lceil k/4\rceil+24$ sites.\nobreak\hfill$\square$

\subsection{The entropy cost of group control}\hypertarget{app:E.4}{}

We prove the converse in \hyperlink{thm:2.4}{Theorem~2.4} by conditioning on a balancing bit and the outcomes on $n-g$ sites.

\par\smallskip\noindent \textbf{The phase equations.} Choose monomial representatives of the group generators in the common product basis of \hyperlink{thm:A.3}{Lemma~A.3}. Their squares are diagonal and implement the logical $S=T^2$ gates. Let $\theta_j\in(\mathbb R/\mathbb Z)^g$ record their relative phases in turns at site $j$. Every string $y$ in the support of $V|x\rangle$ satisfies
\begin{equation*}
\sum_j\theta_j y_j=\beta+t(x)/4,\qquad t(x)=q(x)\bmod4,
\tag{E.8}\label{eq:E.8}
\end{equation*}
with a common offset $\beta$.

The group generated by the columns $\theta_j$ contains $\beta$ and all $e_i/4$ by \eqref{eq:E.8} on the zero and weight-one inputs. In this finitely generated abelian group the elements of finite $2$-power order form a finite direct summand $L$. Projecting onto $L$ fixes every $t(x)/4$, so we retain \eqref{eq:E.8} and the same notation for the projected columns and offset. For $a=2,4$ the subgroup killed by $a$ in $L$ is exactly $(\tfrac1a\mathbb Z/\mathbb Z)^g$. Its size for $a=2$ gives $g$ cyclic factors, and its size for $a=4$ implies that all have order at least four.

Reduce these cyclic coordinates modulo four by $\rho:L\to(\mathbb Z/4)^g$. Since the projected columns generate the target, we can choose $g$ columns independent modulo two. Write $P=(P_1,\ldots,P_g)$ for their sites and $M$ for the corresponding matrix over $\mathbb Z/4$. Its odd determinant makes it invertible, so $\psi=M^{-1}\rho$ satisfies $\psi(\theta_{P_i})=e_i$. If a cyclic factor has order greater than four, $\psi$ can lose information about $t/4$. We use only the entropy of its image.

\par\smallskip\noindent \textbf{Balancing the measurement.} Draw a uniform input $X$ and an independent fair bit $C$. For $C=0$ measure $V|X\rangle$ in the chosen basis. For $C=1$ measure $V|\mathbf1-X\rangle$ and complement every outcome bit. Denote the resulting string by $Y$. Detection makes each original one-site marginal independent of the input. Thus each $Y_j$ is fair conditional on $X$. For either fixed $C$, before any complementation the measured state averaged over the input is $VV^\dagger/2^k$. No outcome has probability greater than $2^{-k}$, so $H(Y\mid C)\ge k$.

Writing $\mathbf s=(s_1,\ldots,s_g)$, the offset in \eqref{eq:E.8} is now $\beta_0=\beta$ or $\beta_1=\sum_j\theta_j-\beta-\mathbf s/4$, since $t(\mathbf1-X)=\mathbf s-t(X)\bmod4$. Applying $\psi$ gives
\[
\begin{gathered}
 Y_P=\widetilde t+Z\pmod4,\qquad
 \widetilde t=\psi(t(X)/4),\\
 Z=\psi\left(\beta_C-\sum_{j\notin P}\theta_jY_j\right).
 \end{gathered}
\]
Thus $Z$ is determined by $(Y_{P^c},C)$ and $H(\widetilde t)\le H(t(X))$.

\par\smallskip\noindent \textbf{One bit of each transformed residue.} Write $\widetilde t_i=2a_i+b_i$ with $a_i,b_i$ binary. The pair $(A_i,B_i)=(a_i,a_i\oplus b_i)$ determines $\widetilde t_i$. The parity of $Z_i=Y_{P_i}-\widetilde t_i\bmod4$ is fair conditional on $\widetilde t$, because $Y_{P_i}$ is fair conditional on $X$. The high bit of $Z_i$ is $A_i$ for even parity and $B_i$ for odd parity. Conditioning on $Z_i$ thus reveals a fair choice of one of the two bits. With $\widetilde t_{<i}=(\widetilde t_1,\ldots,\widetilde t_{i-1})$, we obtain
\[
\begin{aligned}
 H(\widetilde t_i\mid \widetilde t_{<i},Z_i)
 &=H(\widetilde t_i\mid \widetilde t_{<i})\\
 &\quad-\tfrac12 H(A_i\mid \widetilde t_{<i})\\
 &\quad-\tfrac12 H(B_i\mid \widetilde t_{<i})\\
 &\le\tfrac12 H(\widetilde t_i\mid \widetilde t_{<i}).
 \end{aligned}
\]
The inequality uses conditional subadditivity. Since conditioning on all of $Z$ gives at least as much information as conditioning on $Z_i$, the chain rule yields $H(\widetilde t\mid Z)\le\sum_i H(\widetilde t_i\mid \widetilde t_{<i},Z_i)\le H(\widetilde t)/2$. Consequently
\[
\begin{aligned}
 k&\le H(Y\mid C)\le n-g+H(Y_P\mid Z)\\
 &=n-g+H(\widetilde t\mid Z)\le n-g+\tfrac12 H(t(X)),
 \end{aligned}
\]
proving \eqref{eq:2.5}.

To obtain \eqref{eq:2.4}, take a single residue $J=\operatorname{Bin}(s,1/2)\bmod4$ with the same two-bit representation $(A,B)$. The four sign pairs $((-1)^A,(-1)^B)$ in residue order are $(1,1),\allowbreak (1,-1),\allowbreak (-1,-1),\allowbreak (-1,1)$. Hence
\[
(\mathbb E(-1)^A)^2+(\mathbb E(-1)^B)^2
 =2|\mathbb E\,\mathrm i^J|^2=2^{1-s}.
\]
Subadditivity and $1-H_2((1+u)/2)\ge u^2/(2\ln2)$, which follows by differentiation, give $1-H(J)/2\ge 2^{-s}/(2\ln2)$. The group residues are independent, so summing proves the lower bound in \eqref{eq:2.4} with $c=1/(2\ln2)$.\nobreak\hfill$\square$

\subsection{Less than half the stabilizer length with a uniform joint request}\hypertarget{app:E.5}{}

For \hyperlink{thm:2.3}{Theorem~2.3}(i) use \eqref{eq:E.6}, padding the memory to $N$ sites. The length including compensation is $hN_{\rm c}+N+(Q-1)d$.

For $k\ge401$ take
\[
d=\lceil k/200\rceil,\; s=\lceil k/20\rceil,\;
 N_{\rm c}=g+2s,\; N=b+\lceil 0.06k\rceil.
\]
We have $N_{\rm c}\le1.105k$ and $N\le1.063k$. As $Q=2^h$, only the binary field is needed in the basis choice of \hyperlink{app:E.2}{Appendix~E.2}. With $t=k/200$ we have $d-1<t$ and
\[
\begin{aligned}
 \log\!\left(2\sum_{j=1}^{d-1}\binom{N_{\rm c}}j\right)
 &\le1+t\log(221\mathrm e)<k/20,\\
 \log\!\left(\sum_{j=1}^{d-1}3^j\binom Nj\right)
 &\le t\log(638\mathrm e)<0.06k.
 \end{aligned}
\]
Here we used the partial-sum bound of \hyperlink{app:E.1}{Appendix~E.1}. Both the register union bound and \eqref{eq:E.1} apply. Since $b\le k-g$,
\[
\begin{aligned}
 n&=hN_{\rm c}+N+(Q-1)d\\
 &\le k+(h-1)g+(0.06+0.10h+Q/200)k\\
 &\quad+1+2h+Q,\\
 n/k&\le1.0625+0.105h+0.0075Q+(h-1)g/k\\
 &<\tfrac12(D+pg/k).
 \end{aligned}
\]
For the last inequality, $h-1\le p/2$ and $1.0625+0.105h+0.0075Q<D/2$ at $h=3$, with increasing slack as $h$ increases. Thus $n<S/2$ and $n<Qk/2$, giving the stated relative distance. For the example in \hyperlink{sec:IIC}{Sec.~II~C}, $k=401$ and $h=3$ give $s=21$, $N=b+25$, and $d=3$. Hence $n=3(g+42)+b+25+21\le573+2g$.\nobreak\hfill$\square$

\subsection{One clock block for all partitions}\hypertarget{app:E.6}{}

\par\smallskip\noindent \emph{Proof of \hyperlink{thm:2.3}{Theorem~2.3}(ii).} Denote the slack in part (ii) by $\varepsilon$ to distinguish it from the workspace parameter in \hyperlink{app:H}{Appendix~H}. We use the full logical clocks of Appendices~\hyperlink{app:H.2}{H.2}--\hyperlink{app:H.4}{H.4}. The high digits that serve as gauge qubits in \hyperlink{thm:2.5}{Theorem~2.5} can store input data here. \hyperlink{thm:E.1}{Lemma~E.1} supplies the uniform joint layer. The length counts the stored block. Ideal encoding and recovery may use polynomial workspace, unrestricted connectivity, measurements and classical feedforward. Recovery corrects arbitrary errors on at most $\lfloor(d-1)/2\rfloor$ qubits or erasures at fewer than $d$ known positions.

Omit one bit per group and store $q(x)$ in the first $g$ clocks. Pack the other $k-g$ bits in groups of $h$ into the remaining clocks, padding the last word with zeros if necessary. The total number of clocks is
\[
\begin{gathered}
 t=g+\lceil(k-g)/h\rceil,\qquad A=k+(h-1)g,\\
 A\le ht\le A+h-1.
 \end{gathered}
\]
Subtraction modulo $Q$ recovers each omitted bit. This reversible relabeling uses $t\ge k/h$ clocks even for one group, and for singleton groups the labels alone suffice.

Apply \hyperlink{app:H.2}{Appendix~H.2} with $t$ free $R$ coordinates and slack $\eta=h\varepsilon/4$, fixing all other logical coordinates to zero. For $N$ physical clocks the length before compensation is
\[
n_0=hN\le(1+\varepsilon/4)ht\le(1+\varepsilon/2)A,
\]
for all sufficiently large $k$. For $c\in R^g$, extend $c$ by $t-g$ zeros. The exponents $\Lambda^\top(c,0)$ on the physical clocks implement the request by the digit readout of \hyperlink{app:H.2}{Appendix~H.2}. For fixed parameters the constituent codes are fixed finite tables. The primes in the fixed progression can be found by enumeration and trial division in polynomial time in $t$ since $N=O(t)$. The Cayley graphs, Smith reductions, reversible encoder and selectors are therefore deterministic polynomial-time constructions.

Let $\delta_*$ be the distance fraction of \hyperlink{app:H.3}{Appendix~H.3} and $c_0$ the constant $c$ in \hyperlink{thm:H.2}{Lemma~H.2}. Choose $d=\lfloor\gamma k\rfloor$ with a fixed rational
\[
0<\gamma<\min\{\delta_*,c_0/(2h),\varepsilon/[2(Q-1)]\}.
\]
The full space has distance at least $\delta_* n_0\ge d$. An error supported on fewer than $d$ qubits expands in Weyl errors on at most $d-1$ clocks. Each has reduced weight $w\le2(d-1)\le c_0 N$ since $k\le hN$. The sequential decoder of \hyperlink{app:H.4}{Appendix~H.4} with perfect syndromes therefore corrects their span, including errors after replacing erased qubits. Inverting the encoder and the relabeling recovers the input.

Apply \hyperlink{thm:E.1}{Lemma~E.1} with $f(x)=|x|\bmod Q$. The length $n=n_0+(Q-1)d\le(1+\varepsilon)A$ gives $d\ge\delta n$ with $\delta=\gamma/[2h(1+\varepsilon)]$ for large $k$. To prepare \eqref{eq:E.4}, use $h$ Hadamards to create the uniform control $\nu$ for the powers $U_f^{-\nu}$ before encoding and $D_0^\nu$ afterwards. Copy the label into $d-1$ zero registers and convert all $d$ copies to unary Fourier states, leaving no separate control. For fixed $h$ these operations use a fixed finite set of exact one- and two-qubit gates.

For recovery, measure each auxiliary register in a basis extending $\{|\nu_F\rangle:\nu\in R\}$. With at most $\lfloor(d-1)/2\rfloor$ errors, more than half of the registers are intact and identify $\nu$. For fewer than $d$ known erasures, discard the outcomes on touched registers and use any intact one. In either case only the identified $\nu$ contributes to the measurement branch, by linearity in products of data and auxiliary errors. Undo $D_0^\nu$, which preserves data error supports by conjugation, decode the data, and apply $U_f^\nu$. In each branch the recovered logical state factors from the error and measurement records. Re-encoding restores the stored block if desired.\nobreak\hfill$\square$

\section{The rate limit for a uniform phase}\hypertarget{app:F}{}

For two distinct logical eigenvalues, Ehara and Haruna~\cite[Eq. (16)]{r39} give $n\ge Qd_{\rm diag}/2$ for uniform layers with even diagonal distance $d_{\rm diag}$. When $k\ge Q-1$, all $Q$ eigenvalues occur and force the total length to be at least $(Q-1)d$, the number of extra sites in \hyperlink{thm:E.1}{Lemma~E.1}. We use the eigenspace dimensions to prove the converse in \hyperlink{thm:4.1}{Theorem~4.1} and derive the moment identities needed for the construction in \hyperlink{app:G}{Appendix~G}.

\subsection{The cost of simultaneous weight moments}\hypertarget{app:F.1}{}

Suppose $k\ge Q-1$. For each $t\in R$ choose a unit code vector of eigenvalue $\omega^t$ and let $p_{t,w}$ be its probability of physical weight $w$. Only $w\equiv t\pmod Q$ can occur. If $\widehat W=\sum_j|1\rangle\langle1|_j$ denotes the weight operator, the falling factorial $(\widehat W)_j$ is a sum of terms supported on at most $j$ sites. For $0\le j<d$ its expectation $\mu_j$ is independent of the chosen vector by scalar compression.

Ouyang~\cite[Lemma 3.1]{r43} used repeated roots of polynomials to impose moment identities in permutation-invariant codes. Here the distance condition forces repeated roots for every uniform implementation. The polynomial $F(z)=\sum_{t,w}p_{t,w}z^w$ has $F(1)=Q$. At any nontrivial $Q$th root $\zeta$,
\[
\begin{aligned}
 \zeta^j F^{(j)}(\zeta)&=\sum_{t\in R}\zeta^t\sum_w (w)_j p_{t,w}\\
 &=\mu_j\sum_{t\in R}\zeta^t=0,\; 0\le j<d.
\end{aligned}
\]
Thus $(1+z+\cdots+z^{Q-1})^d$ divides $F$. Since $F$ is nonzero and has degree at most $n$, the total length satisfies $n\ge(Q-1)d$.

\par\smallskip\noindent \textbf{Using the eigenspace dimensions.} Each eigenvalue has multiplicity at least $2^{k-Q+1}$, since the first $k-Q+1$ bits of a logical input can be set arbitrarily and its last $Q-1$ bits can supply any residue. For any integer $a$ satisfying
\[
2\sum_{w=0}^{a-1}\binom nw<2^{k-Q+1},\qquad 0\le a\le n/2,
\]
we may choose every one of the $Q$ vectors above orthogonal to all strings of weight below $a$ or above $n-a$. The resulting $F$ has degree at most $n-a$ and a zero of multiplicity at least $a$ at the origin. Hence
\begin{equation*}
n\ge 2a+(Q-1)d.
\tag{F.1}\label{eq:F.1}
\end{equation*}
\par\smallskip\noindent \textbf{Converse for \hyperlink{thm:4.1}{Theorem~4.1}.} Consider any subsequence with $k/n\to R_*>0$. Since $Q=o(n)$, eventually $k\ge Q-1$, and the lower bound $2^{k-Q+1}$ on every eigenspace dimension is $2^{R_*n+o(n)}$. For each $0<\alpha<H_2^{-1}(R_*)$, with the inverse taken on $[0,1/2]$, the entropy estimate in \hyperlink{app:E.1}{Appendix~E.1} gives the tail inequality with $a=\lfloor\alpha n\rfloor$. If $Qd/n\to\infty$, the bound $n\ge(Q-1)d$ alone contradicts the existence of this subsequence. For a finite limiting value of $Qd/n$, we have $d=o(n)$ and \eqref{eq:F.1} gives $2\alpha+\tau\le1$. This rules out positive subsequential rates for $\tau\ge1$. For $0\le\tau<1$, continuity gives
\[
R_*\le H_2((1-\tau)/2).
\]
This holds in particular for the limsup of any family.

\subsection{Positive weights for exact averages}\hypertarget{app:F.2}{}

Disjoint subsets of a classical code can remove the error-correction conditions involving bit flips~\cite[Eqs. (7)--(8)]{r60}. Convex methods also yield subspaces with matching moments in permutation-invariant and related codes~\cite[Theorem VII.5]{r61}. Here the uniform phase fixes the required residue of each occupied weight. We need exponentially many disjoint supports with prescribed moments, including many supports in the same weight class.

Let $\Omega$ be the $n$-bit cube or a shell $\Omega_w$ of strings of weight $w$. Put
\[
B_n=\sum_{j=0}^{d-1}\binom nj.
\]
Here $B_n$ counts a Hamming ball of radius $d-1$ and bounds the dimension $r$ of the real multilinear polynomials of degree below $d$ restricted to $\Omega$.

\par\smallskip\noindent \textbf{Positive weights.} We use the least-squares integration weights of~\cite[Eq. (3.1) and Remark 1]{r62} for the label classes in \hyperlink{app:G}{Appendix~G}. Write $\phi(z)$ for the vector of values of an orthonormal basis under the uniform law, starting with the constant one. Then
\[
\mathbb E\phi=e_1,\qquad \mathbb E\phi\phi^\top=I_r,\qquad \|\phi(z)\|^2=r.
\]
The squared norm is constant by transitivity of coordinate permutations on a shell or bit flips on the cube, acting orthogonally on this polynomial space. Its mean is $r$.

Given points $z_i\in\Omega$ with initial weights $a_i>0$, put $A=\sum_i a_i\phi(z_i)\phi(z_i)^\top$ and $E=A-I_r$. If $\|E\|_{\rm op}\le1/4$ and $\sqrt r\|Ee_1\|\le1/4$, then $\|A^{-1}\|_{\rm op}\le4/3$ and $\|A^{-1}e_1-e_1\|=\|A^{-1}Ee_1\|\le1/(3\sqrt r)$. Using $\phi(z_i)^\top e_1=1$ gives
\[
\begin{gathered}
 \lambda_i=a_i\phi(z_i)^\top A^{-1}e_1\ge 2a_i/3,\\
 \sum_i\lambda_i\phi(z_i)=AA^{-1}e_1=e_1.
\end{gathered}
\]
This gives normalization and every required uniform average.

\subsection{Matching moments across shells}\hypertarget{app:F.3}{}

\par\smallskip\noindent \textbf{Matching the residues.} For any integer $Q\ge2$ with $(Q-1)d\le n$, set
\[
\begin{gathered}
 a=\left\lfloor\frac{n-(Q-1)d}{2}\right\rfloor,\\
 G_0(z)=Q^{1-d}z^a(1+z+\cdots+z^{Q-1})^d=\sum_w g_w z^w.
 \end{gathered}
\]
The coefficients are nonnegative and supported in $[a,n-a]$. For any polynomial $q$ of degree below $d$,
\begin{equation*}
\sum_{w\equiv t\bmod Q}g_w q(w) \quad\text{is independent of }t.
\tag{F.2}\label{eq:F.2}
\end{equation*}
For $q(w)=(w)_j$ the nonconstant Fourier coefficients vanish by the derivative identity of \hyperlink{app:F.1}{Appendix~F.1}, since the nontrivial $Q$th roots have multiplicity at least $d$ in $G_0$. These polynomials span the required space. Each residue has mass one by $G_0(1)=Q$. Within any residue, sample $w$ with these probabilities, then a string with the uniform shell moments through degree $d-1$. The resulting moments are independent of the residue, since a product of $j<d$ distinct bits has shell mean $(w)_j/(n)_j$.

\par\smallskip\noindent \textbf{Distance from moments.} Given one distribution per input, use the square roots of its probabilities as amplitudes. If supports are disjoint and all distinct occupied strings have distance at least $d$, the encoding is isometric and every Pauli of weight below $d$ containing a flip has zero compression. Diagonal Paulis act by products of signs $1-2z_i$. Thus matching all moments through degree $d-1$ gives scalar compression.

\section{The cost of phase precision at positive relative distance}\hypertarget{app:G}{}

We first prove a lower bound on the length needed to distinguish the requests in \hyperlink{thm:2.3}{Theorem~2.3}(iii). A common construction then gives the upper bounds for site-dependent powers and for a uniform joint layer. In particular, \hyperlink{thm:G.2}{Theorem~G.2}(ii) proves achievability in \hyperlink{thm:4.1}{Theorem~4.1}. For $k=\lfloor R_* n\rfloor$ and $g\log Q=o(n)$ we have $b+(g-1)\log Q\le R_* n+o(n)$, and $(Q-1)d/n\to\tau$ since $d=o(n)$.

\subsection{A precision bound for general codes}\hypertarget{app:G.1}{}

\par\addvspace{.7\baselineskip}\noindent\hypertarget{thm:G.1}{}\textbf{Lemma~G.1.} Suppose a binary code of distance at least $d\ge2$ satisfies \eqref{eq:2.1a} at $Q=2^h$, $h\ge3$. Put $u=h-1$ for arbitrary factors, or $u=h$ if all generators have representatives diagonal in one product basis. Then for $r_d=\lfloor d/2\rfloor$,
\begin{equation*}
ug\le n\log\left\lceil n/r_d\right\rceil.
\tag{G.1}\label{eq:G.1}
\end{equation*}
In particular $n=\Omega_\delta(k+hg)$ for $d\ge\delta n$ at any fixed $\delta>0$.

\par\smallskip\noindent \emph{Proof.} For arbitrary factors, choose monomial representatives by \hyperlink{thm:A.3}{Lemma~A.3} and square them. If the generators already have diagonal representatives in a common product basis, use these directly. There are $2^{ug}$ distinct logical products even up to a scalar, as seen by comparing the zero input with a separate weight-one input for each group. Choose one representative for each product $a$. Up to a scalar, its phase on a physical string $y$ is $\exp(2\pi\mathrm i\,\theta_a\cdot y)$ with $\theta_a\in(\mathbb R/\mathbb Z)^n$.

For $a\ne a'$ we claim
\[
\sum_{j=1}^n\|(\theta_a-\theta_{a'})_j\|\ge r_d,
\]
where $\|\cdot\|$ denotes distance to the nearest integer. We give the interpolation argument of~\cite[Theorem 3]{r39}. After exchanging local basis labels as needed, the relative gate is, up to scalar, $\exp(2\pi\mathrm i H)$ with $H=\sum_j\|(\theta_a-\theta_{a'})_j\|\,|1\rangle\langle1|_j$. Two logical eigenstates with distinct eigenvalues have spectral measures for $H$ on distinct translates of $\mathbb Z$. Their moments agree through degree $d-1$ since each power of $H$ of that degree is a sum of operators on fewer than $d$ sites. The union of their supports therefore has at least $d+1$ points, since otherwise a polynomial of degree below $d$ could separate the two supports by interpolation. Order the points as $\lambda_0<\cdots<\lambda_m$, with $m\ge d$. Among any three successive points two lie in one translate, giving $\lambda_{j+2}-\lambda_j\ge1$. Thus $\lambda_{2r_d}-\lambda_0\ge r_d$. The full spectral span of $H$ is the sum of the local angular distances, which proves the separation.

Divide each coordinate of $[0,1)^n$ into $m_{\rm grid}=\lceil n/r_d\rceil$ equal half-open intervals. Two representatives in one cell would have total angular distance strictly less than $n/m_{\rm grid}\le r_d$. Thus $2^{ug}\le m_{\rm grid}^n$, proving \eqref{eq:G.1}. Since $r_d\ge d/3$, the number of intervals is at most $\lceil3/\delta\rceil$ at relative distance $\delta$. Now use $u\ge h-1$ and $n\ge k$.\nobreak\hfill$\square$

\subsection{Sharing physical sites between data and phase labels}\hypertarget{app:G.2}{}

We assign the group labels directly to strings in the block storing the remaining input data. A union bound over all labels would count their number twice. Instead we construct exact distributions for most labels, then use an auxiliary block to shift every required label into the usable set while preserving the distance.

For any integer $Q\ge2$ use the fiber index $j(x)$ of \hyperlink{app:E}{Appendix~E}, of length $b=\lceil\log\max_t|q^{-1}(t)|\rceil$, and write $B_s=\sum_{j=0}^{d-1}\binom sj$ as in \hyperlink{app:F.2}{Appendix~F.2}. \hyperref[tabIV]{Table~\ref*{tabIV}} defines the number $u$ of residues read separately and the total label cost $\ell$ in bits.

\begin{table*}[t]
\caption{\label{tabIV}Phase labels for the two constructions. The $b$ index bits distinguish inputs with identical residues.}
\centering\small
\setlength{\tabcolsep}{7pt}
\renewcommand{\arraystretch}{1.12}
\begin{tabular}{@{}lcc@{}}
\toprule
Physical requirement & \shortstack{Number $u$ of group weights\\read separately} & Label cost $\ell$ \\
\midrule
Powers of $U_Q$ & $g$ & $b+g\log Q$ \\
Powers of $U_Q$ with uniform joint layer & $g-1$ & $b+(g-1)\log Q$ \\
\bottomrule
\end{tabular}
\end{table*}

In the second case the joint phase determines the last group weight once the others are known.

\par\addvspace{.7\baselineskip}\noindent\hypertarget{thm:G.2}{}\textbf{Theorem~G.2 (simultaneous control and distance).} Let $n\to\infty$, with $k\ge1$, $2\le d\le n$, $Q\ge2$, and the partition allowed to vary with $n$. Each condition below guarantees a general binary code satisfying \eqref{eq:2.1a} for all sufficiently large $n$.

\par\smallskip\noindent \textbf{(i)} For powers of $U_Q$, distance at least $d$ on $n$ sites is achievable if $d/n\to\delta<1/3$ and
\begin{equation*}
\limsup_{n\to\infty}\frac{b+g\log Q}{n}+3H_2(\delta)+9\delta<1.
\tag{G.2}\label{eq:G.2}
\end{equation*}

\par\smallskip\noindent \textbf{(ii)} Suppose $d=o(n)$ and $(Q-1)d/n\to\tau\in[0,1)$. A uniform joint layer and every group request by powers of $U_Q$ are achievable at distance at least $d$ if
\begin{equation*}
\limsup_{n\to\infty}\frac{b+(g-1)\log Q}{n}
 < H_2\!\left(\frac{1-\tau}{2}\right).
\tag{G.3}\label{eq:G.3}
\end{equation*}

For example, $b+g\log Q\le0.66n$ permits $d=\lceil n/100\rceil$ in \eqref{eq:G.2}, since $0.66+3H_2(0.01)+0.09<1$.

We prove a finite version. Put
\[
m=\left\lceil 3d+16\log(n+1)+40\right\rceil,\qquad N=n-m-1.
\]
Use $N$ main bits, $m$ auxiliary bits, and one fixed bit. Assume $N\ge d$. For the first requirement let the only domain be the cube $\{0,1\}^N$. For the second assume $N\ge(Q-1)d$, set $a=\lfloor(N-(Q-1)d)/2\rfloor$, and take the domains to be all shells $\Omega_w\subseteq\{0,1\}^N$ with $a\le w\le a+(Q-1)d$. Write $S$ for the number of domains and $L$ for their minimum size. A sufficient condition in either case is
\begin{equation*}
L\ge 2^{17} m S\, 2^\ell B_m^2 B_N^3.
\tag{G.4}\label{eq:G.4}
\end{equation*}
Here $L=2^N$ for the cube and $L=\binom Na$ for the shells. Since $m/n\to3\delta$, $B_m\le2^m$, $B_N\le B_n$ and $\log B_n\le nH_2(d/n)$ when $d/n<1/2$, \eqref{eq:G.2} implies \eqref{eq:G.4}. The term $9\delta$ accounts for $m$ sites removed from the main block and the bound $2\log B_m\le2m$. For the shells, \eqref{eq:G.3} also implies \eqref{eq:G.4} since $m=o(n)$, $\log B_n=o(n)$, and $\log L/n\to H_2((1-\tau)/2)$ by the bounds $2^{NH_2(a/N)}/(N+1)\le\binom Na\le2^{NH_2(a/N)}$, obtained by evaluating the binomial law with parameter $a/N$ at its mode.

\subsection{Exact averages for most labels}\hypertarget{app:G.3}{}

Let
\[
\begin{gathered}
 r=\lceil\log(2mB_m)\rceil,\qquad
 G=R^u\times\mathbb F_2^b\times\mathbb F_2^r,\\
 t(x)=(q_1(x),\ldots,q_u(x),j(x),0).
 \end{gathered}
\]
The last $r$ entries will protect changes on auxiliary sites. We seek an affine map $F$ from main strings to $G$, given by a constant and a sum of columns selected by the bits. We also impose $s=\lceil\log B_N\rceil+2$ binary affine equations $P(z)=0$ on every main string, to keep distinct main strings at distance at least $d$.

A label $v\in G$ is \textbf{usable} if, in each domain $\Omega$, there is a probability distribution on
\[
\{z\in\Omega: F(z)=v,\ P(z)=0\}
\]
which reproduces the uniform average over $\Omega$ of every real multilinear polynomial of degree below $d$. Choose all columns and constants of $F,P$ independently and uniformly. For any distinct main strings the pair of joint outputs is uniform on $(G\times\mathbb F_2^s)^2$. The difference has a coefficient $\pm1$ on some column, giving a uniform difference for every modulus, and the independent constant makes either output uniform conditional on the difference.

Fix $v,\Omega$. Apply the criterion of \hyperlink{app:F.2}{Appendix~F.2} in dimension $r_\Omega\le B_N$ with initial weight $J/|\Omega|$ on the indicated set, where $J=|G|2^s$. Each inclusion indicator has mean $1/J$ and distinct indicators are pairwise independent. Thus $\mathbb E A=I_{r_\Omega}$ and
\[
\mathbb E\big[\|E\|_{\rm F}^2+r_\Omega\|Ee_1\|^2\big]
 =\frac{2(J-1)r_\Omega^2}{|\Omega|}.
\]
The cross terms vanish, and $\|\phi\phi^\top\|_{\rm F}^2=r_\Omega^2$, $\|\phi\phi^\top e_1\|^2=r_\Omega$. If the quantity inside the expectation is at most $1/16$, the criterion holds because $\|E\|_{\rm op}\le\|E\|_{\rm F}$.

By Markov's inequality and a union bound over the $S$ domains, the expected fraction of unusable labels is at most $32 S J B_N^2/L$. Also, the probability that the linear part of $P$ kills any nonzero binary word of weight below $d$ is less than $B_N2^{-s}\le1/4$. A second application of Markov's inequality and a union bound therefore let us fix $F,P$ with no such word and with fraction $\eta$ of unusable labels at most twice the expectation bound. By $2^s\le8B_N$, $|G|\le4mB_m2^\ell$ and \eqref{eq:G.4},
\begin{equation*}
\eta\le 64 S J B_N^2/L\le\frac1{64B_m}.
\tag{G.5}\label{eq:G.5}
\end{equation*}

\subsection{Reaching every requested label}\hypertarget{app:G.4}{}

We choose columns $c_1,\ldots,c_m\in G$ and write $C(y)=\sum_j y_jc_j$ for auxiliary strings $y$. We need the last $r$ binary entries of $C$ to have no nonzero kernel word of weight below $d$. At step $i$, forbid any column whose last $r$ entries are the sum of at most $d-2$ of the previous columns' last $r$ entries. The forbidden fraction is at most $B_m/2^r\le1/(2m)$. This rule suffices by considering the last column in a putative dependence.

Let $f_0$ be the indicator of the unusable labels and define recursively
\[
\begin{gathered}
 f_i(v)=\tfrac12\big(f_{i-1}(v)+f_{i-1}(v-c_i)\big),\\
 M_i=|G|^{-1}\sum_{v\in G}2^{2^i f_i(v)}.
 \end{gathered}
\]
For a uniform unrestricted column, $\mathbb E M_i=M_{i-1}^2$, conditional on the preceding choices. This follows by averaging the product of two copies of $2^{2^{i-1} f_{i-1}}$ at $v$ and $v-c_i$, which are independent uniform arguments when $v,c_i$ are uniform. As $M_i-1\ge0$, there is an allowed column with
\[
M_i\le 1+\frac{M_{i-1}^2-1}{1-1/(2m)}
 \le M_{i-1}^{\,2/(1-1/(2m))},
\]
by convexity. Starting with $M_0=1+\eta$, we get $\log M_m\le 2^{m+1}\log(1+\eta)$ since $(1-1/(2m))^m\ge1/2$. For every $v$ the fraction of auxiliary strings with $v-C(y)$ unusable is therefore
\begin{equation*}
f_m(v)\le 2^{-m}\log |G|+2\log(1+\eta)\le\frac1{4 B_m}.
\tag{G.6}\label{eq:G.6}
\end{equation*}
Equation \eqref{eq:G.4} gives $\log|G|\le n$. Since $d/m\le1/3$, we have $B_m\le2^{mH_2(1/3)}<2^{0.92m}$. The choice of $m$ then gives $2^{-m}nB_m\le n\,2^{-0.08m}\le1/8$. The second term in \eqref{eq:G.6} is at most $4\eta\le1/(16B_m)$ by \eqref{eq:G.5}.

For each $v$ retain the auxiliary strings with $v-C(y)$ usable. In \hyperlink{app:F.2}{Appendix~F.2} the polynomial space on this $m$-bit cube has dimension $B_m$. Start with weights $2^{-m}$ on the retained subset. Deleting a fraction $\varepsilon$ changes $A$ from the identity by at most $\varepsilon B_m$ in operator norm and its first column by at most $\varepsilon\sqrt{B_m}$ in Euclidean norm, since $\|\phi\|^2=B_m$ and $\phi^\top e_1=1$. Equation \eqref{eq:G.6} guarantees $\varepsilon B_m\le1/4$, so the retained strings admit exact weights through degree $d-1$.

\subsection{Encoding and distance}\hypertarget{app:G.5}{}

For input $x$, draw $y$ from the auxiliary distribution for $v=t(x)$. In the cube construction, draw $z$ from the main distribution for the usable label $t(x)-C(y)$. For a uniform layer, first draw a shell weight in residue $|x|-|y|-1\bmod Q$ with the probabilities of \eqref{eq:F.2} at length $N$, then use the distribution for that label on the selected shell. In both constructions the conditional moments of $z$ through degree $d-1$ are independent of the values of $x$ and $y$ by usability and \hyperlink{app:F.3}{Appendix~F.3}. Averaging over $y$ therefore gives input-independent joint moments through degree $d-1$.

Use square-root amplitudes on $|z,y,1\rangle$. The first $u$ coordinates of $F(z)+C(y)=t(x)$ give the group phases by physical powers, using the fixed bit for the constant in $F$. With shells, the total weight supplies $|x|\bmod Q$, so subtract the first $g-1$ readouts from the all-ones vector to obtain the last. Each occupied string thus determines $q(x)$ and $j(x)$, hence $x$.

Distinct $z$ differ on at least $d$ sites by $P$. For fixed $z$ the last $r$ entries of $C(y)$ are fixed since those of every $t(x)$ vanish. Hence distinct $y$ differ on at least $d$ sites by the column choice. The distance argument of \hyperlink{app:F.3}{Appendix~F.3} completes the proof.\nobreak\hfill$\square$

\subsection{Comparing lengths at positive relative distance}\hypertarget{app:G.6}{}

To finish \hyperlink{thm:2.3}{Theorem~2.3}(iii), take any $\eta>0$ and choose a constant $\alpha>0$ with $3\alpha/7<\eta$. Set
\[
n=\lceil(1+\alpha)(b+hg)\rceil,\qquad d=\lceil\delta n\rceil,
\]
where $\delta>0$ is small enough that $3H_2(\delta)+9\delta<\alpha/(1+\alpha)$ and $\delta<1/3$. Since $q$ has at most $2^{hg}$ possible values, $b+hg\ge k$. \hyperlink{thm:G.2}{Theorem~G.2} applies uniformly as $k\to\infty$, since any sequence of failures would contradict \eqref{eq:G.2}. By $b\le k-g$,
\[
\frac{n-1}{S}\le(1+\alpha)
 \frac{k+(h-1)g}{Dk+pg}
 \le(1+\alpha)\frac{h}{2^h-1}
 \le(1+\alpha)\frac37.
\]
The middle fraction is largest at $g=k$ since $(h-1)D\ge p$, and $h/(2^h-1)$ decreases for $h\ge3$. As $S\ge3k$, rounding leaves $n/S<3/7+\eta$ for all large $k$. For the order estimate, fix any one such $\alpha$ and $\delta$. The same construction gives length $O(k+hg)$ for every smaller fixed positive relative distance. \hyperlink{thm:G.1}{Lemma~G.1} gives the matching lower bound up to a distance-dependent constant even for arbitrary local factors. Since $S=\Theta(2^h k)$ uniformly in $h$ and $\mathcal P$, this proves both estimates in \hyperlink{thm:2.3}{Theorem~2.3}(iii).\nobreak\hfill$\square$

\section{The space cost of repeated addressable gates}\hypertarget{app:H}{}

\hyperlink{thm:2.5}{Theorem~2.5} compares the space needed for repeated gates when the gauge register can evolve. A traceless gauge action makes the trace test in \hyperlink{thm:A.2}{Lemma~A.2} inconclusive, so the stabilizer lower bound in \hyperlink{app:H.1}{Appendix~H.1} counts both the permutations of coset lines and the phases that accompany them. Appendices~\hyperlink{app:H.2}{H.2}--\hyperlink{app:H.5}{H.5} give the construction, its distance and the recovery circuit. Each protected qubit occupies the low bit of a clock of order $2^h$, with the higher bits retained as gauge qubits. \hyperlink{app:E.6}{Appendix~E.6} uses those bits for data and invokes the ideal recovery of \hyperlink{app:H.4}{Appendix~H.4}.

\subsection{Counting protected rotations}\hypertarget{app:H.1}{}

Write $\mathcal R=R^k$, recall that $p=Q/2$, and denote the gauge register by $G$. We count actions on the full checked space up to global phase.

\par\smallskip\noindent \textbf{Monomial representatives.} Remove Bell factors and use \hyperlink{thm:A.2}{Lemma~A.2} to choose a local Clifford frame in which a group $M$ of monomial products realizes every request. Sites untouched by the stabilizer carry identity factors and still count toward the length. The homomorphism $\pi:M\to\mathcal R$ records the protected action.

As in \hyperlink{app:B.1}{Appendix~B.1}, translate the occupied strings to $H=X(\mathcal N)$ and put $W=X(\mathcal S)$, $m=\dim W$, $E=H/W$. The full space has one code line per coset, so $\dim E=k+r$. The bit flips of each element of $M$ add a fixed vector of $H$ to every occupied string, inducing a translation on $E$. Let $f:M\to E$ record this translation, $M_0=\ker f$ and $R_0=\pi(M_0)$. For an element of $M_0$ the flip lies in $W$, so multiplication by a stabilizer gives a diagonal representative. Since every translation squares to the identity, $2\mathcal R\subseteq R_0$ and for some $\ell$
\[
\mathcal R/R_0\simeq\mathbb F_2^\ell,\qquad
 R_0\simeq(\mathbb Z/Q)^{k-\ell}\oplus (\mathbb Z/(Q/2))^\ell.
\]
To see the second isomorphism, choose binary coordinates adapted to the image of $R_0$ modulo two. The change of basis lifts to an invertible matrix modulo $Q$ since its determinant is odd.

\par\smallskip\noindent \textbf{The dimension needed for translations.} We show that $|f(M)|$ divides $2^r$ by finding a union of translation orbits containing exactly $2^r$ coset lines.

For this step take the group $\widetilde M$ of all unitary lifts of the projective logical image of $M$. The maps $\pi$ and $f$ descend to this image since a scalar has zero protected request and fixes every coset line. Write $u\in\widetilde M$ as $P(\pi(u))\otimes B(u)$. The gauge factors $B(u)$ form an ordinary representation because $P$ does. The subgroup $A_0=\ker f$ in $\widetilde M$ acts diagonally on the coset lines and is therefore abelian. It contains every square.

For $t\in\mathcal R$ define $\chi_t(a)=\omega^{t\cdot\pi(a)}$ on $A_0$. Conjugation acts on characters by $(u\cdot\lambda)(a)=\lambda(u^{-1}au)$ and fixes each $\chi_t$. Consider the joint orbits of conjugation and multiplication by the $\chi_t$ in the entire character group. For each orbit meeting the spectrum of $B|_{A_0}$ choose one representative $\lambda$. Give $(u\cdot\lambda)\chi_t$ the label $t\bmod 2$.

To see that the label is well defined, it suffices to consider $u\cdot\lambda=\lambda\chi_s$. Conjugating twice fixes $\lambda$ since $u^2\in A_0$, so $\chi_s^2=1$. Evaluating on $\pi(A_0)=R_0\supseteq2\mathcal R$ gives $4s=0\bmod Q$. As $h\ge3$, every entry of $s$ is even. Thus conjugation preserves the label.

For each joint eigenvector of $B|_{A_0}$ with character $\mu$, the protected inputs $x\in\{0,1\}^k$ give characters $\mu\chi_x$ whose labels run through all binary vectors once. Summing over a gauge eigenbasis, the full eigenspaces of label zero have total dimension $2^r$. Their sum is invariant under $\widetilde M$ and is spanned by a subset of the coset lines because $A_0$ is diagonal there. Each translation orbit has size $|f(M)|$, proving the divisibility. Finally $M/M_0\simeq f(M)$ maps onto $\mathcal R/R_0$, so $r\ge\ell$.

\par\smallskip\noindent \textbf{Removing phases that act only on the gauge.} Return to projective actions. Let $\Delta$ be the logical group of all diagonal products preserving the checked space. On the coordinates $J$ where $W$ vanishes, every single-site diagonal is constant on cosets. By protected detection it acts only on $G$. Let $K\le\Delta$ be the group generated by these actions and put $\bar\Delta=\Delta/K$.

Delete the coordinates $J$ from $H,W$ to obtain $H',W'$, and let $A$ be the diagonal phase group of the new pair. Pullback along $E\to E'=H'/W'$ followed by passage to the quotient maps $A$ onto $\bar\Delta$. In fact, deleting the factors on $J$ changes the action only by $K$, and the remaining product is constant on each original coset exactly when it is constant on each projected coset.

The deletion preserves $\dim W=m$ and reduces $\dim H$ by at most $|J|$. Merging repeated columns of a generator of $H'$ preserves the pair up to isomorphism and leaves $W'$ with full support. Writing $d'=\dim E'$ and $a_j$ for the cyclic counts of $A$, we obtain from \hyperlink{thm:B.1}{Theorem~B.1}
\[
|J|+a_1\ge |J|+d'\ge k+r.
\]
The image $D$ of $M_0$ in $\bar\Delta$ still maps onto $R_0$ because $K$ acts trivially on the protected register. Thus $R_0$ is a subquotient of $A$. The monotonicity following \eqref{eq:B.1} gives $a_{h-1}\ge k$ and $a_h\ge k-\ell$. In particular $A$ has a cyclic factor of order at least $2^{h-1}$. Since $2^m\Gamma\subseteq L$ for the lattices of the reduced binary pair (\hyperlink{app:B.2}{Appendix~B.2}), the exponent of $A$ divides $2^m$. Thus $m\ge h-1$.

Write $\rho=\sum_{j=0}^{p-1}\rho_j\ge m$ for the remainder in \eqref{eq:B.1} at height $h$. Since the $a_j$ are nonincreasing and $\sum_\ell(h_\ell-h)_+=\sum_{j>h}a_j$, we have
\begin{equation*}
 n\ge |J|+a_1+(p-2)a_{h-1}+p\sum_{j\ge h}a_j+\rho.
\tag{H.1}\label{eq:H.1}
\end{equation*}

\par\smallskip\noindent \textbf{Phases accompanying translations.} Choose $U_s\in M$ lifting one request in each class $s\in\mathcal R/R_0$. We distinguish the $2^\ell$ classes by the diagonal parts of these representatives even after raising those parts to the power $\sigma=Q/4$.

Let $\mathcal P_{\rm L}$ denote the projective logical image of the Pauli centralizer $\mathcal N$. Conjugation by Paulis changes signs of local angles and hence normalizes both $\Delta$ and $K$. The flip of $U_s$ belongs to $H=X(\mathcal N)$, so some $P_s\in\mathcal N$ has the same flip and $U_sP_s^{-1}$ is diagonal. In $(\Delta\mathcal P_{\rm L})/K$ write $\bar U_s=F_s\bar P_s$ with $F_s\in\bar\Delta$.

Let $L\subseteq A[2]$ consist of the linear signs $(-1)^{\lambda(x)}$ for $\lambda\in(E')^*$, where $A[2]$ is the subgroup killed by two. Since each form extends to the ambient coordinates, all $2^{d'}$ signs belong to $A$. Their images in $\bar\Delta$ are fixed by $\mathcal P_{\rm L}$ because translation on $E$ changes a pulled-back sign only by a scalar.

Use additive notation within the abelian phase groups. Put $T=\sigma A$, let $B\le T$ be the preimage of $\sigma D$ under $T\to\sigma\bar\Delta$, and lift $F_s$ to $F'_s\in A$. We claim that the $\sigma F'_s$ are distinct modulo $B+(T\cap L)$.

Suppose $\sigma F'_s$ and $\sigma F'_u$ have the same image in this quotient for $s\ne u$. In multiplicative notation this means that, for some $D_0\in D$, the element $Z=F_s F_u^{-1}D_0^{-1}$ has $Z^\sigma$ equal to the image of a linear sign. In the full quotient we have
\[
\begin{gathered}
 \bar U_u^{-1}D_0^{-1}\bar U_s=\bar P_u^{-1} Z\bar P_s=Z'P,\\
 Z'=\bar P_u^{-1}Z\bar P_u,\quad P=\bar P_u^{-1}\bar P_s.
 \end{gathered}
\]
Since $P^2=1$ projectively, $(Z'P)^2=Z'(PZ'P^{-1})$ is a product of commuting diagonal actions. Using $2\sigma=p$ gives
\[
(Z'P)^p=(Z')^\sigma P(Z')^\sigma P^{-1}=1.
\]
The last equality follows because $(Z')^\sigma=Z^\sigma$ is a Pauli-invariant sign. Choose a lift $U_{\rm fix}\in M_0$ of $D_0$. The projective logical action of $(U_u^{-1}U_{\rm fix}^{-1}U_s)^p$ lies in $K$, so its protected request vanishes. Yet $\pi(U_u^{-1}U_{\rm fix}^{-1}U_s)$ represents the nonzero class $s-u$ and lies outside $R_0\supseteq2\mathcal R$. It therefore has at least one odd entry and hence order $Q=2p$, a contradiction.

We obtain two bounds from these distinct classes. First, $B$ maps onto $\sigma D$ and hence onto $\sigma R_0$, of order $4^{k-\ell}2^\ell$. Thus
\[
\sum_{j\ge h-1}a_j=\log_2|T|\ge\ell+\log_2|\sigma R_0|=2k.
\]
Second, put $s_+=\sum_{j\ge h}a_j=\log_2|2T|$. Doubling $T$ and its subgroup $B+(T\cap L)$ gives
\[
\begin{aligned}
 \ell&\le\log_2|T/(B+(T\cap L))|\\
 &\le \log_2|T[2]/(T\cap L)|+\log_2|2T|-\log_2|2B|\\
 &\le a_1-d'+s_+-(k-\ell).
 \end{aligned}
\]
The subgroup doubles onto $2B$ with kernel containing $T\cap L$, and $T[2]/(T\cap L)$ embeds in $A[2]/L$. Also $2B$ maps onto $pR_0$ of order $2^{k-\ell}$. Thus $a_1-d'+s_+\ge k$.

Combining $|J|+d'\ge k+r$, $r\ge\ell$ and $s_+\ge k-\ell$ with the last inequality gives $|J|+a_1+2s_+\ge3k$. Since $a_{h-1}+s_+=\log_2|T|$, \eqref{eq:H.1} yields
\[
 n\ge (Q-1)k+(p-2)(\log_2|T|-2k)+\rho.
\]
If $A$ has exponent at least $Q$, choose an element of order $Q$. Normalized at the zero coset, its angle row in units of $1/Q$ turn is integral on $\Gamma$, vanishes modulo $Q$ on the difference lattice and takes an odd value on some word. Thus \hyperlink{thm:C.1}{Theorem~C.1} gives $\rho\ge p$.

\par\smallskip\noindent \textbf{When the exponent is $p$.} In the remaining case $a_h=0$, so $\ell=k$, $R_0=2\mathcal R$ and $T$ consists of signs. Since $\rho\ge m\ge h-1\ge2$, it suffices to exclude $\dim T=2k$. Suppose equality holds. Then $|T/B|\ge2^k$ and the surjections
\[
 B\longrightarrow\sigma D\longrightarrow p\mathcal R
\]
force both maps to be isomorphisms, since $|p\mathcal R|=2^k$. In particular $T\to\sigma\bar\Delta$ is injective, as its kernel lies in $B$.

Pull the sign exponents in $T$ back to binary functions on $E$ vanishing at zero. For $y\in E$ put
\[
 (\partial_y w)(x)=w(x+y)+w(x)+w(y).
\]
By \hyperlink{app:B.1}{Appendix~B.1}, $1+\partial_y$ acts on $T$ by translation and corresponds to Pauli conjugation modulo $K$. The differences commute and square to zero.

Index the chosen $U_s$ by their request parities $s\in\mathbb F_2^k$, taking $U_0=1$ with trivial Pauli and phase lifts. Put $y_s=f(U_s)$, $w_s=\sigma F'_s$ and $\delta_s=\partial_{y_s}$. Conjugation by $U_s$ acts on diagonals through its Pauli part and preserves $\sigma D$ and its protected request. Hence $\delta_s B=0$. We also have
\[
 c_s=\delta_s w_s\in B,\qquad c_s\mapsto ps,\qquad
 \delta_s w_t=\delta_t w_s.
\]
Indeed, the projective Pauli factors square to one and commute. Thus the $\sigma$th powers of $U_s^2$ and $U_sU_t(U_tU_s)^{-1}$ have images represented by $\delta_s w_s$ and $\delta_s w_t+\delta_t w_s$, respectively. Both lie in $\sigma D$, with protected requests $p\pi(U_s)=ps$ and zero. The two injectivity statements give the identities.

The $c_s$ exhaust $B$, and $c_s(y_t)=(\delta_t w_s)(y_s)=(\delta_s w_t)(y_s)=0$. For any $v\in E$, write $z=\partial_v w_s=w_t+c$ with $c\in B$, since the $w_t$ exhaust $T/B$. Then
\[
 c_t=\delta_t z=\partial_v\delta_t w_s
 =\partial_v\delta_s w_t=\partial_v\delta_s z=0.
\]
Thus $t=0$ and $\partial_v w_s\in B$. It follows that $c_s(v)=(\partial_v w_s)(y_s)=0$ for every $v$, contradicting $c_s\mapsto ps$ for nonzero $s$. Hence $\log_2|T|\ge2k+1$ in this case, giving $n\ge(Q-1)k+p$ as claimed in \hyperlink{thm:2.5}{Theorem~2.5}.

\subsection{Sparse checks for logical clocks}\hypertarget{app:H.2}{}

To approach $h$ physical qubits per protected qubit, we need a code of rate close to one when measured in clocks. Following Meiburg's use of gauge digits~\cite[Theorem 5 and Sec. 6]{r21}, we lift the binary checks of a quantum Tanner code to $R=\mathbb Z/2^h$ and identify $k$ independent logical coordinates of full order $Q$. A linear functional of these coordinates can be read out as a product of physical phases. The same construction with $k$ replaced by $t$ supplies the clocks in \hyperlink{app:E.6}{Appendix~E.6}.

\par\smallskip\noindent \textbf{Choice of rate and degree.} Fix $0<\xi<\eta$ for the recovery workspace, allowing $\xi N$ ancillary qubits for $N$ physical clocks. Take $\rho=1/b_*$ for a large odd integer $b_*$ so that $(h+\xi)(1-2\rho)^{-2}<h+\eta$. By the Chinese remainder theorem and Dirichlet's theorem we may choose an arbitrarily large prime $\ell\equiv1\bmod 4$ with $\ell\equiv-1\bmod b_*$. The degree $\Delta=\ell+1$ is then divisible by $b_*$.

Use the four-partite construction of~\cite[Secs. 2.1 and 2.3]{r48}. Choose binary constituent codes $C_A,C_B$ of length $\Delta$ and rates $\rho,1-\rho$. We require relative distance at least $\delta>0$ for both codes and both duals, and product expansion $\kappa>0$ for the pair and the dual pair. For $C_A,C_B$ this means that any matrix $x$ in the sum of the column and row codes can be written as a sum of at most $|x|/(\kappa\Delta)$ nonzero lines, with columns in $C_A$ and rows in $C_B$.

The constants $\delta,\kappa$ can be fixed before choosing $\Delta$ sufficiently large. Independent random codes have both expansion properties with probability tending to one by Ref.~\cite[Theorem 2.2]{r48} and the proof of Corollary 1 in Ref.~\cite{r63}. A union bound gives the distance conditions for $0<\delta<1/2$ with $H_2(\delta)<\rho$. Fix one such pair for the whole family.

\par\smallskip\noindent \textbf{Geometry and block lengths.} For each prime $q\equiv1\bmod 4\ell$, take $G=\operatorname{PSL}_2(\mathbb F_q)$ and use the same symmetric generating set on the left and right, denoted by $A,B$. The Ramanujan graphs of Lubotzky, Phillips and Sarnak~\cite[Theorem 4.1]{r64} have degree $\Delta$ and adjacency norm at most $2\sqrt{\Delta-1}$ on the complement of the constants for this progression~\cite[Theorem 2.17]{r65}. In particular $\ell$ is a square modulo $q$ by quadratic reciprocity.

Each vertex class $V_{ij}$ is a copy of $G$. A face $(g,a,b')\in G\times A\times B$ has corners
\[
(g,00),\quad (ag,01),\quad (gb',10),\quad (agb',11).
\]
The same pair $(a,b')$ labels the face at all four corners. With the vertex and the pair fixed, the corner formulas determine $g$ uniquely, so each vertex sees all $\Delta^2$ labels exactly once. The number of faces is $N=\Delta^2|G|=\Delta^2(q^3-q)/2$. By the prime number theorem in the fixed progression $1\bmod 4\ell$, successive lengths have ratio tending to one. Choosing the least such $N$ with $(1-2\rho)^2N\ge k$ gives $(h+\xi)N\le(h+\eta)k$ for all sufficiently large $k$.

\par\smallskip\noindent \textbf{Lifting the checks.} Place one clock $y\in R$ on each face and store its binary digits in $h$ qubits, for a block of $n=hN$ qubits. Write each constituent generator in systematic form $[I\ P]$. Lift $P$ entrywise to zeros and ones, take $[I\ P]$ and $[-P^\top\ I]$ as generators over $R$ for the code and its dual, then restore the original coordinate order. This choice makes the two bases orthogonal modulo every power of two up to $Q$.

At each vertex of $V_0=V_{00}\cup V_{11}$ use the tensor products of the two constituent basis rows as rows of $H_X$, extending by zero outside the incident faces. On $V_1=V_{01}\cup V_{10}$ use the dual tensor basis for $H_Z$. Vertices of opposite types share faces only along a common side. Fixing $a$ on that side gives a full inner product on $B$ between a constituent row and a dual row, and fixing $b'$ gives the corresponding inner product on $A$. Thus $H_ZH_X^\top=0$ over $R$. Retaining every row, including global dependencies, gives
\[
m_X=m_Z=2\rho(1-\rho)N.
\]

Write $X_Q|y\rangle=|y+1\rangle$ and $Z_Q|y\rangle=\omega^y|y\rangle$, where $Q=2^h$. For each row $u$ use the projector $Q^{-1}\sum_{t\in R}(X_Q^u)^t$ or $Q^{-1}\sum_{t\in R}(Z_Q^u)^t$, with vector exponents denoting tensor products. The projectors commute on the full binary Hilbert space since $Z_Q X_Q=\omega X_Q Z_Q$ and $H_ZH_X^\top=0$. Each touches at most $h\Delta^2$ qubits. Each qubit participates in at most $4\rho(1-\rho)\Delta^2$ projectors, since each face has four corners. Binary carries make the clock shifts generally non-Pauli. With $K=\ker H_Z$ and $L=\operatorname{im} H_X^\top$, an orthonormal basis of the common range is
\[
|[y]\rangle=|L|^{-1/2}\sum_{u\in L}|y+u\rangle,\qquad [y]\in K/L.
\]
The $Z_Q$ checks restrict support to $K$, and the $X_Q$ checks make amplitudes constant on each coset.

\par\smallskip\noindent \textbf{Logical clocks.} A large quotient $K/L$ alone would allow many coordinates of order smaller than $Q$. To exhibit free coordinates, use Smith reduction of $H_Z$ over $R$ to choose an ambient basis in which at least $N-m_Z$ trailing columns vanish. Project $H_X^\top$ in this basis onto these trailing positions. A second Smith reduction, acting only within these positions and on the shift generators, leaves at least $N-m_Z-m_X=(1-2\rho)^2N$ trailing coordinates on which every shift vanishes. Their unit vectors still lie in $K$. Both reductions serve to label the logical states while the measured checks stay sparse.

Choose $k$ such coordinates. Write $\Lambda:R^N\to R^k$ for their projection in the new basis and $\iota:R^k\to R^N$ for their inclusion in the original basis. Then
\[
\begin{gathered}
  H_Z\iota=0,\qquad \Lambda\iota=I_k,\qquad \Lambda H_X^\top=0,\\
 K/L \simeq R^k\oplus (K\cap\ker\Lambda)/L.
 \end{gathered}
\]
The isomorphism sends $[y]$ to $(\Lambda y,[y-\iota\Lambda y])$. The remaining quotient may contain cyclic factors of order less than $Q$. Since its order is a power of two, it takes $r-(h-1)k$ qubits to label it, where $r=\log_2|K/L|-k$. In the selected clocks write $z_i=x_i+\sum_{j=1}^{h-1}2^j b_{ij}$. The low bits $x_i$ are protected and all other labels are gauge.

For $a=\Lambda^\top c$, apply $P_h^{2^j a_f}$ on digit $j=0,\ldots,h-1$ of face $f$. This implements the physical Weyl $Z_Q^a$. Each term of $|[y]\rangle$ has the same phase $\omega^{c^\top\Lambda y}$ because $\Lambda L=0$. The phase factors as
\[
\prod_{i=1}^k\omega^{c_i x_i}\prod_{i=1}^k\prod_{j=1}^{h-1}\omega^{2^jc_i b_{ij}}
\]
on each computational basis state of the gauge register. By linearity, \eqref{eq:2.6} holds on the full space, with the remaining quotient untouched. The joint request corresponds to $c=\mathbf1_k$.

\par\smallskip\noindent \textbf{Encoding.} All labels and coset representatives can be computed in polynomial time. Present $K\cap\ker\Lambda$ in cyclic coordinates by Smith reduction of the stacked equations defining it. A diagonal entry $2^a$ (zero when $a=h$) gives a coordinate $2^{h-a}t$ with index $t\bmod 2^a$. In these indices impose the columns generating $L$ and the coordinate periods as relations. Smith reduction of this presentation over $R$ gives labels and a representative for each coset. A separate Smith reduction of $H_X^\top$ gives unique cyclic indices for the elements of $L$. Each period is a power of two.

Prepare a uniform shift index with Hadamards, add the indexed shift to the chosen representative plus $\iota z$, then uncompute the label and shift index from the resulting word. The inverse computation reads $\Lambda y$, identifies the remaining coset, and subtracts its representative and $\iota\Lambda y$ to recover the shift. This gives a polynomial-size ideal encoder for the full space.

\subsection{Lifting short cycles and bounding the distance}\hypertarget{app:H.3}{}

A binary decoder can remove a small error up to a sum of checks. When we lift that sum to $R$, cancellations modulo two may leave nonzero higher digits on many faces. The next lemma controls this extra support by decomposing each short binary cycle into local checks before lifting.

We adapt the argument using heavy lines and exceptional vertices in~\cite[Sec. IV B]{r47} and~\cite[Lemmas 10--11]{r66} to the four-partite graph with product expansion. Related forms of local weight reduction and check soundness appear in~\cite[Claims 8.3--8.4]{r67} and~\cite[Proposition 18]{r68}.

\par\addvspace{.7\baselineskip}\noindent\hypertarget{thm:H.1}{}\textbf{Lemma~H.1.} For sufficiently large $\Delta$, set $a=\delta/(2\Delta^2)$ and $W=\Delta^2$. Any binary vector $x$ of weight at most $aN$ in the kernel of $H_Z\bmod 2$ is a sum of at most $|x|$ local tensor words on $V_0$. It lifts to an element of $\operatorname{im}H_X^\top$ over $R$ of weight at most $W|x|$. The same holds with $X,Z$ and the vertex classes exchanged.

\par\smallskip\noindent \emph{Proof.} Write $M=|G|$ and reduce the checks modulo two. We show that whenever $0<|x|\le aN$ and $H_Zx=0$, adding a single tensor word at some vertex in $V_0$ strictly decreases $|x|$. We locate such a vertex by comparing two estimates for the local views $x_v$, the restrictions of $x$ to the faces incident on $v$.

\par\smallskip\noindent \textbf{Mixing estimates.} For $U\subseteq V_0$ and $U'\subseteq V_1$, the number of side edges between them satisfies
\[
L(U,U')\le \Delta|U||U'|/M +4\sqrt{\Delta|U||U'|}.
\]
This follows by summing the mixing bound over the four pairs of parts and applying Cauchy--Schwarz. Within either parity class the bipartite multigraph joining opposite corners has degree $\Delta^2$. Its adjacency block is a product of the two side matrices up to transposes, so its norm off the constants is at most $4\Delta$. Splitting $S$ between its two parts and applying mixing again bounds the number of faces whose two corners of that parity belong to $S$ by
\[
\Delta^2 |S|^2/(4M)+2\Delta |S|\le3\Delta |S|\quad (|S|\le M/\Delta).
\]

\par\smallskip\noindent \textbf{Locating the weight.} Let $S=\{w\in V_1:x_w\ne0\}$. The local kernel of $H_Z$ is the sum of the constituent column and row codes, by inclusion and rank. Every nonzero view in this kernel has weight at least $\delta\Delta$. Otherwise it is supported on fewer than $\delta\Delta$ rows and fewer than $\delta\Delta$ columns, where the respective parity-check matrices are injective. Their tensor product would then be injective on the entire supporting rectangle.

Each occupied face has two corners in $S$. Thus $|S|\le 2|x|/(\delta\Delta)\le M/\Delta$, and the diagonal estimate gives
\[
\delta\Delta |S|/2\le |x|\le3\Delta |S|.
\]
Put $K=256/\delta^2$ and fix $\zeta>0$ such that $\zeta/\kappa<\delta/2$ and
\[
(1+\kappa^{-1})\, 2\zeta K/\kappa<\delta/8.
\]
The exceptional set $E=\{w\in S:|x_w|\ge\zeta\Delta^2\}$ satisfies $\zeta\Delta^2|E|\le2|x|\le6\Delta|S|$. Put $J_\zeta=6/\zeta$, so $|E|\le J_\zeta|S|/\Delta$. At most $3\Delta |E|\le3J_\zeta|S|$ faces have both diagonal endpoints in $E$, less than $|x|/2$ for $\Delta>12J_\zeta/\delta$.

At a nonexceptional $w\in V_1$, decompose $x_w$ into at most $\zeta\Delta/\kappa$ nonzero code lines by product expansion. Each row or column of $x_w$ differs from its corresponding code line in at most $\zeta\Delta/\kappa$ entries, due to the lines crossing it. Every occupied entry therefore lies on a \emph{heavy} line, one of actual weight at least $\delta\Delta/2$.

Let $T\subseteq V_0$ be the opposite endpoints of the side edges corresponding to heavy lines from nonexceptional vertices. Every occupied face with a nonexceptional corner in $V_1$ meets $T$, so $\sum_{v\in T}|x_v|>|x|/2$.

At each $v\in T$, the occupied faces on a heavy line give at least $\delta\Delta/2$ distinct neighbors in $S$ along perpendicular edges. Thus $\delta\Delta|T|/2\le L(T,S)$. Since $|S|\le M/\Delta$ and $\Delta\ge4/\delta$, the first term of the side mixing bound is at most $\delta\Delta|T|/4$. It follows that $\delta\Delta|T|/4\le4\sqrt{\Delta|T||S|}$, hence $|T|\le K|S|/\Delta$. Applying the same bound to $T,E$ gives
\[
L(T,E)\le (KJ_\zeta/\Delta^2+4\sqrt{KJ_\zeta/\Delta})|S|.
\]

\par\smallskip\noindent \textbf{Approximating the views by tensor words.} At each $v\in T$, approximate every column and row of $x_v$ by the corresponding code line from the neighboring view, taking zero for exceptional neighbors. Write $P,U$ for the resulting column and row approximations. The labels agree across each side, so
\[
b_v=|x_v+P|+|x_v+U|\le 2\zeta\Delta^2/\kappa+\Delta\deg_E(v),
\]
where $\deg_E(v)$ counts neighbors in $E$. As $|P+U|\le b_v$, product expansion gives $P+U=P_1+U_1$ using at most $b_v/(\kappa\Delta)$ nonzero code lines. Then $P+P_1=U+U_1$ is a tensor word at distance at most $b_v+|P_1|\le(1+\kappa^{-1})b_v$ from $x_v$. Summing over $T$ bounds the total distance by
\[
\begin{gathered}
 (1+\kappa^{-1})\left(2\zeta K/\kappa+KJ_\zeta/\Delta^2+4\sqrt{KJ_\zeta/\Delta}\right)\Delta |S|\\
 \hspace{7em}{}< \delta\Delta |S|/4
\end{gathered}
\]
for sufficiently large $\Delta$. Since $\sum_{v\in T}|x_v|>|x|/2\ge\delta\Delta|S|/4$, at some vertex the tensor word is closer to $x_v$ than zero is. Adding this word reduces $|x|$.

Every step preserves the kernel, so at most $|x|$ steps suffice. Each local tensor word lifts on its own vertex by lifting its coefficients in the tensor basis of \hyperlink{app:H.2}{Appendix~H.2}. The sum of these lifts lies in $\operatorname{im}H_X^\top$ and occupies at most $\Delta^2|x|$ faces. Exchanging the diagonal classes and replacing both constituents by their duals proves the other assertion.\nobreak\hfill$\square$

\par\smallskip\noindent \textbf{Distance.} Suppose $e\in\ker H_Z$ over $R$ has weight at most $aN/(1+W)^{h-1}$. Apply \hyperlink{thm:H.1}{Lemma~H.1} to $e\bmod 2$ to find a lift $s\in\operatorname{im}H_X^\top$ with $|s|\le W|e|$. As $e-s$ is even and lies in $\ker H_Z$, the vector $(e-s)/2$ is a cycle modulo $2^{h-1}$ of weight at most $(1+W)|e|$. After $j$ divisions the current cycle has weight at most $(1+W)^j|e|\le aN$ for $0\le j<h$. Iterating down to the binary case expresses $e$ in $\operatorname{im}H_X^\top$ because a sum of checks over the smaller ring lifts after multiplication by two. The same argument applies with $X$ and $Z$ exchanged.

A Weyl error on at most $aN/(1+W)^{h-1}$ faces therefore has nonzero syndrome or is a product of checks up to phase. Any error on that many qubits meets at most that many faces and expands in Weyls there. Thus the full space has binary distance greater than $\delta_*n$ with $\delta_*=a/[h(1+W)^{h-1}]$.

\par\smallskip\noindent \textbf{Fixing the gauge.} With the gauge initialized to zero, $V_{\rm fix}|\psi\rangle=V(|\psi\rangle\otimes|0^r\rangle)$ obeys \eqref{eq:2.1a} exactly. The sparse checks accept the entire range of $V$. In fact any additional projector supported on fewer qubits than the full distance that accepts one unit vector in this range accepts them all. Its rejection projector compresses to a scalar, which must vanish by acceptance. This is why the online circuit keeps the full gauge register.

\subsection{A single round of syndrome measurements}\hypertarget{app:H.4}{}

We decode one binary digit at a time, following~\cite[Sec. 3.7]{r21}. Two effects couple successive digits. Lifting a binary sum of checks can enlarge its support, as quantified in \hyperlink{thm:H.1}{Lemma~H.1}. Also, a fixed number of parallel decoding iterations can leave a residual at a low digit. Its syndrome then enters the higher digits as noise even if the original measurement was perfect.

For $1\le\ell\le h$ reduce the checks to $R_\ell=\mathbb Z/2^\ell$. Write $H$ for either syndrome matrix and $\mathcal S$ for the row module of the opposite matrix, identifying rows with columns so that $Hs=0$ for $s\in\mathcal S$. Over each ring $|e|$ counts nonzero entries, $|e|_{\mathcal S}=\min_{s\in\mathcal S}|e+s|$, and $\nu$ bounds the column weights of $H$. The lift of \hyperlink{thm:H.1}{Lemma~H.1} works over every $R_\ell$ with the same constants $a,W$.

\par\smallskip\noindent \textbf{Two bounds on the binary decoder.} For any $\alpha\in(0,1]$, a fixed number of iterations of~\cite[Algorithms 3--4 and Theorem 4.20]{r48} on the syndrome $Hu+D$ with binary error $u$ and binary syndrome noise $D$ gives a correction $f$ satisfying
\[
|u-f|_{\mathcal S\bmod 2}\le\alpha|u|+\beta|D|,\qquad
 |f|\le L(|u|+|D|),
\]
whenever $|u|+|D|\le b_{\rm dec}N$. Here $b_{\rm dec},\beta,L>0$ are independent of $N$ and the iteration count.

Fix the decoder parameter of the cited theorem at $\tau\in(0,1/18)$ and take $\Delta$ sufficiently large. The reduced error weight is at most $|u|$, and at most $|D|$ vertices have corrupted syndromes. Since \hyperlink{thm:H.1}{Lemma~H.1} gives binary distance at least $aN$, a sufficiently small fixed $b_{\rm dec}$ meets both size conditions in that theorem. The resulting bound has coefficients $24(1-\gamma)^s/(5\kappa)$ on $|u|$ and $6\Delta^2/(\kappa\tau)$ on $|D|$, where $\gamma=(1-18\tau)/16$. Increasing the number $s$ of iterations reduces the first coefficient below $\alpha$ while keeping the second fixed.

The second bound controls the correction itself before reduction by checks. The initial local coset leaders have total weight at most $2|u|+\Delta^2|D|$, since each face meets two measured vertices and a bad vertex contributes at most $\Delta^2$. This bounds the weight of the initial correction and the number of faces where the two local estimates disagree, called the mismatch weight. In each parallel substep the views are disjoint. Each view selects an eligible word $x$ of largest weight, if one exists, decreasing the mismatch weight by at least $|x|/2$. Thus the sum of $|x|$ over all updates is at most twice the initial mismatch weight. In the decomposition with the fewest nonzero lines, the column and row components contribute at most $|x|/\kappa$ in total weight by product expansion. The decoder updates its correction by a subset of these components, proving the second bound with $L=(1+2/\kappa)\max(2,\Delta^2)$.

The sequential decoder~\cite[Algorithms 1--2 and Theorem 4.17]{r48} has $\alpha=0$. At parameter $\varepsilon=1/2$ it gives the same decrease per update and the same bound on $|f|$. Decrease $b_{\rm dec}$ and increase $\beta$ if needed to use common constants.

\par\addvspace{.7\baselineskip}\noindent\hypertarget{thm:H.2}{}\textbf{Lemma~H.2.} For fixed $h$ and constituent codes as in \hyperlink{app:H.2}{Appendix~H.2}, there are constants $c,B>0$ such that a single syndrome $y=He+D_{\rm syn}$ over $R$ suffices to compute, in constant parallel depth and linear work, a correction $\widehat f$ satisfying
\begin{equation*}
|e-\widehat f|_{\mathcal S}\le |e|_{\mathcal S}/4+B|D_{\rm syn}|
 \quad\text{if}\quad |e|_{\mathcal S}+|D_{\rm syn}|\le cN.
\tag{H.2}\label{eq:H.2}
\end{equation*}
A polynomial-time sequential version corrects exactly modulo $\mathcal S$ when $D_{\rm syn}=0$ in the same range.

\par\smallskip\noindent \emph{Proof.} Start with $y_0=y$. At digit $j$ put $\ell=h-j$ and decode $y_j\bmod 2$ to obtain a binary correction $f_j$, lifted entrywise to zeros and ones. If $\ell>1$, compute
\[
y_{j+1}=\left\lfloor \frac{(y_j-Hf_j)\bmod 2^\ell}{2}\right\rfloor,
\]
using the least nonnegative representative of each entry. Return $\widehat f=\sum_{j=0}^{h-1}2^j f_j$. All $h$ passes reuse the same measurement record. For fixed $h,\Delta$ and $\alpha>0$, each parallel update acts on a bounded neighborhood, giving constant depth and linear work overall.

To analyze the residual, take $e_0$ of minimum weight modulo $\mathcal S$, so $y_0=He_0+D_0$ with $D_0=D_{\rm syn}$. At step $j$ write $y_j=He_j+D_j$, $E_j=|e_j|$, $d_j=|D_j|$ and $t_j=E_j+d_j$. When $t_j\le b_{\rm dec}N$, the binary bounds give a binary remainder $r_j$ of weight $\varrho_j=|r_j|\le\alpha E_j+\beta d_j$ with
\[
\begin{gathered}
 s_j=((e_j-f_j)\bmod2)-r_j \ \in\mathcal S\bmod 2,\\
 |s_j|\le P t_j,\qquad P=2+L+\beta.
 \end{gathered}
\]
Here $|s_j|\le E_j+|f_j|+\varrho_j$. Since $s_j\in\mathcal S\bmod 2$, it is a binary cycle. For $t_j\le \min(b_{\rm dec},a/P)N$ its weight is at most $aN$, so \hyperlink{thm:H.1}{Lemma~H.1} lifts it to $\widetilde s_j\in\mathcal S$ of weight at most $WP t_j$. Take the zero-one representative of $r_j$ and define
\[
e_{j+1}=(e_j-f_j-\widetilde s_j-r_j)/2\bmod 2^{\ell-1}.
\]
The division is exact, with $e_h=0$ modulo one. The union of the four supports gives $E_{j+1}\le(1+W)P t_j$. To compare with the algorithm when $\ell>1$, observe that
\[
y_j-Hf_j=2He_{j+1}+Hr_j+D_j\pmod{2^\ell}.
\]
Outside $\operatorname{supp}D_j\cup\operatorname{supp}(Hr_j)$ the numerator in the decoder is even and division returns $He_{j+1}$ modulo $2^{\ell-1}$. Thus $D_{j+1}=y_{j+1}-He_{j+1}$ is supported on that union. The column weight bound gives
\[
\begin{gathered}
 d_{j+1}\le d_j+\nu \varrho_j,\quad
 t_{j+1}\le C t_j,\\
 C=(1+W)P+1+\nu(1+\beta).
 \end{gathered}
\]
Taking $c=C^{1-h}\min(b_{\rm dec},a/P)$ ensures that $t_0\le cN$ suffices at every digit. The exact divisions telescope to $e_0-\widehat f=\sum_{j<h}2^j(\widetilde s_j+r_j)$ in $R^N$. Each $2^j\widetilde s_j$ belongs to the full row module by lifting its row coefficients. Consequently
\[
|e-\widehat f|_{\mathcal S}\le\sum_{j<h} \varrho_j,\qquad
 \varrho_j\le\alpha C^{h-1}t_0+\beta d_0+\beta\nu\sum_{i<j}\varrho_i.
\]
Induction gives $\varrho_j\le(\alpha C^{h-1}t_0+\beta d_0)(1+\beta\nu)^j$. With $F=h(1+\beta\nu)^{h-1}$ and $\alpha\le1$, the total residual is therefore at most
\[
F\alpha C^{h-1}|e|_{\mathcal S} + F(C^{h-1}+\beta)|D_{\rm syn}|.
\]
Since $F,C$ are independent of the iteration count, choose $\alpha\le (4FC^{h-1})^{-1}$ once. This gives \eqref{eq:H.2} with $B=F(C^{h-1}+\beta)$. For the sequential decoder $\alpha=0$, so a perfect syndrome gives exact correction modulo $\mathcal S$ in the same range.\nobreak\hfill$\square$

\par\smallskip\noindent \textbf{Recovery on the full space.} For a Weyl error $X_Q^e Z_Q^f$ write $w=|e|_{S_X}+|f|_{S_Z}$, using the row modules of $H_X,H_Z$, respectively. Since $Z_Q X_Q=\omega X_Q Z_Q$, the two measured syndromes are $H_Z e$ and $-H_X f$. Negate the second before decoding. The weight $w$ is at most twice the register support, and a reduced representative acts on at most $w$ registers. If $d_{\rm syn}$ syndrome entries are erroneous and $w+d_{\rm syn}\le cN$, applying \eqref{eq:H.2} to both components and inverting the estimated Weyl gives $w'\le w/4+B d_{\rm syn}$.

With perfect syndromes the sequential decoder corrects the entire span of Weyls with $w\le cN$. For a fixed syndrome the same correction takes each such Weyl to a check product up to phase, hence to a scalar on the full space. In each syndrome branch the original encoded state therefore factors out of any superposition, even with operator coefficients on an environment. This supplies the ideal recovery in Appendices~\hyperlink{app:E.6}{E.6} and \hyperlink{app:H.5}{H.5}.

\subsection{Circuit noise and peak space}\hypertarget{app:H.5}{}

Each cycle applies one request, measures every check once, decodes the outcomes and applies the correction. Bounded fan-out and constant depth in both the quantum circuit and the controller limit the number of data registers a single fault can affect. This lets us combine the contraction in \eqref{eq:H.2} with a count of faults per cycle.

\par\smallskip\noindent \textbf{Gate and measurement circuits.} The request acts by $Z_Q^a$ on the physical clocks. Commuting it past $X_Q^e Z_Q^f$ contributes only the phase $\omega^{a\cdot e}$, so the request preserves the incoming error and its reduced weight for every gauge state.

For each Weyl check $S$, prepare an $h$-qubit control in the uniform superposition and apply $\sum_t|t\rangle\langle t|\otimes S^t$ followed by the inverse Fourier transform on the control. An eigenstate of $S$ with eigenvalue $\omega^s$ writes $s$ on the control without changing the data. Computational readout therefore measures the spectrum of $S$. For a single Weyl error on any code state all these outcomes are deterministic.

\par\smallskip\noindent \textbf{Reusing the workspace.} Each check meets at most $W=\Delta^2$ registers and each register meets at most $d_c=4\rho(1-\rho)\Delta^2$ checks. Color the check intersection graph with at most $1+W(d_c-1)$ colors. Given $b_h$ ancillary qubits per active check, split each color into batches of at most $q=\lfloor\xi N/b_h\rfloor$ checks. The total of $m_*N$ checks, with $m_*=4\rho(1-\rho)$, requires at most $1+W(d_c-1)+m_*N/q$ batches, a constant for large $N$. Store the outcomes classically and reset each slot before first use in every cycle and before reuse. After decoding, apply the inverse Weyls physically, batching disjoint registers if the correction needs work qubits. The peak is at most $hN+b_hq$.

To see that $b_h$ can be chosen independently of the check weight, implement $S^t$ one control bit and one target register at a time. The Fourier transform uses Hadamards, bit reversal and controlled phases of orders dividing $2^h$. A controlled phase can be implemented by computing the two-bit AND into a clean qubit, rotating it and uncomputing. A controlled modular addition of a known constant uses repeated controlled increments. Each increment flips target digits from high to low conditional on the control and all lower digits. Toffoli gates compute and uncompute the required conjunctions using $O(h)$ work qubits.

For $h=3$ a single clean qubit suffices alongside the three control qubits. The largest controlled flip has three controls and uses three Toffolis with this clean qubit. The correction on a single register needs at most two controls per flip and no workspace. Toffoli is a Hadamard conjugate of CCZ. CNOTs compute and uncompute parities in place, and applying $T^{\pm1}$ to these parities realizes CCZ by
\[
4xyz=x+y+z-(x\oplus y)-(x\oplus z)-(y\oplus z)+(x\oplus y\oplus z).
\]
Thus $b_3=4$ suffices with Clifford and $T$ gates, measurements and resets.

\par\smallskip\noindent \textbf{Online control.} Before execution, compile each prescribed request $c_{\rm req}$ to the exponents $\Lambda^\top c_{\rm req}$ using $O(kN)$ ring operations. The external program supplies these constants locally at the start of the cycle. Loading the selectors, storing and copying bits, sending messages and controlling gates all count as circuit locations.

Each parallel update in \hyperlink{app:H.4}{Appendix~H.4} reads a bounded neighborhood and writes a bounded number of bits. Implement the finite local tables with deterministic tie breaking and bounded fan-in and fan-out, including copy trees. For fixed $h,\eta$ the number of iterations and digit passes is constant. Pad local gate choices to a common duration on fixed wires and count classical and quantum idles, including waits for the decoder. With storage during the batches and local feedback included, the cycle has constant depth and at most $L_*N$ locations. The controller uses $O(N)$ classical bits and discards the records at the end of each cycle.

\par\smallskip\noindent \textbf{Fault model.} On this fixed schedule choose an input-independent random set $F$ of faulty locations with
\[
\Pr[A\subseteq F]\le p_{\rm err}^{|A|},
\]
for every set $A$ of spacetime locations. Conditional on $F$, each faulty location may apply an arbitrary channel to its incident wires and a shared environment initially independent of the logical input and its reference. This permits coherent interactions between faults at the chosen locations. Gates, preparations, measurements, resets, idles, classical processing and feedback are all subject to faults. All other locations act ideally, and the external request sequence and wiring are fixed.

\par\smallskip\noindent \textbf{Propagation through one cycle.} Fix an incoming Weyl error of reduced weight $w\le cN$. In an ideal cycle its deterministic syndrome contains no logical information. By \eqref{eq:H.2} with $D_{\rm syn}=0$, the output is the requested encoded state up to a phase and a Weyl error of reduced weight at most $w/4$.

With $u$ faulty locations, we claim that a dilation of the circuit outputs a superposition of the requested state with Weyl errors of reduced weights
\begin{equation*}
w_{\rm next}\le w/4+2Ju,
\tag{H.3}\label{eq:H.3}
\end{equation*}
for a constant $J$ independent of $N$. The coefficients are operators on the environment independent of the logical input. To see this, dilate each ideal local operation to a unitary, retaining discarded outputs. Use fresh local wires for preparations, swap a fresh zero into each reset slot and retain its previous contents. Copy measurement outcomes into local records to implement dephasing, and use reversible classical computation retaining erased bits. These extra wires represent systems discarded by the physical circuit as it measures and reuses ancillary slots. This dilation has bounded arity and constant depth. For the fixed incoming Weyl the ideal output factors into the corrected data and a vector independent of the logical input, even for arbitrary prior slot contents.

Pad the dilations so that each faulty operation can be written as its ideal local unitary followed by an operator $E_i$ on its local wires and the shared environment. This includes a faulty reset that depends on the old slot contents. If $U_{>i}$ is the ideal circuit after location $i$, the corresponding operator at the output is $U_{>i}E_i U_{>i}^\dagger$. Applying these operators in the original time order to the ideal output reproduces the faulty circuit.

The remaining ideal gates act trivially on the shared environment. Hence the data support of each conjugated operator is confined to the forward light cone of its local wires, including paths through records, controls and reused slots. Let $J\ge1$ bound the number of data registers in any such cone. The product acts on at most $Ju$ data registers even when the faults share an environment. Expand it in Weyl operators there, with operator coefficients on the remaining systems. The reduced weights are subadditive because representatives minimizing the two weights can be added. Each additional register contributes at most two units of weight, proving \eqref{eq:H.3}.

\par\smallskip\noindent \textbf{Iteration and error probability.} Take $\theta=\min(1/2,c/(8J))$. If $w\le cN/2$ and $u\le\theta N$, then $w/4+2Ju\le3cN/8$. Starting at $w=0$, we can therefore apply \eqref{eq:H.3} term by term throughout any sequence with at most $\theta N$ faults per cycle. For any such fault pattern the ideal final recovery of \hyperlink{app:H.4}{Appendix~H.4} factors out the same logical output from all terms, leaving an environment state independent of the input. Trace preservation gives the ideal channel conditional on this pattern, including for inputs entangled with a reference.

If a cycle exceeds its budget, some subset of $t=\lfloor\theta N\rfloor+1$ locations in that cycle is faulty. Summing the local stochastic bound over these subsets bounds the probability of this event by
\[
\binom{\lfloor L_*N\rfloor}{t}p_{\rm err}^t
 \le (\mathrm e L_*p_{\rm err}/\theta)^t.
\]
Set $p_0=\theta/(2\mathrm e L_*)$. For $p_{\rm err}\le p_0$ the last bound is at most $2^{-t}$. Since $N\ge k$, a union bound over $m$ cycles gives exceptional probability at most $m\exp(-\theta k\ln 2)$ even for correlations across cycles. The conditional channels on the exceptional patterns have half diamond distance at most one from the ideal channel. Convexity therefore proves \eqref{eq:2.7} with $\lambda=\theta\ln 2$. Finally $n_{\rm peak}\le hN+b_hq\le(h+\xi)N\le(h+\eta)k$ by \hyperlink{app:H.2}{Appendix~H.2}. This completes the proof of \hyperlink{thm:2.5}{Theorem~2.5}.\nobreak\hfill$\square$

\section{The non-Clifford cost of encoding and projection}\hypertarget{app:I}{}

\subsection{Logical translations}\hypertarget{app:I.1}{}

For a pure state, the stabilizer nullity $\nu$ is the number of qubits minus the binary rank of its signed Pauli stabilizer~\cite[Definition 2.2]{r23}. Write $\nu_V,\nu_\Pi$ for the nullities of the normalized Choi states
\[
\begin{aligned}
 |J_V\rangle&=2^{-k/2}\sum_x V|x\rangle\otimes|x\rangle,\\
 |J_\Pi\rangle&=2^{-k/2}\sum_x V|x\rangle\otimes\overline{V|x\rangle}.
\end{aligned}
\]
Let $t$ be the dimension of the space of translations $x\mapsto x\oplus u$ realized on $V|x\rangle$ by physical Paulis, allowing an $x$-dependent phase. Every isometry satisfies $\nu_V\ge n-s_{\rm P}-t$. Under individual control we obtain the joint bound
\begin{equation*}
\min(\nu_V,\nu_\Pi)\ge n-s_{\rm P}-t.
\tag{I.1}\label{eq:I.1}
\end{equation*}
Project the stabilizer of $|J_V\rangle$ onto its input register modulo phases. The kernel has rank $s_{\rm P}$, so the image has rank $n+k-\nu_V-s_{\rm P}$. Restriction to pure $X$ operators costs at most $k$ dimensions. Comparing input coefficients gives a distinct translation for each such operator.

For $|J_\Pi\rangle$ under individual control, project onto the first register. The kernel again has rank $s_{\rm P}$ since the second marginal is $\overline\Pi/2^k$. Every Pauli in the image preserves the code by invariance of the first marginal. Fourth powers of the physical generators represent the logical $Z_i$ by Paulis up to a scalar. Their commutation signs with any image element determine a translation since their joint eigenspaces in the code are lines. The kernel of this linear translation map consists of Paulis acting diagonally on the code. These commute physically, as anticommutation would persist on the code, so their rank is at most $n$. Hence $t\ge2n-\nu_\Pi-s_{\rm P}-n$, proving \eqref{eq:I.1}.

\subsection{How many sites can translations share?}\hypertarget{app:I.2}{}

We prove $n\ge c_dt$ for individual control. Assume $t>0$ and choose $t$ logical positions on which the translation space projects bijectively to $\mathbb F_2^t$. Label a translation by its restriction $v$ there. Multiply physical Pauli representatives of a basis to obtain representatives with binary flip patterns $Fv$, where $F$ has rows $c_j^\top$. Let $A$ record the physical exponents modulo eight for the selected logical generators. For any string $z$ in the computational support of $V|0\rangle$, comparing its phase with that of $z\oplus Fv$ in the translated state gives
\begin{equation*}
A\operatorname{diag}(\sigma(z))(Fv)=v\pmod8,
 \qquad \sigma_j(z)=(-1)^{z_j}.
\tag{I.2}\label{eq:I.2}
\end{equation*}
The global phases cancel. Lift $Fv$ to integers after binary multiplication. Applying \eqref{eq:I.2} to two basis vectors and their sum, using $a\oplus b=a+b-2ab$ and allowing repetitions, gives
\begin{equation*}
\sum_j A_{ij}\sigma_j(z)c_jc_j^\top=e_i e_i^\top\pmod4.
\tag{I.3}\label{eq:I.3}
\end{equation*}

Restrict $A$ and $F$ to sites with $c_j\ne0$, retaining $n$ for the original length. Over $\mathbb F_2$ put $U=\operatorname{im}F$ and $L=U*U$. By \eqref{eq:I.2} and \eqref{eq:I.3}, $AF=I$ and $A$ annihilates all products of distinct columns of $F$. Since the squares give the columns themselves, the mixed products span a space of dimension $h'=\dim L-t$. Fix a support string $z_0$ and let $W$ be spanned by the restricted differences $z\oplus z_0$. Subtracting \eqref{eq:I.3} at $z$ and $z_0$ and dividing by two gives $A(W*L)=0$. Every retained site varies on this support. Otherwise flipping its deterministic bit would change a single-site $Z$ expectation, contradicting detection.

As in \hyperlink{app:D.5}{Appendix~D.5}, extend scalars to a rational function field of characteristic two. Take $B$ diagonal with diagonal vector $\sum_\alpha X_\alpha w_\alpha$ for a basis $(w_\alpha)$ of $W$ and independent indeterminates $X_\alpha$. Full support makes $B$ invertible. The relation $A(W*L)=0$ shows that both $AB$ and $AB^2$ kill $L$, since squaring replaces $X_\alpha$ by $X_\alpha^2$. Their stacked matrix has rank $2t$, as
\[
\begin{pmatrix}AB\\ AB^2\end{pmatrix}
 \begin{pmatrix}B^{-1}F&B^{-2}F\end{pmatrix}
 =\begin{pmatrix}I&AB^{-1}F\\0&I\end{pmatrix}.
\]
Consequently $n\ge 2t+\dim L=3t+h'$, so $h'\le\Delta:=n-3t$.

Among the $c_j$ of weight at least two, choose a maximal independent set and form the matrix $C$ with these $\ell$ columns. Then
\begin{equation*}
\ell\le4h'/3\le4\Delta/3.
\tag{I.4}\label{eq:I.4}
\end{equation*}
The space of $\lambda$ making $C\operatorname{diag}(\lambda)C^\top$ diagonal has dimension at least $\ell-h'$ by the mixed product count. For $S=\operatorname{supp}\lambda$, surjectivity of $C_S^\top$ makes $C_SC_S^\top$ a binary diagonal projection onto $\operatorname{im}C_S$. It fixes $C_S$, so independence gives $C_S^\top C_S=I$. Two such spans intersect in the span of their common columns by independence. This intersection is a coordinate space with those columns as an orthonormal basis, so their common support again gives a relation. The minimal nonempty supports are therefore disjoint, and subtracting contained minimal supports decomposes every relation. Each has size at least four, since in at most three coordinates every binary orthonormal basis consists of unit vectors. In three coordinates the all-ones vector has dot product one with every odd vector. Thus $\ell-h'\le\ell/4$.

\subsection{The distance contribution}\hypertarget{app:I.3}{}

Partition the indices into $I=\{i:e_i\notin\operatorname{im}C\}$ and its complement $J$, with $a=|I|$ and $b=|J|\le\ell$. For $i\in I$ put $S_i=\{j:c_j=e_i\}$. In row $i$ of the exponent matrix, let $M_i(z)$ be the sum in \eqref{eq:I.3} over directions of weight at least two. All other terms are diagonal, so $M_i(z)$ is diagonal modulo four. Both $M_i(z)$ and $(M_i(z)-M_i(z_0))/2$ are therefore diagonal modulo two, with column spaces modulo two contained in $\operatorname{im}C$. An odd $i$th diagonal entry of either matrix would put $e_i$ in $\operatorname{im}C$. It follows that
\begin{equation*}
\sum_{j\in S_i}A_{ij}\sigma_j(z)
 \quad\text{is a fixed odd residue modulo four.}
\tag{I.5}\label{eq:I.5}
\end{equation*}
An odd number of sites in \eqref{eq:I.5} have odd coefficients. The product of their signs is constant, since changing an odd number of these signs changes the sum by two modulo four. Translation by $e_i$ reverses this product. The corresponding product of physical $Z$ operators has nonscalar compression, so its weight is at least $d_*$. In particular $|S_i|\ge d_*$.

If $|S_i|=d_*$, all these coefficients are odd. Measuring $V|0\rangle$ gives all sign patterns of the required product with equal probability. Any proper odd subproduct has size at most $d_*-2<d$, so detection preserves its expectation under the translation that negates it. Any nonempty even subproduct equals its odd complement times the fixed product. Expanding the indicator of a pattern now gives probability $2^{1-d_*}$ for each allowed pattern.

Let $G$ count indices attaining equality and let $\Omega$ be the set of retained sites outside $\bigcup_{i\in I}S_i$. We claim $|\Omega|\ge3b+G$. Consider the matrix
\[
P=A_{I,\Omega}\operatorname{diag}(\sigma_\Omega(z_0))\pmod4.
\]
For each $i$ with $|S_i|=d_*$, choose four support strings with signs on $S_i$ given by
\[
(u,v,\varepsilon uv,\underbrace{u,\ldots,u}_{d_*-3}),\qquad u,v\in\{\pm1\},
\]
where $\varepsilon$ is the required product. Adding \eqref{eq:I.2} for input $e_i$ over these strings cancels every contribution outside $\Omega$. The remaining coefficients are even sums of signs times bits. Dividing the congruence modulo eight by two and restricting to rows $I$ puts $2e_i$ in $\operatorname{im}P$, since column signs preserve the image. Its subgroup killed by two has binary dimension at least $G$, so this finite abelian $2$-group needs at least $G$ generators.

Conversely, $P$ kills the columns of $F_J$ and $\operatorname{diag}(z\oplus z_0)F_J$ restricted to $\Omega$, where $F_J$ selects columns in $J$. The first claim follows from \eqref{eq:I.2} at $z_0$ since $F_J$ vanishes off $\Omega$. For the second, subtract \eqref{eq:I.2} at $z$ and $z_0$ and divide by two. Modulo two these kernel vectors span at least $3b$ dimensions. Their extended span contains $F_J,BF_J,B^2F_J$. Applying $A$ to a relation isolates the first block, then dividing by $B$ and repeating isolates the second. All three blocks vanish off $\Omega$. Thus $3b$ original kernel vectors extend to a basis over $\mathbb Z/4$ by completing modulo two and lifting, as the determinant is odd. At most $|\Omega|-3b$ generators suffice for $\operatorname{im}P$, proving the claim.

Counting all sites and using \eqref{eq:I.4} gives
\[
\begin{aligned}
 n&\ge3b+G+(d_*+1)a-G\\
  &=(d_*+1)t-(d_*-2)b
  \ge(d_*+1)t-\tfrac43(d_*-2)\Delta .
 \end{aligned}
\]
Hence $(4d_*-5)\Delta\ge3(d_*-2)t$, or $n\ge c_dt$.

\subsection{Exact circuit branches}\hypertarget{app:I.4}{}

Apply the encoder or the accepted operation to half of $k$ or $n$ Bell pairs, respectively. The normalized outputs are the two Choi states above, with acceptance probability $2^{k-n}$ for the test. Each nonzero branch of either operation has nonzero weight on the corresponding Bell input. Since the summed Choi matrix has rank one, each positive branch contribution is proportional to it. Keeping discarded systems and replacing resets by fresh ancillas thus leaves the pure state on each refined branch factored into the required Choi state and a residual state.

Nullity adds on pure products, is Clifford invariant and cannot increase under a nonzero Pauli measurement outcome~\cite[Proposition 2.3]{r23}. A $T^{\pm1}$ gate preserves the stabilizers commuting with $Z$ at its site, a subgroup of codimension at most one. Thus $N_T$ bounds the output nullity from above on each branch. Combining \eqref{eq:I.1} with $n\ge c_dt$ proves \eqref{eq:2.8}. With additional independent pure resource states, the same argument charges their input nullities once each alongside $N_T$.

\par\smallskip\noindent \textbf{Grouped requests.} For the first term in \eqref{eq:2.9}, use only the joint gate. If $t=0$, \hyperlink{app:I.1}{Appendix~I.1} gives $N_T\ge n-s_{\rm P}\ge k$. Otherwise let the columns of $\Gamma\in\mathbb F_2^{k\times t}$ be a basis of the logical translations, and let $Fv$ be the physical flips for the translation $\Gamma v$ as in \hyperlink{app:I.2}{Appendix~I.2}. Write $a_j$ for the physical exponents of the joint request. For every string $z$ in the computational support of $V|x\rangle$,
\begin{equation*}
\sum_j a_j \sigma_j(z)(Fv)_j
 \equiv |x\oplus\Gamma v|-|x|\pmod8.
\tag{I.6}\label{eq:I.6}
\end{equation*}
Delete zero rows of $F$ and the corresponding entries of $a$ and $z$. Over $\mathbb F_2$ put $K=F^\top\operatorname{diag}(a)$. If $v^\top K=0$, each flipped site has even exponent, so the left side of \eqref{eq:I.6} modulo four is independent of $z$. If $v\ne0$, choose $i$ with $(\Gamma v)_i=1$. The right sides for $x=0$ and $x=e_i$ differ by two, a contradiction. Thus both $K$ and $F$ have rank $t$.

At $x=0$, applying \eqref{eq:I.6} to two basis vectors and their binary sum, allowing repetitions as in \eqref{eq:I.3}, gives
\[
F^\top\operatorname{diag}\big(a_j\sigma_j(z)\big)F
 \equiv\Gamma^\top\Gamma\pmod4.
\]
Here the entries of $F$ and $\Gamma$ are lifted to zero or one. Reduction modulo two gives $KF=\Gamma^\top\Gamma$ of rank $r_0\ge2t-k$, since $\Gamma$ is injective and $\dim\ker\Gamma^\top=k-t$. Subtracting at two support strings and dividing by two gives $K\operatorname{diag}(z\oplus z_0)F=0$ over $\mathbb F_2$. Each retained site varies on the support of $V|0\rangle$ by detection, as in \hyperlink{app:I.2}{Appendix~I.2}. Form the same invertible diagonal matrix $B$ from these support differences over a rational function field of characteristic two. Then $KBF=KB^2F=0$. Consequently
\[
\begin{aligned}
 n-t&\ge\dim\ker K\ge\operatorname{rank}[BF\ \ B^2F]\\
 &=\operatorname{rank}[F\ \ BF]\ge r_0+t .
\end{aligned}
\]
The last inequality holds because $BF$ has rank $t$ in the kernel of $K$, whereas $KF$ has rank $r_0$. Hence $n\ge4t-k$. The encoder argument in \hyperlink{app:I.1}{Appendix~I.1} gives $N_T\ge\nu_V\ge n-s_{\rm P}-t\ge k-t$, proving the first term.

For the second term, fix all but one input in each group to zero. The restricted code inherits distance at least $d$ and implements individual $T$ gates on the remaining $g$ inputs. Every nonzero encoder branch is a positive multiple of the isometry channel by the Choi argument above, so it remains nonzero on restriction. Apply \eqref{eq:2.8} with $g$ inputs and discard the nonnegative rank term. This proves \eqref{eq:2.9} for the encoder.\nobreak\hfill$\square$

\subsection{Encoding and testing the eleven-site modules}\hypertarget{app:I.5}{}

Consider the distance-two family of \hyperlink{app:E.3}{Appendix~E.3}. A Pauli realizing a translation must map the computational support of each input to that of its translate. The original digits remain present after weight compensation. In any module write $\tau$ for the logical shift, padded by zeros, and $\alpha,\Delta\beta,\Delta v$ for the fixed physical flips of $a,\beta,v$. Comparing the two values of $v$ gives, over $\mathbb F_2$,
\[
\Delta v+\Delta\beta=(V_{a+\alpha}+V_a)x'+V_{a+\alpha}\tau .
\]
If $\alpha=1$, the right side varies with any unpadded input bit since $V_0+V_1=P$ is invertible. Thus $\alpha=0$. Comparing the two possible values of $a$ then forces $P\tau=0$ in each module. Hence $t=0$, and \eqref{eq:I.1} gives $\min(\nu_V,\nu_\Pi)\ge n-s_{\rm P}\ge k$. \hyperlink{app:I.4}{Appendix~I.4} gives the branchwise lower bounds.

For the upper bound put the padded input on the future $u$ wires. Apply Hadamards to $a$, two coordinates for $\beta$, and the three bits of $\lambda$. Conditional on $a$, map the two coordinates and two zeros to $\beta$ by extending a basis of $(\operatorname{im}V_a)^\perp$ to an invertible binary matrix. For each module compute $v,w$ into zeros before masking $x'$ by $a$. Prepare $e$ by a Hadamard and compute the final parity by CNOTs.

For the resulting string $y$, accumulate $\xi=|x|-|y|\bmod8$ by controlled increments and decrements, reading each input bit as $u_i\oplus a$. Use three Hadamards to superpose $j\in\mathbb Z/8$ and write $j$ and $\xi-j\bmod8$ in unary on the fourteen compensation sites. This prepares the auxiliary state in \eqref{eq:E.4}. Erase $j$ by reading the first unary word and reverse the computation of $\xi$. Each local Boolean function uses a constant number of $X$, CNOT and Toffoli gates with reusable clean scratch. \hyperlink{app:H.5}{Appendix~H.5} gives an exact Clifford+$T$ implementation of Toffoli. The entire encoder therefore uses $O(k)$ gates and $c=O(1)$ clean work qubits.

Let $U$ be this unitary encoder, with the input wires ordered first. Its scratch returns to zero, so
\[
U\big(I_{2^k}\otimes |0^{n+c-k}\rangle\langle 0^{n+c-k}|\big)U^\dagger
 =\Pi\otimes |0^c\rangle\langle0^c|.
\]
Append $c$ zeros to the block, apply $U^\dagger$, and measure all but the $k$ input wires in the computational basis. On the all-zero outcome reapply $U$ and discard the scratch. The accepted operation is exactly $\rho\mapsto\Pi\rho\Pi$. Together with the lower bounds, this proves optimal worst-case $T$ count $\Theta(k)$ for each task.\nobreak\hfill$\square$

\par\smallskip\noindent \textbf{Finite check.} For one module with $f=1,2,3,4$ unpadded bits, take the columns of $G$ to be $e_i+e_4$ for $1\le i\le3$. Enumerating $2^f$ inputs, 64 seeds, two parity choices, and eight first unary weights gives 30,720 terms across the four cases. On every term, \eqref{eq:E.7} recovers the input and the total weight agrees with $|x|$ modulo eight. For each $f$, the binary shifts preserving the set of tuples $(a,\beta,v,x')$ all fix $x'$.

\makeatletter
\let\auto@bib@innerbib\@empty
\let\write@bibliographystyle\relax
\makeatother

\end{document}